\documentclass[12pt]{article}

\pdfoutput=1
 
\usepackage[top=80pt,bottom=85pt,left=85pt,right=85pt]{geometry}
\usepackage{setspace}
\usepackage{mathtools,amssymb,amsthm,bbm}
\usepackage{cite}
\usepackage{xcolor,graphicx}
\usepackage{array,booktabs}
\usepackage{caption}
\usepackage{cancel}
\usepackage{tikz-cd}
\usetikzlibrary{arrows,arrows.meta,calc,matrix,shapes.misc,decorations.pathreplacing,decorations.pathmorphing}
\usepackage[pageanchor=false]{hyperref}
\definecolor{link}{rgb}{.8,.15,.1}
\hypersetup{colorlinks=true,linkcolor=link,citecolor=link,urlcolor=link,linktocpage}
 
\theoremstyle{plain}
\newtheorem{theorem}{Theorem}[section]
\newtheorem{proposition}[theorem]{Proposition}
\newtheorem{corollary}[theorem]{Corollary}
\newtheorem{claim}[theorem]{Claim}
\newtheorem{conjecture}[theorem]{Conjecture}
\theoremstyle{definition}
\newtheorem{definition}[theorem]{Definition}
\newtheorem{example}[theorem]{Example}
\newtheorem{assumption}[theorem]{Assumption}
\theoremstyle{remark}
\newtheorem{remark}[theorem]{Remark}
 
\numberwithin{equation}{section}
\allowdisplaybreaks
\newtagform{normalsize}[\normalsize]{\normalsize(}{\normalsize)} 
\renewcommand{\hat}{\widehat}
 
\newcommand{\R}{\mathbb{R}}
\newcommand{\C}{\mathbb{C}}
\newcommand{\Z}{\mathbb{Z}}
\newcommand{\id}{\mathbbm{1}}
\newcommand{\alg}{\mathfrak{g}}
\newcommand{\su}[1]{{\mathfrak{su}({#1})}}
\newcommand{\uu}[1]{{\mathfrak{u}({#1})}}
\newcommand{\Nfour}{{\mathcal{N}=4}}
\newcommand{\RG}{\mathrm{RG}}
 
\DeclareMathOperator{\GL}{GL}
\DeclareMathOperator{\SL}{SL}
\DeclareMathOperator{\SU}{SU}
\DeclareMathOperator{\U}{U}
\DeclareMathOperator{\tr}{tr}
\DeclareMathOperator{\diag}{diag}
\DeclareMathOperator{\End}{End}
\DeclareMathOperator{\Hom}{Hom}
\DeclareMathOperator{\Rep}{Rep}
\DeclareMathOperator{\Spec}{Spec}
\DeclareMathOperator{\Hur}{Hur}
 
\newcommand{\circled}[1]{%
  \tikz[baseline=(char.base)]{
    \node[shape=circle, draw, inner sep=1.5pt] (char) {$#1$};}}
 
\newcommand{\crossedGL}[1]{%
    {\renewcommand{\CancelColor}{\color{red}}\xcancel{GL(#1)}}%
}

\begin{document}
\usetagform{normalsize} %

\begin{titlepage}

	\begin{center}

		\vskip .3in \noindent

        \resizebox{\textwidth}{!}{\textbf{Bows for bad theories: strata, frames, and impurity walls}}
        
		\bigskip

		\bigskip

		Marco Fazzi and Kuba Krawczyk


		\bigskip
		{\small

			School of Mathematical and Physical Sciences, University of Sheffield, Sheffield S3 7RH, UK \\
		}

		\smallskip
		{\small \tt \href{mailto:m.fazzi@sheffield.ac.uk}{m.fazzi@sheffield.ac.uk}  \hspace{.5cm} \href{mailto:kkrawczyk1@sheffield.ac.uk}{kkrawczyk1@sheffield.ac.uk}}

		\bigskip
		\bigskip
		{\bf Abstract }
		\vskip .1in
	\end{center}

	\noindent The Coulomb branch of a good three-dimensional $\mathcal{N}=4$ theory is a cone, and its strata tell us which theory governs each vacuum. For a bad theory the cone is lost, and the sphere partition function becomes a distribution: a sum of frames, each carrying Dirac delta functions. We argue that Cherkis bow varieties are the natural setting in which to understand both facts, for unitary quivers of type $A$. A bow is a configuration of three-branes suspended between five-branes, which act on four-dimensional $\mathcal{N}=4$ super-Yang--Mills as impurity walls. The three-dimensional theory is what the walls fuse into at low energies, and its moduli space is well defined whether or not the theory is good. The strata of a bow variety, known from the work of Nakajima--Takayama, identify the good theory that governs each vacuum and reproduce the decay of a bad quiver into good ones. We conjecture that the frames are, in each stratum, the orbits of the global symmetry on which the largest subgroup remains unbroken. Physically, such an orbit is a family of vacua swept out by Goldstone modes, whose contributions are the delta functions. We verify the conjecture for the identity wall, for SQCD with any number of flavors (from good to evil), and for a sphere with three punctures in class $\mathcal{S}$.

	\vfill
	\begin{flushright}
	\emph{You see, in this world there's two kinds of \emph{theories}, my friend\,\ldots}\\
	{\small Clint Eastwood, the Good, in Sergio Leone's \emph{Il buono, il brutto, il cattivo} (1966)}
	\end{flushright}

\eject

\end{titlepage}

\tableofcontents

\newpage

\section{Introduction}
\label{sec:intro}

The moduli space of vacua of a three-dimensional (3D) $\mathcal{N}=4$ superconformal field theory (SCFT) is a rigid object. Each of its two distinguished branches is a conical symplectic singularity \cite{Beauville:1999,Kaledin:2006}, its strata are labeled by the unbroken gauge and flavor symmetry, and the transverse slice at a stratum is the moduli space of the interacting theory that survives there. This is the Higgs mechanism in geometric form. It goes back to the first studies of these moduli spaces \cite{Argyres:1996eh,Hanany:1996ie,Gaiotto:2008ak}, it has precise mathematical counterparts \cite{KraftProcesi:1982,Sjamaar:1991,Nakajima:1994,Kaledin:2006}, and it has been developed into a systematic tool, the Hasse diagram of a moduli space (see e.g. \cite{Cabrera:2016vvv,Cabrera:2018ann,Bourget:2019aer,Grimminger:2020dmg,Bourget:2022tmw,Fazzi:2022hal,Fazzi:2022yca,Fazzi:2023ulb}). For \emph{good} theories in the sense of Gaiotto--Witten \cite{Gaiotto:2008ak} this dictionary is by now standard: the Higgs branch is a hyperk\"ahler quotient, the Coulomb branch is the spectrum of the ring of dressed monopole operators \cite{Borokhov:2002cg,Cremonesi:2013lqa,Bullimore:2015lsa,Nakajima:2015txa,Braverman:2016wma} and has symplectic singularities \cite{Weekes:2020,Bellamy:2023}, mirror symmetry exchanges the two \cite{Intriligator:1996ex,deBoer:1996mp,deBoer:1996ck,Webster:2023jtq}, and for linear and circular quivers of type $A$ both branches are Nakajima quiver varieties \cite{Nakajima:1994,Nakajima:1998}.

For \emph{bad} theories the dictionary fails. A bad theory has monopole operators that violate the unitarity bound \cite{Gaiotto:2008ak}, it does not flow to a single interacting fixed point, and its Coulomb branch is not a cone. Two descriptions of what happens instead have been developed, to a large extent independently and by different communities.

The first is based on the partition function on the squashed three-sphere \cite{Kapustin:2009kz,Jafferis:2010un,Hama:2010av,Hama:2011ea}. An early proposal for the infrared limit of bad $\U(N)$ SQCD, a Seiberg-like duality with a good theory accompanied by free twisted hypermultiplets, was made on this basis in \cite{Yaakov:2013fza}, and good infrared duals of bad linear quivers were proposed in \cite{Dey:2017fqs}. It has since been understood that the partition function of a bad theory is not a function of the mass and Fayet--Iliopoulos (FI) parameters but a distribution \cite{Giacomelli:2023ums,Giacomelli:2024sex}. It is a sum of \emph{frames}, each made of a collection of Dirac deltas that constrain the FI parameters, the partition function of a good theory of lower rank, and a free sector. The deltas are read as monopole operators that acquire a vacuum expectation value (VEV), so that the topological symmetry is spontaneously broken and the theory is driven to a vacuum selected by that VEV. An algorithm, the ``electric dualization algorithm'', produces the frames of an arbitrary unitary quiver \cite{Giacomelli:2024sex}; bad theories with symplectic gauge groups are treated in \cite{Comi:2026sp}. It descends from a program in which mirror symmetry, and more generally the $\operatorname{SL}(2,\mathbb{Z})$ dualities of 3D $\mathcal{N}=4$ quivers, are derived from Seiberg-like dualities \cite{Bottini:2021vms,Hwang:2021ulb,Comi:2022aqo}. A quiver is cut into elementary blocks, each block is dualized, and the pieces are glued back together. The S-duality walls that become adjacent in the process annihilate in pairs into identity walls, and in a bad theory the deltas arise where identity walls collide \cite{Giacomelli:2023ums}. 

A distinguished subclass of bad theories was identified in \cite{Comi:2025bad}: the \emph{broken} theories, all of whose frames are equal up to the action of a global symmetry that reshuffles the parameters. A broken theory has a single vacuum modulo the global symmetry, and the number of its frames is a ratio of orders of Weyl groups,
\begin{equation}\label{eq:framecount}
	\#\{\text{frames}\}={|\mathcal{W}_{G}|}\,/\,{|\mathcal{W}_{H}|}\ ,
\end{equation}
with $H< G$ the subgroup of the gauge group $G$ preserved by the monopole VEV. The prototype is $T[\U(N)]\bowtie T[\U(N)]$, the theory obtained by gluing two copies of $T[\U(N)]$ along their Higgs branches. (Our conventions for these theories are in section~\ref{sub:conventions}.) Since $T[\U(N)]$ is the S-duality wall of 4D $\mathcal{N}=4$ SYM \cite{Gaiotto:2008ak}, this is the wall $S$ composed with its inverse. Its $N!$ identical frames assemble into the identity wall, $S S^{-1}=\id$, a relation between partition functions that was proven in \cite{Bottini:2021vms}.

The second description is geometric. The Coulomb branches of bad unitary and symplectic SQCD were determined as algebraic varieties in \cite{Assel:2017jgo,Assel:2018exy}, by means of the abelianized description of \cite{Bullimore:2015lsa}, which does not require the theory to be good. The dual theory of \cite{Yaakov:2013fza} turned out to describe one distinguished vacuum, and not the most singular locus. In the mathematical literature the Coulomb branch has a definition that makes no reference to goodness \cite{Nakajima:2015txa,Braverman:2016wma}. For unitary quivers of type $A$ it is a \emph{bow variety} \cite{Nakajima:2016hyt}, a space introduced by Cherkis to describe instantons on Taub-NUT spaces \cite{Cherkis:2008ip,Cherkis:2009jm,Cherkis:2010bn}, and its strata and transverse slices are known whether the theory is good or bad \cite{Nakajima:2016hyt,Webster:2026leaves}.

The purpose of this paper is to bring the two descriptions together. Our claim is simple to state: the Coulomb branches of bad unitary quivers of type $A$ should be thought of as bow varieties, and the frames of the partition function reflect the way the global symmetry acts on them. We conjecture that the frames are the orbits of the global symmetry that preserve the most symmetry within each stratum (Conjecture~\ref{conj:frames}), and we verify in three examples that all of their data can be read off from the geometry there. The definition of these orbits is geometric, and each of its conditions has a physical meaning (section~\ref{sub:orbitproperties}): a frame is a family of vacua related by spontaneously broken symmetries, in which the breaking cannot be undone, and which is determined by the symmetry that is left.

Two facts organize the discussion.~A bow is a system of D3-branes suspended between NS5-branes and D5-branes, of the kind introduced by Hanany and Witten \cite{Hanany:1996ie}, and its variety is the Higgs branch of that system. First, when no D3-brane ends on a D5-brane, in which case the bow is called \emph{cobalanced}, the bow variety is a Nakajima quiver variety \cite[Thm.~2.15]{Nakajima:2016hyt}, \cite[Thm.~5.3]{Gaibisso:2024}: it is the Higgs branch of an ordinary quiver gauge theory, and in particular a cone. Second, the elementary building block of a bow, at a D5-brane crossed by $N$ D3-branes, is the cotangent bundle $T^*\GL(N,\C)$ of the complexified gauge group on the three-branes \cite{Hurtubise:1989,Takayama:2016}, which is not a cone at all. For a linear quiver, the bow of the Coulomb branch can be brought to cobalanced form exactly when the theory is good (Corollary~\ref{cor:goodcobalanced}). When it cannot, the quiver-variety description is lost, and for a bad theory so is the cone. What takes its place carries the imprint of $T^*\GL(N,\C)$, and the partition function detects it: a Dirac delta is precisely the distribution supported at the identity of a group. The bow variety, by contrast, is defined whether or not the quiver is good. This, we argue, makes bows the right geometric setting for bad theories, and makes bad theories a natural physical home for bows.

Once the cone is lost, one needs another way to say which theory governs a given vacuum. For an SCFT the answer is built into the moduli space, since the R-symmetry scales it toward its vertex, with weights equal to the dimensions of the chiral operators. In a bad theory the R-symmetry that organizes the infrared is not the one inherited from the ultraviolet, and the moduli space has no such scaling. For bad SQCD the theory at each singular locus was found in \cite{Assel:2017jgo,Assel:2018exy} by taking a suitable limit of the equations of the Coulomb branch. We replace this limit with a map, which we call the ``geometric renormalization group (RG) map'' and denote by $\RG_p$. It assigns to a vacuum $p$ of a branch $\mathcal{M}$ a cone $\RG_p(\mathcal{M})$, and we claim that this cone is the corresponding branch of the theory in the deep infrared at $p$ (Claim~\ref{cl:vacuum}). The mathematics behind it is rather recent: a symplectic singularity looks like a cone near each of its points, as conjectured by Kaledin \cite{Kaledin:2006} and now proven \cite{XuZhuang:2026,Odaka:2026}, and the scaling of the cone is singled out by minimizing a volume, as for the Sasaki--Einstein manifolds of \cite{Martelli:2006yb}. In the mathematical literature $\RG_p(\mathcal{M})$ is the stable degeneration of the singularity, and the cones that it leaves unchanged are the K-semistable ones, the same notion that governs branes at Calabi--Yau cones \cite{Collins:2016icw,Fazzi:2019gvt} (appendix~\ref{sub:kstab}). Its physical reading, and the use we make of it, are to our knowledge new. A branch is that of a single SCFT exactly when it coincides with the cone at one of its vacua, which is the case for good and ugly theories and not for bad ones. A bad theory has instead a finite collection of cones, one for each stratum of its Coulomb branch. For linear unitary quivers each of them is the Coulomb branch of a good quiver accompanied by free twisted hypermultiplets (Proposition~\ref{prop:unitary}), so that no non-Lagrangian theory is ever needed.

There is a third body of work to which this paper is naturally related. 
Extended defects have become a central tool in the study of strongly coupled systems \cite{Billo:2016cpy,Andrei:2018die}, from line defects to the surface defects of 6D theories \cite{Drukker:2020swu,Apruzzi:2024ark}. Impurities and boundaries in critical systems, the RG flows that take place on them \cite{Cuomo:2021rkm,Aharony:2022ntz}, the monotonicity principles that constrain these flows \cite{Jensen:2015swa,Gaiotto:2014gha,Wang:2021mdq}, their endpoints, and what happens when two of them are brought close to each other \cite{Bachas:2007td,Diatlyk:2024fusion,Cuomo:2024cusp,Cuomo:2026lightcone}, are under active study. The five-branes of a bow are objects of this kind for a 4D conformal theory, $\mathcal{N}=4$ super Yang--Mills (SYM), and following \cite{Cherkis:2011ee} we call them \emph{impurity walls}. The two types play different roles. A D5-brane is an impurity in the proper sense: it lives on a single gauge bundle, to which it adds localized matter \cite{Karch:2000gx,DeWolfe:2001pq,Erdmenger:2002ex} or whose rank it changes through a Nahm pole. For this wall supersymmetric observables have been computed exactly by localization, and compared with holography \cite{Robinson:2017sup,Wang:2020seq}. An NS5-brane divides the gauge bundle in two, and separates two different theories. A bow is a collection of such walls at finite separation, and the 3D theories of this paper are what the walls fuse into at low energies. Supersymmetry makes this fusion exactly computable at the level of the vacua. The moduli space, as a holomorphic symplectic variety, does not depend on the separations; only its metric does. And walls can fuse to a wall that is transparent. The identity wall is the cleanest case: the S-duality wall and its inverse fuse to the trivial wall, whose partition function is a Dirac delta and whose moduli space is $T^*\GL(N,\C)$. This suggests reading the Dirac deltas of a bad theory in general as the mark of a fused wall that is partly transparent, in line with the dualization algorithm, where the deltas appear when identity walls collide \cite{Giacomelli:2023ums}. Our walls are not lines, and we make no use of the methods of that literature; the point is only that bows provide a supersymmetric and solvable instance of some of its questions.

A large part of what follows is a synthesis. The geometry of the moduli spaces of 3D $\mathcal{N}=4$ theories, the definition and the structure theory of bow varieties, the frame decomposition of partition functions, and the decay and fission of quivers \cite{Bourget:2023dkj,Bourget:2024mgn} are in the literature, some in physics and some in mathematics, and they have been developed largely independently of one another. For the benefit of readers from either community, we collect them in a single language, with precise references, and we claim \emph{no} originality for them. The common language yields statements that can be checked on one side with the tools of the other; they are collected in Table~\ref{tab:dictionary}. The stratification theorem of Nakajima--Takayama, read physically, gives the good theory at every vacuum of a bad linear quiver, and with it the outcome of the decay algorithm.\footnote{That in affine type $A$ the decay and fission algorithm of \cite{Bourget:2023dkj,Bourget:2024mgn} reproduces the stratification of \cite{Nakajima:2016hyt} was communicated to one of us by its authors, see \cite[App.~C]{Fazzi:2023ulb}. The algorithm is formulated for good quivers; what we add is the case of bad ones (section~\ref{sub:magnetic}).} The action of the global symmetry on the same variety gives, conjecturally, the frames: how many there are, which monopole operators condense in each, and which free fields accompany them. This is a prediction for the electric dualization algorithm, which can be run on any unitary quiver. Conversely, the algorithm makes predictions about the orbits of a torus on bow varieties, a question that to our knowledge has not been studied in the mathematical literature when the torus has no fixed points.

The synthesis is also the first step of a longer program. When D3-branes end on D5-branes, the brane system is not described at low energies by a familiar 3D quiver gauge theory. In a companion paper \cite{bows2} we will construct 3D $\mathcal{N}=4$ theories in the ultraviolet whose Higgs branches are bow varieties, and use them to follow mirror symmetry for bad theories from the sigma model on the moduli space all the way to the ultraviolet, and not only at the infrared fixed points. The identification of the moduli spaces of bad theories with bow varieties is the starting point of that construction, and appendix~\ref{sub:4DEFT} prepares it by rewriting the 4D theory with walls in 3D language.

Bow varieties have appeared elsewhere in connection with 3D physics, and two such appearances are directly relevant. The authors of \cite{Ishtiaque:2022bck} obtain the defining equations of bow varieties as the vacuum equations of $\Omega$-deformed 4D $\mathcal{N}=4$ SYM in the presence of half-BPS impurity walls, reduced to a 2D BF theory, and relate the resulting algebras to line operators in 4D Chern--Simons theory and to integrable spin chains; the Nahm-with-impurities presentation that we use in section~\ref{sec:COHS} goes back to \cite{Cherkis:2011ee}. On the mathematical side, the equivariant geometry of $A$-type bow varieties, including torus fixed points, tangent weights, characteristic classes and stable envelopes, has been developed in \cite{Rimanyi:2020tvh,Stroppel:2023}, with 3D mirror symmetry realized combinatorially by exchanging $\mathrm{x}$-points with arrows.\footnote{For affine type $A$ the mirror pairs have recently been shown to satisfy Goresky--MacPherson duality \cite{Lyu:2026gm}.} In Cherkis' formulation this exchange is the \emph{reciprocity} between a bow and its dual \cite{Cherkis:2010bn}. In the gauge theory with impurity walls it is electric-magnetic duality \cite{Cherkis:2011ee}, that is, the S-duality of the brane configuration that underlies mirror symmetry of quivers \cite{Hanany:1996ie}. Most recently, \cite{Nakajima:2026jee} constructs the actions of nonabelian symmetries on bow varieties, shows that Hanany--Witten transitions commute with them and with the scaling action, and identifies the Coulomb branches of linear quivers that end on a symplectic node with bow varieties of type $D$. 

\subsection{Summary of results}
\label{sub:summary}

Beyond this synthesis, whose length we hope is justified by its usefulness, the new results of this paper are the following.
\begin{itemize}
	\item We conjecture that the frames of a bad theory are the orbits of the global symmetry that preserve the most symmetry within each stratum of its Coulomb branch (Conjecture~\ref{conj:frames}). These orbits are defined geometrically, with no reference to the partition function. The conjecture expresses the number of frames, the arguments of their Dirac deltas, their free fields, and their good theories in terms of the geometry, and it can be tested on any unitary quiver of type $A$ for which the frames are known (Table~\ref{tab:dictionary}). In our three examples every delta, every free field, and every shifted FI parameter of the known frames is accounted for in this way. Each condition in the definition has a physical meaning (section~\ref{sub:orbitproperties}). The deltas are the contributions of the Goldstone bosons of the symmetries broken along the orbit, and of their superpartners. A vacuum from which a symmetry can be restored lies on the moduli space of a more symmetric one, and needs no frame of its own. In particular, a theory whose Coulomb branch is a cone has a single frame.
    \item We introduce the geometric RG map $\RG_p$, which assigns to each vacuum $p$ of a moduli space the cone of the theory in the deep infrared at $p$, whether or not the moduli space is itself a cone (Claim~\ref{cl:vacuum} and appendix~\ref{sub:rg}). It turns the recent proof of a conjecture of Kaledin \cite{XuZhuang:2026,Odaka:2026} into a physical tool. We use it to show that the tangent cone gives the wrong infrared theory in general (Example~\ref{ex:tangentmain}), and to characterize the theories whose partition function is an ordinary function, ugly ones included (section~\ref{sub:frames}).
    \item We observe that $\RG_p$ is the stable degeneration of the mathematical literature, whose fixed points are the K-semistable cones that govern branes at Calabi--Yau cones \cite{Collins:2016icw,Fazzi:2019gvt}, and we compare with chiral ring stability \cite{Benvenuti:2017lle} and with $F$-maximization (appendix~\ref{sub:kstab}).
	\item We describe the moduli spaces of several bad and broken theories as explicit bow varieties, with their strata, their slices and the orbits of the global symmetry: the identity wall, SQCD with any number of colors and flavors, and a sphere with one full and two simple punctures in class $\mathcal{S}$ (section~\ref{sec:examples}).
	\item We show that the nested structure of the Coulomb branch of bad SQCD found in \cite{Assel:2017jgo} follows, for all ranks, from the stratification theorem of \cite{Nakajima:2016hyt}, and we relate the strata to the decay and fission of quivers \cite{Bourget:2023dkj,Bourget:2024mgn} (section~\ref{sec:other}).
	\item We give a brane interpretation of the Nahm pole and of the Hurtubise normal form, on which the algebraic description of bow varieties \cite{Nakajima:2016hyt,Takayama:2015,Takayama:2016} rests (section~\ref{subsub:branes}).
	\item We show that an equivalence between two descriptions of a bad Higgs branch of class $\mathcal{S}$ conjectured in \cite{Gaiotto:2011xs}, which involves bows, is an instance of the Hanany--Witten transition (section~\ref{sub:trinion}).
\end{itemize}
We develop these ideas through three examples. The first and the third are broken in the sense of \cite{Comi:2025bad}; the second covers the whole range from good to evil.
\begin{enumerate}
\item \textbf{The identity wall.} The theory $T[\U(N)]\bowtie T[\U(N)]$, i.e.\ that obtained by gauging the diagonal $\U(N)$ Higgs branch flavor symmetry of two $T[\U(N)]$ tails, has an underbalanced central node, which sees only $2N-2$ fundamental flavors, and is bad. Its partition function is the identity distribution, and in this sense the theory ``is just $\id$''.\footnote{In the words of \cite[Sec.~4.3]{Mekareeya:2017jgc}, two copies of $T[\SU(N)]$ glued together ``disappear''.} Geometrically we identify its Coulomb branch with the bow variety $T^*\GL(N,\C)$, which is smooth, carries no distinguished cone point, and is the unit for the gluing along the Coulomb branch of section~\ref{sub:conventions}, see \eqref{eq:unit}. On partition functions the unit is the identity insertion of \cite[Sec.~3.2]{Comi:2025bad}. The $N!$ frames of \cite{Comi:2025bad} are the $N!$ elements of the Weyl group, in accordance with \eqref{eq:framecount}. This is the same object that appears in the 2D TQFT of Moore--Tachikawa \cite{Moore:2011ee} as the value $\eta_{G}$ assigned to the cylinder, and the badness of the corresponding star-shaped quiver was already noted in \cite{Gaiotto:2011xs}.\footnote{In \cite{Gaiotto:2011xs} the corresponding space is denoted $I(\mathcal{A})$: it is the Higgs branch of the 6D theory of type $A_{N-1}$ on a sphere of area $\mathcal{A}$ with two full punctures, obtained as the moduli space of solutions to Nahm's equations on a segment, and as a holomorphic symplectic manifold it is $T^*\SU(N)_\C$ \cite[Sec.~2.2]{Gaiotto:2011xs}. Two copies joined by a bifundamental hypermultiplet $B$, namely the hyperk\"ahler quotient $I(\mathcal{A}')\times B\times I(\mathcal{A}'')/\!\!/\!\!/\,\SU(N)^2$, give the Higgs branch at finite area of the sphere with two full and one simple puncture, and this is where the connection with the bow construction is made \cite[Sec.~3.6]{Gaiotto:2011xs}.}

\item \textbf{SQCD.} For $\U(N)$ with $F$ fundamental hypermultiplets the trichotomy of \cite{Gaiotto:2008ak} is governed by $F$ vs. $2N$. When the theory is good, $F\geq 2N$, the bow diagram admits a cobalanced presentation, and the Coulomb branch is a Nakajima quiver variety. When the theory is ugly, $F=2N-1$, or bad, $F<2N-1$, no such presentation exists. In the ugly case the Coulomb branch is still a cone, that of a good theory times a free twisted hypermultiplet. In the bad case it is not. On the partition function side this is the regime in which frames proliferate \cite{Giacomelli:2023ums}: for $N\leq F\leq 2N-1$ there is a distinguished frame, the good $\U(F-N)$ SQCD, that carries no delta, whereas for $F<N$, the \emph{evil} case, every frame carries one. The distinguished frame is the Seiberg-like dual of \cite{Yaakov:2013fza}, which by \cite{Assel:2017jgo} describes the theory at one vacuum of its Coulomb branch and not globally. We match this stratification against the geometry of the corresponding bow, and in particular against the criterion that a bow diagram gives a nonempty variety if and only if the associated brane system is supersymmetric \cite{Gaibisso:2025}.

\item \textbf{Class $\boldsymbol{\mathcal{S}}$.} Our third example is the Higgs branch of the 6D theory of type $A_{N-1}$ on a sphere with one full and two simple punctures. This is a bad configuration of class $\mathcal{S}$, whose geometry at finite area was studied in \cite{Gaiotto:2011xs}, and whose mirror star-shaped quiver was found to be broken in \cite{Comi:2025bad}. We identify it with a bow variety with a single arrow. It is smooth, and two Hanany--Witten transitions bring it to the form conjectured in \cite{Gaiotto:2011xs}, in which a $\U(2)$ subgroup of the flavor symmetry and a hypermultiplet in its doublet are manifest. The $N!/2$ frames are the elements of the Weyl group of $\U(N)$ modulo that of the unbroken $\U(2)$, again in accordance with \eqref{eq:framecount}.
\end{enumerate}
Two remarks on scope. We do not attempt to recognize a broken theory from its Lagrangian, a problem left open already in \cite{Comi:2025bad}; we take the physical classification as input, and describe what it corresponds to on the Coulomb branch. The failure of conicality, on the other hand, is not a pathology of the bow construction. Hanany--Witten transitions act on bow varieties as isomorphisms of Poisson varieties (Theorem~\ref{thm:HW}), so an entire equivalence class of brane diagrams is described by \emph{one} geometry.

\subsection{Outline}
\label{sub:outline}

Section~\ref{sec:geom} collects what we need about the vacua of 3D $\mathcal{N}=4$ theories: strata, slices, the theory that governs each vacuum, and the trichotomy of good, bad, and ugly theories. Section~\ref{sec:COHS} explains why the Coulomb branch of a unitary quiver is a bow variety. We describe a quiver as 4D SYM with impurity walls, write down the vacuum equations of the walls, Nahm poles included, and apply S-duality; we also discuss the walls as impurities and interfaces, together with their fusion. Section~\ref{sec:bows} is about bow varieties themselves, and states the results on which the rest of the paper relies: the reduction to finitely many matrices, Hanany--Witten transitions, the relation to quiver varieties, the local models and their collapse on monotonic bows, the brane interpretation of the Nahm pole, the symmetries, and the stratification theorem, from which we read off the good theory at each vacuum of a unitary quiver. Section~\ref{sec:other} is about frames. We recall the frame decomposition of the partition function, propose that the frames are certain orbits of the global symmetry, explain what singles out these orbits physically, compare with the decay and fission of quivers, and collect the outcome in a dictionary. Section~\ref{sec:examples} contains the three examples, and section~\ref{sec:conc} lists some directions for future work. Proofs and technical material are in the appendices. Appendix~\ref{app:geom} develops the dictionary between 3D $\mathcal{N}=4$ theories and the geometry of their moduli spaces. It also relates the map $\RG_p$ to K-stability, to chiral ring stability, and to $a$- and $F$-maximization. Appendix~\ref{sec:math} contains the mathematics of bow varieties, in the linear-algebraic description of Takayama and Nakajima--Takayama, in terms of both normal forms and triangles. Appendix~\ref{sub:4DEFT} derives the description of bow varieties by finitely many matrices from physics: it rewrites the 4D theory with walls as a 3D $\mathcal{N}=4$ theory with an infinite-dimensional gauge group, writes down its vacuum equations, and fixes the gauge to arrive at the equations of Nakajima--Takayama.

\subsection{Conventions}
\label{sub:conventions}

As customary, groups are written in roman capital type and their Lie algebras in lowercase fraktur: $\U(N)$ and $\uu{N}$, $\GL(N,\C)$ and $\mathfrak{gl}(N,\C)$. We often drop the field and write $\GL(N)$ and $\mathfrak{gl}(N)$.

Gauge groups in this paper are unitary, $\U(N)$ and not $\SU(N)$, as is natural for D3-branes. In four dimensions the difference is often immaterial, because the abelian factor is free in the infrared and decouples. In three dimensions it does not decouple: each $\U(1)$ factor of the gauge group comes with a topological symmetry and an FI parameter, and the corresponding directions of the Coulomb branch are an essential part of our story. Where the comparison with the literature involves $\SU(N)$, as in section~\ref{sub:trinion}, we say so explicitly. Holomorphic descriptions of moduli spaces involve the complexified gauge group: as a complex variety, a hyperk\"ahler quotient by $\U(N)$ is a holomorphic symplectic quotient by $\GL(N,\C)$ \cite{KempfNess:1979}.

The distinction between group and algebra matters in the following places. The Nahm data, the moment maps, and the matrices $\eta$ and $h$ of section~\ref{sub:localmodels} are elements of a Lie algebra: they are arbitrary square matrices, which need not be invertible. The matrix $u$ of the same section is an element of the group. It is invertible, and this is why the space $T^*\GL(N,\C)=\GL(N,\C)\times\mathfrak{gl}(N,\C)$ has a base that cannot be contracted to a point, and is not a cone. Nilpotent orbits and Slodowy slices live in the Lie algebra, and the representations $\rho$ that label Nahm poles are representations of the Lie algebra $\su{2}$; for these the global form of the group is irrelevant. Of a global symmetry we only use a maximal torus and the Weyl group, which do not depend on its global form, e.g. $\U(N)$ as opposed to $\SU(N)$ or to a quotient by the center. The exceptions are abelian factors that act trivially or decouple; they are discussed below. Finally, the weights $\lambda$, $\mu$, $\kappa$ of section~\ref{sub:strataslices} are weights of the Lie algebra $\mathfrak{sl}(n)$ whose Dynkin diagram is the shape of a linear quiver. This algebra is a bookkeeping device, and it is neither the gauge algebra nor, in general, a symmetry algebra of the theory.

There is one place in which the global form does matter, and it concerns a theory that we use throughout. For a group $G$, the theory $T[G]$ of Gaiotto and Witten \cite{Gaiotto:2008ak} is the S-duality wall of 4D $\mathcal{N}=4$ SYM: placed between the theory with gauge group $G$ and its S-dual, it implements the duality. Its global symmetry is $G\times G^\vee$, with $G^\vee$ the Langlands dual group; one factor acts on the Higgs branch and the other on the Coulomb branch. For $G=\SU(N)$ it is the linear quiver with gauge groups $\U(1),\U(2),\dots,\U(N-1)$ and with $N$ fundamental hypermultiplets at the last node. This theory is its own mirror, and its two branches are both the cone of nilpotent $N\times N$ matrices. The two symmetries have the same Lie algebra $\su{N}$, but as groups they are $\SU(N)$ and $\SU(N)^\vee=\SU(N)/\mathbb{Z}_N\eqqcolon \operatorname{PSU}(N)$. We use instead $T[\U(N)]$, as in \cite{Bottini:2021vms,Comi:2025bad}. It is the same quiver, with $N$ real masses and $N$ FI parameters that are not constrained to add up to zero, and with a contact term that makes mirror symmetry the exchange of the two sets. Since $\U(N)$ is its own Langlands dual, the two sides of the wall are then on the same footing: the symmetry is $\U(N)\times\U(N)$, and its center acts trivially on the moduli space \cite{Gaiotto:2008ak}. When $T[\U(N)]$ is attached to a larger quiver through one of its $\U(N)$ symmetries, it is called a \emph{tail}.

For two theories with a $\U(N)$ symmetry that acts on their Higgs branches, we write $\mathcal{T}_1\bowtie\mathcal{T}_2$ for the theory obtained by gauging the diagonal $\U(N)$ with a 3D $\mathcal{N}=4$ vector multiplet; in \cite{Comi:2025bad} this is the gluing, or fusion, of the two theories along their Higgs branches.\footnote{The notation is not standard. (We borrow the symbol from relational algebra, where it denotes the join of two tables along a common column.) It is known as a bow tie, pun intended.} (There is also a gluing along the Coulomb branch, in which the diagonal $\U(N)$ of two topological symmetries is gauged \cite{Comi:2025bad}. We do not introduce a symbol for it, because on Coulomb branches $\mathcal{M}_i$ it is simply the holomorphic symplectic quotient $(\mathcal{M}_1\times\mathcal{M}_2)/\!\!/\!\!/\,\GL(N,\C)$, that is, the joining of two bow diagrams along a segment with $N$ D3-branes. For two copies of $T[\U(N)]$ the two gluings are exchanged by mirror symmetry, and both give the identity wall. With special unitary groups they would gauge groups that are Langlands dual to each other, $\SU(N)$ and $\SU(N)/\mathbb{Z}_N$.) The basic example is $T[\U(N)]\bowtie T[\U(N)]$, the S-duality wall composed with its inverse. Its partition function is the \emph{identity wall} \cite{Bottini:2021vms}, a name that we also use for the theory itself. We reserve the name \emph{trivial wall} for the absence of any wall, which is what the identity wall becomes at low energies (section~\ref{sub:walls}). Here the choice between $\U(N)$ and $\SU(N)$ changes the answer. The Coulomb branch of the identity wall is $T^*\GL(N,\C)$ (section~\ref{sub:identity}), whereas the corresponding space of class $\mathcal{S}$, which is built on special unitary groups, is $T^*\SL(N,\C)$ \cite{Gaiotto:2011xs}. The two differ by a factor $T^*\C^\times$, up to a quotient by $\mathbb{Z}_N$, because $\GL(N,\C)=(\SL(N,\C)\times\C^\times)/\mathbb{Z}_N$. Abelian factors of this kind are the only trace of the global form in what follows, and we point them out where they occur.

As for the rest of the notation, $V^\vee$ is the dual of a vector space $V$, so that $(\C^n)^\vee$ is the space of row vectors if $\C^n$ is that of column vectors; $\C^\times$ is the multiplicative group of nonzero complex numbers; $T^*X$ is the cotangent bundle of $X$; and $H<G$ means that $H$ is a subgroup of $G$. We write $\mathcal{O}$ for operators, $\mathbb{O}$ for nilpotent orbits, and $\Gamma$ for orbits of the torus of global symmetries. A \emph{twisted} hypermultiplet is a hypermultiplet in which the two $\SU(2)$ factors of the R-symmetry are exchanged; the free fields on a Coulomb branch are of this kind. In partition functions, $s_b$ is the double sine function, in the conventions of \cite{Comi:2025bad}; it is related to the hyperbolic gamma function with periods $ib$ and $ib^{-1}$ by $s_b(x)=\Gamma_h\big(\tfrac{iQ}{2}-x\big)$.

\section{Vacua of 3D \texorpdfstring{$\mathcal{N}=4$}{N=4} theories: strata and slices}
\label{sec:geom}

This section collects what we need about the vacua of a 3D $\mathcal{N}=4$ theory, good or bad: the structure of a branch of the moduli space, the theory that governs each of its vacua, and the trichotomy of good, bad, and ugly theories. The general facts have precise mathematical formulations, which are given with their proofs in appendix~\ref{app:geom}; nothing in the main text depends on the details.

\subsection{Strata, slices, and the theory at a vacuum}
\label{sub:brief}

A branch $\mathcal{M}$ of the moduli space of vacua, Coulomb or Higgs, is a holomorphic symplectic variety, in general singular. It is a union of finitely many \emph{strata}, each of which is a smooth holomorphic symplectic manifold. Physically, a stratum is a connected family of vacua with the same low-energy physics. Its dimension counts the massless hypermultiplets that parameterize it, which on the Coulomb branch are twisted hypermultiplets, and the geometry transverse to it, the \emph{slice}, encodes the interacting degrees of freedom that remain \cite{Bourget:2019aer}. The strata are partially ordered by the inclusion of their closures. The smaller a stratum, the more interacting degrees of freedom remain on it.

\begin{figure}[t]
	\centering
\begin{tikzpicture}[scale=1.1, font=\footnotesize, lab/.style={font=\scriptsize}, ttl/.style={font=\footnotesize}]
  \definecolor{strat}{RGB}{0,114,178}
  \definecolor{orbit}{RGB}{213,94,0}
  \begin{scope}
    \node[ttl] at (0,2.55) {(a) one SCFT};
    \draw[line width=0.7pt] (0,0) -- (-1.1,1.75) (0,0) -- (1.1,1.75);
    \draw[line width=0.7pt] (0,1.75) ellipse (1.1 and 0.24);
    \draw[strat, line width=1.1pt] (0,0) -- (0.42,1.56);
    \fill (0,0) circle (1.6pt);
    \node[lab, anchor=north] at (0,-0.1) {vertex};
    \node[lab, text=strat, anchor=west] at (1.05,0.9) {a stratum};
    \draw[strat, line width=0.3pt] (1.05,0.9) -- (0.3,1.0);
  \end{scope}
  \begin{scope}[shift={(4.9,0)}]
    \node[ttl] at (0,2.55) {(b) a vacuum $p$ on a stratum};
    \draw[strat, line width=1.1pt] (-1.7,0.35) -- (1.7,0.35);
    \node[lab, text=strat, anchor=west] at (1.75,0.35) {$\mathcal{L}$};
    \draw[line width=0.7pt] (0,0.35) -- (-0.6,1.6) (0,0.35) -- (0.6,1.6);
    \draw[line width=0.7pt] (0,1.6) ellipse (0.6 and 0.15);
    \fill (0,0.35) circle (1.6pt);
    \node[lab, anchor=north] at (0,0.25) {$p$};
    \node[lab, anchor=west] at (0.65,1.35) {slice $\mathcal{S}_p$};
    \node[lab, anchor=north, align=center] at (0,-0.25) {free fields along $\mathcal{L}$,\\ an SCFT from $\mathcal{S}_p$};
  \end{scope}
  \begin{scope}[shift={(9.8,0.9)}]
    \node[ttl] at (0,1.65) {(c) a bad theory};
    \draw[line width=0.7pt] plot[domain=-0.9:0.9, samples=40] ({-sqrt(0.14+0.62*\x*\x)},{\x});
    \draw[line width=0.7pt] plot[domain=-0.9:0.9, samples=40] ({sqrt(0.14+0.62*\x*\x)},{\x});
    \draw[line width=0.7pt] (0,0.9) ellipse (0.8 and 0.17);
    \draw[line width=0.7pt] (-0.8,-0.9) arc[start angle=180, end angle=360, x radius=0.8, y radius=0.17];
    \draw[line width=0.4pt, dashed] (0.8,-0.9) arc[start angle=0, end angle=180, x radius=0.8, y radius=0.17];
    \draw[orbit, line width=1.2pt] (-0.374,0) arc[start angle=180, end angle=360, x radius=0.374, y radius=0.09];
    \draw[orbit, line width=0.6pt, dashed] (0.374,0) arc[start angle=0, end angle=180, x radius=0.374, y radius=0.09];
    \node[lab, text=orbit, anchor=west] at (0.95,0) {closed orbit};
    \draw[orbit, line width=0.3pt] (0.95,0) -- (0.42,0);
    \node[lab, anchor=north] at (0,-1.15) {no vertex};
  \end{scope}
\end{tikzpicture}
	\caption{(a) A branch of an SCFT is a cone. Its vertex is the superconformal vacuum, and the other strata end on it. (b) In general, a vacuum $p$ on a stratum $\mathcal{L}$ sees free fields along the stratum and an SCFT whose branch is the cone of the slice $\mathcal{S}_p$. (c) The Coulomb branch of a bad theory has no vertex. A closed orbit of the global symmetry takes its place, and it will be identified with a frame of the partition function in section~\ref{sub:frames-orbits}.}
	\label{fig:vacua}
\end{figure}
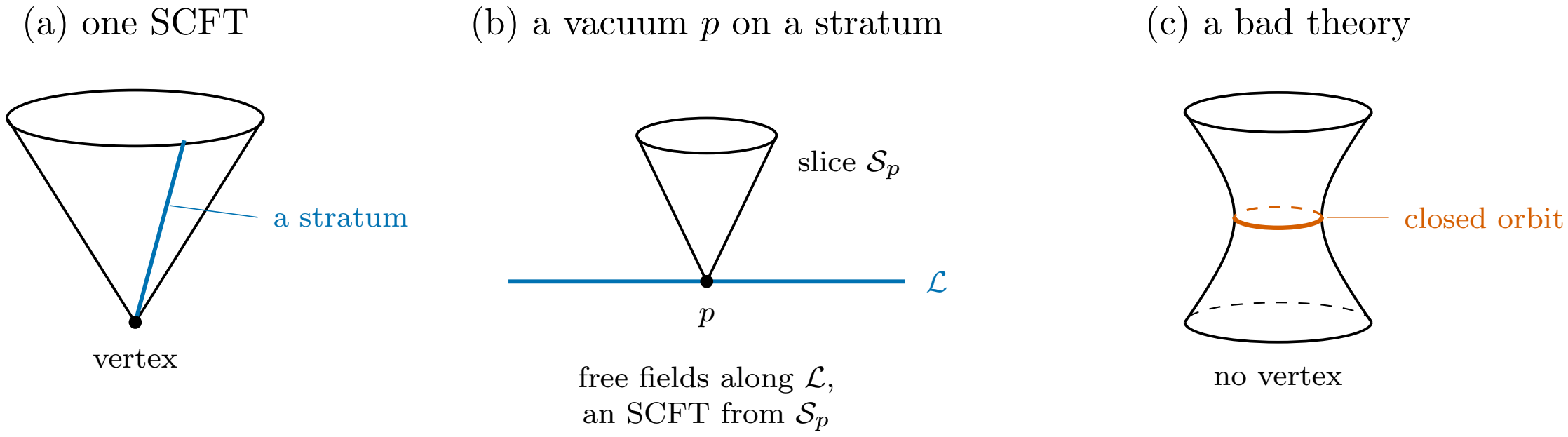

The R-symmetry acts on $\mathcal{M}$. If $\Omega$ is the holomorphic symplectic form and $\mathcal{O}$ a chiral operator of R-spin $\Delta$, which in an SCFT is its dimension, the action is
\begin{equation}\label{eq:scaling}
	\Omega\;\longmapsto\;t^2\,\Omega\ ,\quad \mathcal{O}\;\longmapsto\;t^{2\Delta}\,\mathcal{O}\ ,\quad t\in\C^\times\ .
\end{equation}
We say that such an action is \emph{good} if every operator other than the identity has positive weight. There is then a single fixed point, to which every other point flows as $t\to0$, and $\mathcal{M}$ is a cone with this point as its vertex (figure~\ref{fig:vacua}a). This is the situation for the branches of an SCFT, where $\Delta\geq\tfrac12$ by unitarity and the vertex is the superconformal vacuum. For a general theory there is no preferred point and no preferred scaling.

In general only a local statement survives, which associates a cone with every vacuum (figure~\ref{fig:vacua}b).

\begin{claim}[The theory at a vacuum]\label{cl:vacuum}
Let $p$ be a vacuum in a stratum $\mathcal{L}$ of a branch $\mathcal{M}$, and let $\mathcal{S}_p$ be the slice to $\mathcal{L}$ at $p$.
\begin{enumerate}
\item There is a cone $\RG_p(\mathcal{M})$, determined by the geometry of $\mathcal{M}$ near $p$, which is the corresponding branch of the theory in the deep infrared at $p$. It depends only on the stratum.
\item $\RG_p(\mathcal{M})\cong\C^{\dim\mathcal{L}}\times\RG_p(\mathcal{S}_p)$. The first factor is the branch of $\tfrac12\dim_\C\mathcal{L}$ free hypermultiplets, and the second is that of an SCFT $\mathcal{T}_p$.
\item $\mathcal{M}\cong\RG_p(\mathcal{M})$ if and only if $\mathcal{M}$ has a good action of the form \eqref{eq:scaling} with $p$ as its fixed point.
\end{enumerate}
\end{claim}
We call $\RG_p$ the geometric RG map. The cone $\RG_p(\mathcal{M})$ is obtained by zooming in on $p$. The scaling used for this is not the naive one, which would give the tangent cone and in general the wrong answer, but the one singled out by the local geometry as the minimizer of a normalized volume. That such a scaling exists was conjectured by Kaledin \cite{Kaledin:2006,kaledin_geometry_2008}, and it has been established recently \cite{namikawa_canonical_2026,XuZhuang:2026,Odaka:2026}. In the mathematical literature the resulting cone is the stable degeneration of the singularity at $p$; its relation to K-stability, and to the extremization principles of theories with four supercharges, is discussed in appendix~\ref{sub:kstab}. The definition is given in appendix~\ref{sub:rg}. The mathematical content of the Claim is Theorem~\ref{thm:rg} there, and its physical content, the identification of the cone with the infrared theory, is Claim~\ref{prop:slice}. Part (3) is the geometric meaning of flowing to a single SCFT. It is what fails for a bad theory (figure~\ref{fig:vacua}c). For the Coulomb branch of a general gauge theory the transverse slice to a stratum is identified in \cite{Webster:2026leaves}, from the local description of \cite{Webster:2026geometry}: it is the Coulomb branch of the theory that remains after Higgsing, whenever that theory is good.

\begin{example}[SQED with $n\geq3$ electrons, or why not the tangent cone]\label{ex:tangentmain}
The Coulomb branch of $\U(1)$ with $n\geq3$ flavors is the surface $xy=z^n$, where $x$ and $y$ are the monopole operators of charge $\pm1$ and $z$ is the scalar of the vector multiplet. It is a cone for the scaling with weights $(n,n,2)$, twice the dimensions of the three operators, and the cone of Claim~\ref{cl:vacuum} at the origin is the surface itself, as it should be for an SCFT. The tangent cone at the origin, which treats the three generators alike, is instead the reducible surface $xy=0$. Now give one flavor a complex mass $m$, so that the surface becomes $xy=z^{n-1}(z-m)$. The origin is still a singular point, near which $xy\approx-m\,z^{n-1}$. The cone at this vacuum is therefore $\C^2/\mathbb{Z}_{n-1}$, the Coulomb branch of the theory in which the massive flavor has been integrated out, although the surface as a whole is no longer a cone. The monopole operators have dimension $n/2$ in the ultraviolet and $(n-1)/2$ at this vacuum.
\end{example}

\subsection{Good, bad, and ugly}
\label{subsub:gbu}

Following \cite{Gaiotto:2008ak}, a gauge theory is \emph{good} if every nontrivial monopole operator has UV R-spin $\Delta\geq1$, \emph{ugly} if the minimum is $\Delta=\tfrac12$, and \emph{bad} if some have $\Delta<\tfrac12$, hence $\Delta\leq0$. For unitary quivers the nodewise condition $N_{\text{f},i}\geq 2N_{\text{c},i}$ is necessary for goodness but, for quivers of affine Dynkin shape, not sufficient: there exist ``globally bad'' quivers all of whose nodes are balanced \cite{Gaiotto:2011xs,Comi:2025bad}. In the present language the trichotomy is a statement about positivity.

\begin{proposition}\label{prop:gbu}
Consider the action \eqref{eq:scaling} on $\mathcal{M}_\text{C}$ determined by the UV R-symmetry, at vanishing masses.
\begin{enumerate}
\item It is good if and only if the theory is good or ugly.
\item If the theory is ugly, the generators of weight $1$ are free twisted hypermultiplets, which split off.
\item If the theory is bad, no mixing with the Cartan of the topological symmetry makes the action good.
\end{enumerate}
\end{proposition}

\begin{proof}[Sketch of proof]
The ring $\C[\mathcal{M}_\text{C}]$ is spanned by dressed monopole operators, and dressing does not lower the weight, which gives (1). Operators with $\Delta=\tfrac12$ saturate the unitarity bound and are free, which gives (2). For (3), let $V_m$ have $\Delta(m)\leq0$. Since $\Delta(m)=\Delta(-m)$ and $V_{\pm m}$ have opposite topological charge, the weights of $V_m$ and $V_{-m}$ after mixing sum to $4\Delta(m)\leq0$, so they cannot both be positive.
\end{proof}

Parts (1) and (2) have a mathematical counterpart in \cite{Webster:2026leaves}, where good, ugly and bad are defined through this action for any gauge group and matter, and where the Coulomb branch of an ugly theory is shown to be the product of a symplectic vector space and a cone without functions of weight one, assuming a positivity property of sphere correlators announced there.

The two branches behave differently here. At vanishing FI parameters the Higgs branch of a Lagrangian theory is a cone whether the theory is good or bad, because the hypermultiplet scalars have weight $1$. Badness is a property of $\mathcal{M}_\text{C}$, or equivalently of the Higgs branch of the mirror, which is where bow varieties enter.

\begin{remark}[Mirrors need not be Lagrangian]
It is \emph{not} true that a good theory has a Lagrangian mirror. The star-shaped quiver with three full $T[\SU(N)]$ legs is good and Lagrangian, but its mirror is the circle reduction of the $T_N$ theory \cite{Benini:2010uu}, which admits no known Lagrangian description with manifest $\mathcal{N}=4$ supersymmetry for $N\geq3$. Within the class relevant to this paper, however, the situation is uniform: for good $A$-type linear and circular unitary quivers, mirror symmetry acts combinatorially and preserves Lagrangianity \cite{Hanany:1996ie,deBoer:1996ck,Gaiotto:2008ak}.
\end{remark}

\section{From quivers to bows: 4D SYM with impurities}
\label{sec:COHS}

A linear quiver gauge theory in three dimensions is the low-energy limit of a system of D3-branes suspended between five-branes \cite{Hanany:1996ie}. On the D3-branes lives 4D $\mathcal{N}=4$ SYM, and from its point of view the five-branes are walls. In this section we use this description to explain why the Coulomb branch of such a quiver, good or bad, is a bow variety. A system of walls is recorded by a bow diagram (section~\ref{sub:wallsdiagrams}). Its Higgs branch is the space of solutions of the vacuum equations of the 4D theory, which are Nahm's equations with sources and poles (section~\ref{sub:vacuumeqs}). S-duality exchanges the two kinds of wall and the two branches, so that the Coulomb branch of a quiver is the Higgs branch of the S-dual system of walls, in which D3-branes end on D5-branes (section~\ref{sub:sduality}). Spaces of this kind are bow varieties, and section~\ref{sec:bows} is devoted to them. We close with a discussion of the walls as impurities and interfaces, and of what happens when they are brought together (section~\ref{sub:walls}).

\subsection{Walls and bow diagrams}
\label{sub:wallsdiagrams}

Consider the Type IIB configurations of \cite{Hanany:1996ie}: D3-branes that extend along a direction $s$, on which they meet NS5-branes and D5-branes at points. The theory on the D3-branes is 4D $\mathcal{N}=4$ SYM on $\mathbb{R}^{1,2}\times\mathbb{R}_s$, and each five-brane is a half-BPS \emph{impurity wall} localized at a point of the $s$ axis \cite{Gaiotto:2008ak,Cherkis:2011ee}. Two types occur, and the essential point is that they act differently on the gauge structure. A \emph{D5-type wall} does \emph{not} cut the gauge bundle: there is a single gauge group and a single gauge transformation across the wall. When the number of D3-branes is the same on its two sides, the wall carries a hypermultiplet in the fundamental representation. When it is not, some of the D3-branes end on the D5-brane, and the wall carries no matter at all. An \emph{NS5-type wall} does cut the gauge bundle: the fields and the gauge transformations to the left and to the right of the wall are independent, and the two sides are joined by a bifundamental hypermultiplet.

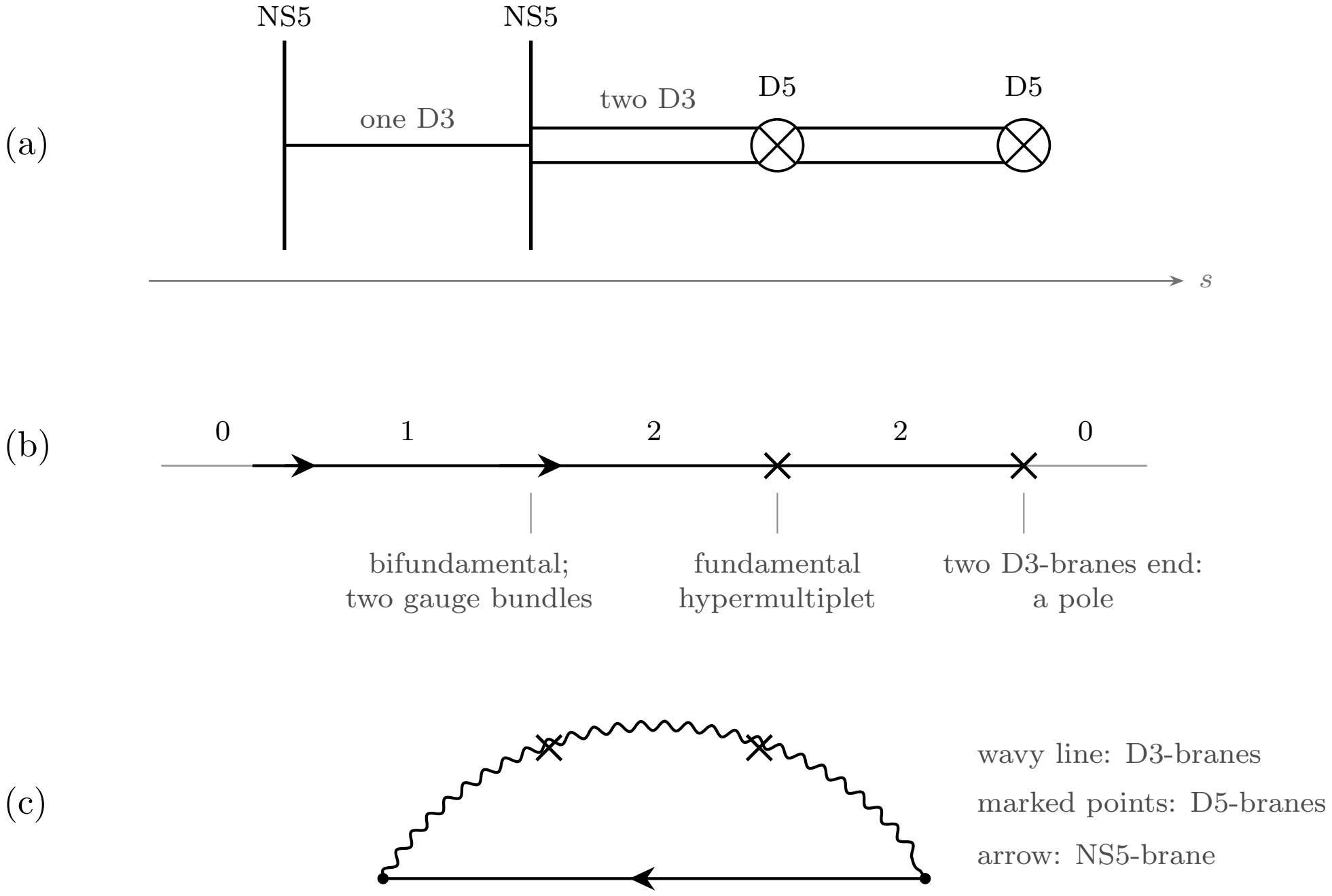
\begin{figure}[t]
	\centering
\begin{tikzpicture}[scale=1.2,
    font=\footnotesize,
    Dfive/.style={cross out, draw=black, line width=0.9pt, minimum size=6pt, inner sep=0pt},
    NSfive/.style={-{Stealth[length=7pt,width=6.5pt]}, line width=0.8pt},
    dl/.style={above=3pt, font=\scriptsize},
    note/.style={font=\scriptsize, text=black!70, align=center},
    lab/.style={font=\scriptsize}]
  \node[anchor=west] at (-0.9,2.6) {(a)};
  \foreach \x in {1.5,3.5} {
    \draw[line width=1pt] (\x,1.75) -- (\x,3.45);
    \node[lab] at (\x,3.65) {NS5};
  }
  \draw[line width=0.8pt] (1.5,2.6) -- (3.5,2.6);
  \draw[line width=0.8pt] (3.5,2.74) -- (7.5,2.74);
  \draw[line width=0.8pt] (3.5,2.46) -- (7.5,2.46);
  \foreach \x in {5.5,7.5} {
    \draw[fill=white, line width=0.7pt] (\x,2.6) circle (0.21);
    \draw[line width=0.7pt] (\x-0.148,2.452) -- (\x+0.148,2.748) (\x-0.148,2.748) -- (\x+0.148,2.452);
    \node[lab] at (\x,3.08) {D5};
  }
  \node[lab, text=black!70] at (2.5,2.82) {one D3};
  \node[lab, text=black!70] at (4.45,2.98) {two D3};
  \draw[-{Stealth[length=4pt]}, black!55, line width=0.5pt] (0.4,1.5) -- (8.8,1.5) node[right, lab] {$s$};
  \node[anchor=west] at (-0.9,0.15) {(b)};
  \draw[black!40, line width=0.5pt] (0.5,0) -- (1.5,0);
  \draw[line width=0.8pt] (1.5,0) -- (7.5,0);
  \draw[black!40, line width=0.5pt] (7.5,0) -- (8.5,0);
  \foreach \x/\dlab in {1.0/0, 2.5/1, 4.5/2, 6.5/2, 8.0/0} \node[dl] at (\x,0) {$\dlab$};
  \foreach \x in {1.5,3.5} \draw[NSfive] (\x-0.26,0) -- (\x+0.26,0);
  \foreach \x in {5.5,7.5} \node[Dfive] at (\x,0) {};
  \draw[black!45, line width=0.4pt] (3.5,-0.22) -- (3.5,-0.55);
  \node[note] at (3.0,-0.95) {bifundamental;\\ two gauge bundles};
  \draw[black!45, line width=0.4pt] (5.5,-0.22) -- (5.5,-0.55);
  \node[note] at (5.5,-0.95) {fundamental\\ hypermultiplet};
  \draw[black!45, line width=0.4pt] (7.5,-0.22) -- (7.5,-0.55);
  \node[note] at (7.9,-0.95) {two D3-branes end:\\ a pole};
  \node[anchor=west] at (-0.9,-2.75) {(c)};
  \draw[line width=0.8pt, decorate, decoration={snake, amplitude=1.3pt, segment length=6.5pt}]
    (2.3,-3.35) .. controls (3.3,-1.75) and (5.7,-1.75) .. (6.7,-3.35);
  \path (2.3,-3.35) .. controls (3.3,-1.75) and (5.7,-1.75) .. (6.7,-3.35)
    node[pos=0.33, Dfive] {} node[pos=0.67, Dfive] {};
  \draw[NSfive] (6.7,-3.35) -- (4.3,-3.35);
  \draw[line width=0.8pt] (4.4,-3.35) -- (2.3,-3.35);
  \fill (2.3,-3.35) circle (1.3pt) (6.7,-3.35) circle (1.3pt);
  \node[note, anchor=west] at (7.0,-2.35) {wavy line: D3-branes};
  \node[note, anchor=west] at (7.0,-2.75) {marked points: D5-branes};
  \node[note, anchor=west] at (7.0,-3.15) {arrow: NS5-brane};
\end{tikzpicture}
	\caption{(a) D3-branes suspended between five-branes; the horizontal direction is $s$, and a D5-brane is a point in the plane of the figure. (b) The corresponding bow diagram (\ref{eq:bowexample}). An arrow is an NS5-brane, a cross is a D5-brane, and the numbers count D3-branes. The three kinds of local structure are indicated: an NS5-brane separates two gauge bundles, a D5-brane crossed by the D3-branes carries a hypermultiplet, and a D5-brane on which D3-branes end produces a pole. (c) The bow of \cite{Cherkis:2008ip} for instantons on the Taub-NUT space, redrawn schematically in the conventions of Cherkis: a wavy line with two marked points, and an arrow that joins its ends. It corresponds to D3-branes on a circle with one NS5-brane and two D5-branes.}
	\label{fig:bowdict}
\end{figure}

A \emph{bow diagram} records such a configuration of walls (figure~\ref{fig:bowdict}).\footnote{Two asides. To the best of our knowledge, the name is due to Cherkis, who calls diagrams of this kind bow diagrams in his construction of instantons on the Taub-NUT space \cite{Cherkis:2008ip}. No reason is given there, but the diagram itself suggests one (figure~\ref{fig:bowdict}c): an interval and an arrow that joins its two ends, like a bow and its string. That a bow diagram also comes with arrows is a bonus. On a lighter note, in Italian a bow is an \emph{arco}, and \emph{archi} are also the strings of an orchestra. Some fine instruments were made in Alassio by G.~B.~Gaibisso (1876--1962), as Tarisio's \href{https://tarisio.com/archive/maker/194/instruments}{Cozio Archive} attests. Fittingly, the name also appears in our bibliography \cite{Gaibisso:2024,Gaibisso:2025,Gaibisso:thesis}; T.~Gaibisso claims no kinship with the luthier.} The direction $s$ is drawn as a line. An NS5-type wall is drawn as an arrow and a D5-type wall as a cross, called an $\mathrm{x}$-point. The walls divide the line into \emph{segments}, and above each segment we write the number of D3-branes on it. These numbers form the \emph{dimension vector} $\mathbf{v}$. We call \emph{interval} the portion of the line between two consecutive arrows, which may consist of several segments.\footnote{Conventions for drawing bows vary. Cherkis draws the intervals as wavy lines, by which name they are known, and the NS5-branes as arrows, and he marks the D5-branes as points on the wavy lines \cite{Cherkis:2010bn}. Nakajima and Takayama replace each arrow by a circle and draw straight lines, with a cross for each marked point \cite{Nakajima:2016hyt}. Rim\'anyi and Shou draw the two kinds of five-brane as lines of opposite slope \cite{Rimanyi:2020tvh}. We draw straight lines, an arrow for an NS5-brane and a cross for a D5-brane, and we use the term wavy line only in appendix~\ref{sec:math}.} For example,
\begin{equation}\label{eq:bowexample}
	0\ \rightarrow\ 1\ \rightarrow\ 2\ \times\ 2\ \times\ 0
\end{equation}
is the diagram of figure~\ref{fig:bowdict}: one D3-brane between two NS5-branes, and two D3-branes that cross a first D5-brane and end on a second one. If the direction $s$ is a circle the bow is of affine type $A$, and otherwise of finite type $A$. We mostly need the latter, with no D3-branes at the far left and at the far right.\footnote{In the terminology of \cite{Blair:2010vh}, a bow of this kind is a Cheshire representation of a circular bow, namely one in which the rank vanishes on part of the circle. The name is not explained there. We take it to allude to the Cheshire Cat, which vanishes and leaves its grin behind: here the D3-branes have vanished from part of the circle.}

At energies below the inverse separations of the walls, a configuration in which no D3-brane ends on a D5-brane is described by a 3D quiver gauge theory, which is read off in the familiar way \cite{Hanany:1996ie}: a gauge group $\U(v)$ for each interval with $v$ D3-branes, a bifundamental hypermultiplet for each arrow, and a fundamental hypermultiplet for each $\mathrm{x}$-point. When D3-branes do end on D5-branes no such description is available in general. Providing one is the purpose of the companion paper \cite{bows2}.

\subsection{Vacuum equations}
\label{sub:vacuumeqs}

We are interested in the Higgs branch of a system of walls: the vacua in which the D3-branes move along the D5-branes, and the hypermultiplets on the walls take expectation values. On a segment with $v$ D3-branes the relevant fields are four functions $T_0,\dots,T_3$ of $s$ with values in the Lie algebra $\uu{v}$ of the gauge group, the Nahm data. The first is the component of the gauge field along $s$, and the other three are the scalars that describe the positions of the D3-branes along the D5-branes. In terms of $\alpha\coloneqq T_0+iT_1$ and $\beta\coloneqq T_2+iT_3$, which take values in $\mathfrak{gl}(v,\C)$, the BPS equations away from the walls are
\begin{equation}\label{eq:nahmmain}
	\frac{d\beta}{ds}+[\alpha,\beta]=0\ ,
\end{equation}
together with a real equation: these are Nahm's equations. Solutions are identified under gauge transformations.

The walls contribute $\delta$-function sources at the D5 walls and matching conditions at the NS5 walls. For configurations in which no D3-brane ends on a D5-brane this can be made completely explicit. The action of the 4D theory with both kinds of walls, Fayet--Iliopoulos parameters included, was written in 3D $\mathcal{N}=2$ superspace in \cite{Cherkis:2011ee}, and the vacuum equations on the branch of interest are the flatness conditions for the auxiliary fields of the 3D $\mathcal{N}=4$ vector multiplet \cite[Sec.~4.1]{Cherkis:2011ee}. For fields that depend only on the coordinate $s$ transverse to the walls, the complex one is \eqref{eq:nahmmain} with sources,
\begin{multline}\label{eq:COSF}
	\frac{d\beta}{ds}+[\alpha,\beta]+\sum_{x}I_{x}J_{x}\,\delta(s-s_x)\ +\\
	+\sum_{e}\Big[\big(D_{e}C_{e}+\nu_e\big)\,\delta(s-s_e^-)-\big(C_{e}D_{e}+\nu_e\big)\,\delta(s-s_e^+)\Big]=0\ ,
\end{multline}
up to the normalization of the fields. Here $(I_x,J_x)$ is the hypermultiplet on the D5 wall at $s_x$, a column and a row vector, and $(C_e,D_e)$ is the bifundamental on the NS5 wall $e$, whose two sides are $s_e^\mp$: the matrix $C_e$ maps the D3-branes on the left of the wall to those on its right, and $D_e$ maps them back. Finally, $\nu_e$ is a complex FI parameter. The real equation is the real Nahm equation with the corresponding real moment maps as sources.

Away from the walls these are Nahm's equations. Across a D5 wall $\beta$ jumps by the complex moment map of the localized hypermultiplet. At an NS5 wall the fields on the two sides are independent, and \eqref{eq:COSF} sets the two boundary values of $\beta$ equal to the two moment maps of the bifundamental, shifted by $\nu_e$. These are the equations that define a bow variety, in the form given in appendix~\ref{sec:math}. The FI parameters can be removed from the interior of each interval by a shift of the fields. They survive only at the NS5 walls, where they are the positions of the NS5-branes in the directions of the Nahm data \cite[Sec.~3.3]{Cherkis:2011ee}. Equation \eqref{eq:COSF} and its real counterpart are the bow equations of \cite{Cherkis:2010bn}, and the reciprocity between a bow and its dual becomes electric--magnetic duality of the gauge theory \cite[Sec.~4.4]{Cherkis:2011ee}.

The analysis of \cite{Cherkis:2011ee} is carried out for \emph{cobalanced} configurations, in which the rank of the gauge group is the same on the two sides of every D5 wall and the Nahm data remain regular there. As we will see in section~\ref{sub:HW}, the moduli spaces of such configurations are Nakajima quiver varieties (Theorem~\ref{thm:cobalanced}), so the construction as it stands cannot reach a bow variety that is not a quiver variety. Bow equations for configurations in which D3-branes end on D5-branes also appear in \cite{Ishtiaque:2022bck}, where the 4D theory with walls is studied in the $\Omega$-background. The aim there is different: bow varieties appear as the phase spaces of line operators of 4D Chern--Simons theory, related to integrable spin chains, and in special cases they are moduli spaces of vacua of 3D $\mathcal{N}=4$ quiver theories.

Our extension is to drop the cobalanced assumption. Allowing D3-branes to end on D5-branes forces the Nahm data to acquire a pole at the corresponding $\mathrm{x}$-point. If $m$ and $n>m$ are the numbers of D3-branes on the two sides, the fields $T_i$ ($i=1,2,3$) behave near the wall as
\begin{equation}\label{eq:nahmpole}
	T_i(s)\ \sim\ \frac{1}{2}\,\frac{\rho_i}{s}+O(s^0)
\end{equation}
in the lower-diagonal $(n-m)\times(n-m)$ block, where $(\rho_1,\rho_2,\rho_3)$ span the $(n-m)$-dimensional irreducible representation of $\mathfrak{su}(2)$. The upper-diagonal $m\times m$ block remains regular, and the off-diagonal blocks vanish as $s^{(n-m-1)/2}$ \cite{Hurtubise:1989,Bielawski:1997,Bielawski:1998}. The local model is then the space $\Hur(m,n)$ of section~\ref{sub:localmodels} instead of $T^*\GL(n,\C)$, and the resulting moduli space is a bow variety whose diagram is not cobalanced. This is the case relevant to every example of section~\ref{sec:examples}.

This is the boundary condition found by Gaiotto and Witten for $m$ D3-branes on one side of a D5-brane and $n>m$ on the other \cite[Sec.~3.4]{gaiotto_supersymmetric_2009}. The wall interpolates between $\U(m)$ and $\U(n)$ SYM, the gauge symmetry at the wall is the diagonal $\U(m)$, and the remaining $n-m$ D3-branes end on the D5-brane as they would in the absence of the others. For $n-m=1$ the representation is trivial and there is no pole. No hypermultiplet lives on such a wall. The entries of the normal form \eqref{eq:normalform} that have no counterpart in the cobalanced case are therefore not localized matter but remnants of the bulk fields, and their brane interpretation is the subject of section~\ref{subsub:branes}.

The space of solutions of these equations, modulo gauge transformations, is the Higgs branch of the system of walls. When no D3-brane ends on a D5-brane it is the Higgs branch of the 3D quiver of section~\ref{sub:wallsdiagrams}, which is not corrected quantum mechanically.

\subsection{S-duality and the Coulomb branch}
\label{sub:sduality}

Consider now a linear quiver with gauge groups $\U(v_1),\dots,\U(v_{n-1})$ and with $w_i$ fundamental hypermultiplets at the $i$-th node. Its brane configuration has $n$ NS5-branes, with $v_i$ D3-branes between the $i$-th and the next, crossed by $w_i$ D5-branes. No D3-brane ends on a D5-brane, and the equations of section~\ref{sub:vacuumeqs} give the Higgs branch of the quiver. Its Coulomb branch is parametrized instead by the positions of the D3-branes along the NS5-branes and by the dual photons. It is not visible in those equations, and in the 3D theory it receives quantum corrections \cite{Seiberg:1996nz,Intriligator:1996ex}.

S-duality of Type IIB string theory exchanges NS5-branes and D5-branes and leaves the D3-branes in place. On the D3-branes it is the S-duality of $\mathcal{N}=4$ SYM, which maps a wall of one type to a wall of the other \cite{Gaiotto:2008ak}, and it exchanges the two branches: the Coulomb branch of a configuration is the Higgs branch of its S-dual \cite{Hanany:1996ie}. The S-dual of our configuration has $n$ D5-branes, with $v_i$ D3-branes between the $i$-th and the next, crossed by $w_i$ NS5-branes. Its bow diagram is
\begin{equation}\label{eq:balancedbow}
	0\ \times\ v_1\ \rightarrow\ \cdots\ \rightarrow\ v_1\ \times\ v_2\ \rightarrow\ \cdots\ \rightarrow\ v_2\ \times\ \ \cdots\ \ \times\ v_{n-1}\ \rightarrow\ \cdots\ \rightarrow\ v_{n-1}\ \times\ 0\ ,
\end{equation}
with $n$ $\mathrm{x}$-points, one for each NS5-brane of the quiver theory, and with $w_i$ arrows between the $i$-th $\mathrm{x}$-point and the next, one for each of its D5-branes. Now the D3-branes do end on the D5-branes. Their number jumps at every $\mathrm{x}$-point, and the fields obey the boundary condition \eqref{eq:nahmpole} there. The Higgs branch of this system of walls is the space of solutions of the equations of section~\ref{sub:vacuumeqs} with these boundary conditions, and this is what is called the bow variety of the diagram \eqref{eq:balancedbow}. We arrive at the statement on which this paper is based: \emph{the Coulomb branch of a linear unitary quiver is the bow variety of the S-dual brane configuration.}

Three comments are in order. First, the argument is physical. It relies on S-duality, and on the fact that a Higgs branch is not corrected. As a mathematical statement, with the Coulomb branch defined as in \cite{Nakajima:2015txa,Braverman:2016wma}, it is a theorem of Nakajima and Takayama \cite{Nakajima:2016hyt}, which holds for circular quivers as well. Second, neither the argument nor the theorem assumes that the quiver is good. When it is, Hanany--Witten transitions bring the S-dual configuration to one in which no D3-brane ends on a D5-brane, and its Higgs branch is that of another quiver; this is mirror symmetry \cite{Hanany:1996ie,Gaiotto:2008ak}. When it is not, no such configuration exists (Corollary~\ref{cor:goodcobalanced}), and there is no mirror quiver. The S-dual system of walls and its Higgs branch exist nonetheless, and they are what we study. Third, the reasoning applies to the diagram of any system of walls: exchanging $\mathrm{x}$-points and arrows exchanges the two branches \cite{Nakajima:2016hyt,Rimanyi:2020tvh}.

\subsection{Impurities, interfaces, and their fusion}
\label{sub:walls}

\begin{figure}[t]
	\centering
\begin{tikzpicture}[scale=1.15, font=\footnotesize, lab/.style={font=\scriptsize}, note/.style={font=\scriptsize, text=black!70, align=center}]
  \definecolor{strat}{RGB}{0,114,178}
  \node[anchor=west] at (-0.9,4.05) {(a)};
  \begin{scope}[shift={(0.6,3.3)}]
    \fill[strat!10] (0,0) rectangle (3.6,1.5);
    \draw[line width=0.9pt, dashed] (1.8,-0.1) -- (1.8,1.6);
    \node[lab] at (1.8,1.82) {D5-type wall};
    \node at (0.9,0.75) {$\U(m)$}; \node at (2.7,0.75) {$\U(n)$};
    \node[note] at (1.8,-0.5) {one gauge bundle: a hypermultiplet ($m=n$)\\ or a pole ($m\neq n$)};
  \end{scope}
  \begin{scope}[shift={(7.2,3.3)}]
    \fill[strat!10] (0,0) rectangle (1.74,1.5);
    \fill[black!8] (1.86,0) rectangle (3.6,1.5);
    \draw[line width=1.3pt] (1.8,-0.1) -- (1.8,1.6);
    \node[lab] at (1.8,1.82) {NS5-type wall};
    \node at (0.87,0.75) {$\U(N_\text{L})$}; \node at (2.73,0.75) {$\U(N_\text{R})$};
    \node[note] at (1.8,-0.5) {two gauge bundles,\\ joined by a bifundamental};
  \end{scope}
  \node[anchor=west] at (-0.9,0.05) {(b)};
  \begin{scope}[shift={(0.6,-0.7)}]
    \fill[strat!10] (0,0) rectangle (1.3,1.5);
    \fill[black!8] (1.3,0) rectangle (2.3,1.5);
    \fill[strat!10] (2.3,0) rectangle (3.6,1.5);
    \draw[line width=1.3pt] (1.3,-0.1) -- (1.3,1.6) (2.3,-0.1) -- (2.3,1.6);
    \node[lab] at (1.3,1.82) {$S$}; \node[lab] at (2.3,1.82) {$S^{-1}$};
    \node at (0.65,0.75) {$\U(N)$}; \node at (2.95,0.75) {$\U(N)$};
    \draw[{Stealth[length=3pt]}-{Stealth[length=3pt]}, line width=0.4pt] (1.3,-0.3) -- (2.3,-0.3);
    \node[lab] at (1.8,-0.52) {$\ell$};
  \end{scope}
  \draw[-{Stealth[length=5pt]}, line width=0.6pt] (4.7,0.05) -- (6.7,0.05);
  \node[note] at (5.7,0.35) {low energies};
  \begin{scope}[shift={(7.2,-0.7)}]
    \fill[strat!10] (0,0) rectangle (3.6,1.5);
    \draw[line width=0.7pt, densely dotted] (1.8,-0.1) -- (1.8,1.6);
    \node[lab] at (1.8,1.82) {trivial wall};
    \node at (0.9,0.75) {$\U(N)$}; \node at (2.7,0.75) {$\U(N)$};
    \node[note] at (1.8,-0.5) {$\delta(X-Y)$ and $T^*\GL(N,\C)$};
  \end{scope}
\end{tikzpicture}
	\caption{(a) The two kinds of wall of 4D $\mathcal{N}=4$ SYM. A D5-type wall is an impurity on a single gauge bundle, whose rank may jump across it. An NS5-type wall separates two gauge bundles, and hence two theories. (b) Walls at finite separation fuse at low energies. The S-duality wall and its inverse, with the S-dual gauge theory between them, fuse to the trivial wall, which is transparent.}
	\label{fig:walls}
\end{figure}
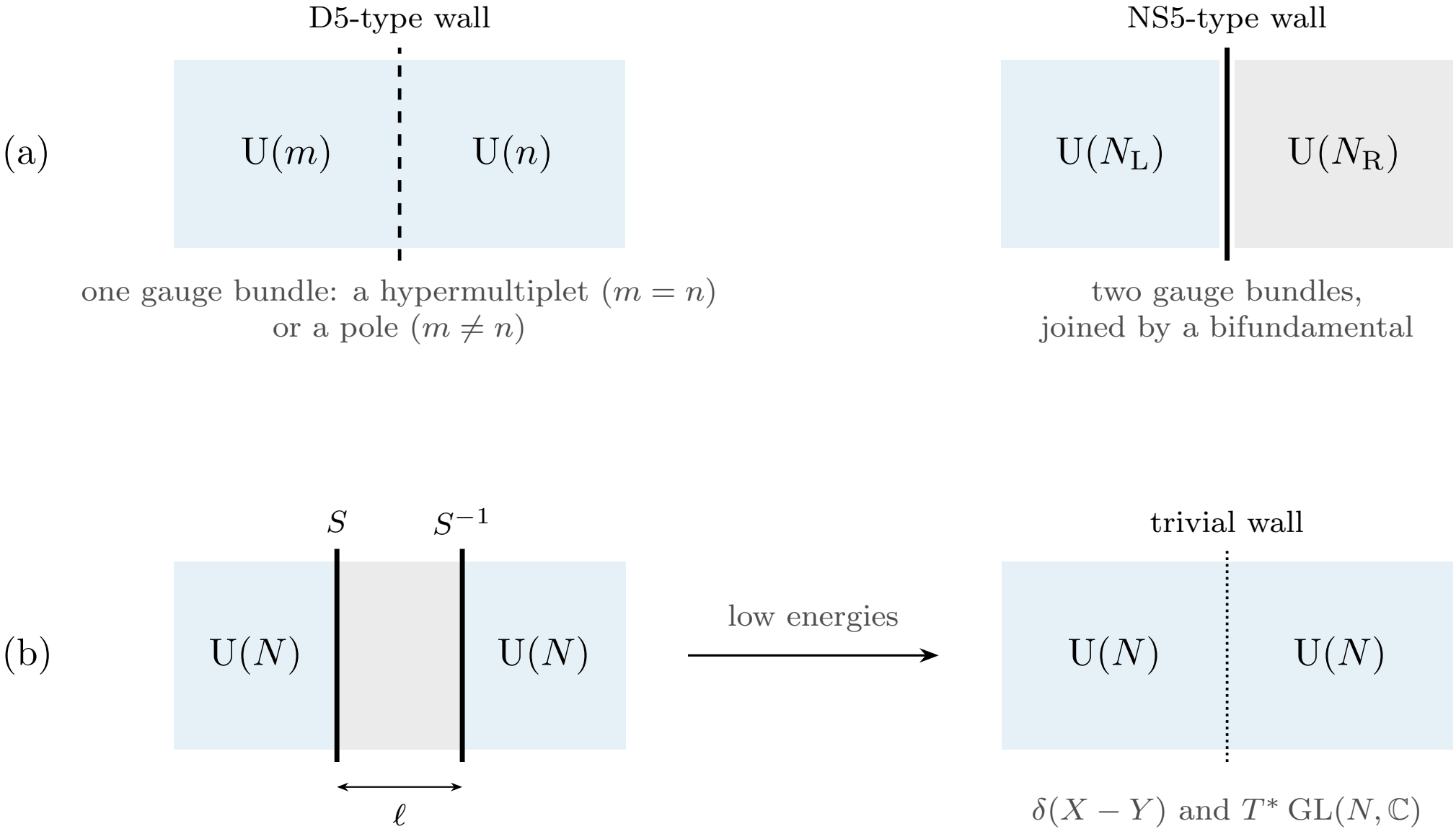

Following \cite{gaiotto_supersymmetric_2009,Gaiotto:2008ak,Cherkis:2011ee} we refer to all of the above as walls, or impurity walls. The two kinds are nevertheless different in nature (figure~\ref{fig:walls}a). A D5-type wall is an impurity in the proper sense. There is a single gauge bundle on its two sides. When the ranks agree, the gauge field is continuous across the wall, which only adds a fundamental hypermultiplet \cite[Sec.~2.6.1]{gaiotto_supersymmetric_2009}; this is the defect conformal field theory of \cite{DeWolfe:2001pq}. When they differ, the smaller bundle is embedded in the larger one, and the remaining fields obey the boundary condition \eqref{eq:nahmpole}. An NS5-type wall instead divides the gauge bundle in two. The gauge groups on its two sides are independent, even when their ranks agree, and communicate only through the bifundamental, so that the wall separates two different theories. In the terminology that has since become standard, a codimension-one object inside a single theory is a \emph{defect}, and one that separates two theories is an \emph{interface}. In a bow diagram, then, the cobalanced $\mathrm{x}$-points are defects and the arrows are interfaces. An $\mathrm{x}$-point with a jump in rank is an interface between theories of different rank, which is nevertheless built on a single bundle.

A bow describes walls at finite distances from one another, and the 3D theory is what remains at energies below the inverse of these distances. In the language of \cite{Diatlyk:2024fusion,Cuomo:2024cusp}, the walls fuse. The configuration is supersymmetric for any values of the separations, and two properties of the fusion can be read off from the bow. First, the separations do not enter the bow variety: they affect the hyperk\"ahler metric of the moduli space, but not the holomorphic symplectic variety. The basic instance is Nahm's equations on an interval of length $\ell$ without walls. The metric of the moduli space depends on $\ell$ through an overall factor, the complex manifold is $T^*\GL(N,\C)$ for every $\ell$, and two adjacent intervals glue to an interval of the total length \cite[Sec.~3.9.1]{gaiotto_supersymmetric_2009}. Second, the result of the fusion need not be an ordinary 3D theory. The interval without walls is completely transparent, and we call it the trivial wall. Its moduli space is $T^*\GL(N,\C)$, which is not a cone (section~\ref{sub:localmodels}). The identity wall of section~\ref{sub:identity} is an example in which nontrivial walls fuse to it (figure~\ref{fig:walls}b).

\section{Bows}
\label{sec:bows}

The Higgs branch of a system of walls is a bow variety. In this section we describe these spaces, and we state the results about them on which the rest of the paper relies. Precise definitions, technical complements and references for the proofs are collected in appendix~\ref{sec:math}.

\subsection{Bow varieties}
\label{sub:primer}\label{sub:combin}

The \emph{bow variety} $\mathcal{M}(\mathbf{v})$ of a bow diagram with dimension vector $\mathbf{v}$ is the space of solutions of the vacuum equations of section~\ref{sub:vacuumeqs}, modulo gauge transformations. In this form it was introduced by Cherkis, to describe instantons on Taub-NUT spaces \cite{Cherkis:2008ip,Cherkis:2009jm,Cherkis:2010bn}.

We will not work with the differential equations. Their solutions are parametrized by finitely many matrices, in two steps \cite{Nakajima:2016hyt}. First, dividing the solutions of the real and complex equations by the unitary gauge group is the same as dividing the solutions of the complex equation alone by the complexified gauge group, provided that only the closed orbits are kept. This is the hyperk\"ahler version of the Kempf--Ness theorem, due to Donaldson for Nahm's equations \cite{Donaldson:1984}. Second, on each segment a complex gauge transformation brings a solution of the complex equation to a normal form, which we describe in section~\ref{sub:localmodels}. Finitely many matrices are left, and the bow variety is a holomorphic symplectic quotient of the space of these matrices by a product of general linear groups, one for each segment (Definition~\ref{def:bowvariety}). It is this finite-dimensional description, due to Takayama and to Nakajima--Takayama \cite{Takayama:2016,Nakajima:2016hyt}, that we use. The lengths of the segments do not enter it. A bow variety also depends on parameters, which are the positions of the five-branes in the transverse directions, such as the $\nu_e$ of \eqref{eq:COSF}; we set them to zero unless otherwise stated.

For us the main property of bow varieties is the one derived in section~\ref{sub:sduality}: the Coulomb branch of a unitary quiver of type $A$, good or bad, is the bow variety of the diagram \eqref{eq:balancedbow} \cite{Nakajima:2016hyt}.

\subsection{Hanany--Witten transitions and cobalanced diagrams}
\label{sub:HW}

When a D5-brane is moved across an NS5-brane a D3-brane is created between them \cite{Hanany:1996ie}. On a bow diagram this is the following operation.

\begin{definition}[{\cite[Sec. 7]{Nakajima:2016hyt}, \cite[Def.~4.20]{Gaibisso:2024}}]
Two bow diagrams are related by a \emph{Hanany--Witten transition} if they differ in a local subdiagram by exchanging the position of an arrow and an adjacent $\mathrm{x}$-point,
\begin{equation}\label{eq:HWrule}
	v^-\ \times\ v\ \rightarrow\ v^+ \qquad\longleftrightarrow\qquad v^-\ \rightarrow\ v'\ \times\ v^+\ ,\qquad v+v'=v^-+v^++1\ .
\end{equation}
Diagrams related by a sequence of such moves are \emph{Hanany--Witten equivalent}.
\end{definition}

\begin{theorem}[{\cite[Prop.~7.1]{Nakajima:2016hyt}, \cite[Thm.~4.22]{Gaibisso:2024}}]\label{thm:HW}
Hanany--Witten equivalent bow diagrams have isomorphic bow varieties, as Poisson algebraic varieties, for all values of the parameters.
\end{theorem}

This is the statement, familiar in physics, that the Hanany--Witten move does not change the theory. It also makes the bow, and not any particular brane diagram, the invariant object: an entire equivalence class is described by one geometry, and a question such as the one we ask next must be asked of the class and not of a representative.

\begin{definition}\label{def:cobalanced}
An $\mathrm{x}$-point is \emph{cobalanced} if the number of D3-branes is the same on its two sides, and a bow diagram is cobalanced if all of its $\mathrm{x}$-points are. Likewise, an arrow is \emph{balanced} if the number of D3-branes is the same on its two sides, and a diagram is balanced if all of its arrows are.
\end{definition}

In a cobalanced diagram no D3-brane ends on a D5-brane. One can then read off a quiver gauge theory in the usual way: a gauge node for each interval, of rank the number of D3-branes on it, bifundamental hypermultiplets for the arrows, and a fundamental flavor for each $\mathrm{x}$-point.

\begin{theorem}[{\cite[Thm.~5.3, Cor.~5.7]{Gaibisso:2024}; affine type $A$ in \cite[Thm.~2.15]{Nakajima:2016hyt}; announced in \cite{Cherkis:2010bn}}]\label{thm:cobalanced}
The bow variety of a cobalanced diagram is isomorphic, as a Poisson variety and for all values of the parameters, to the Nakajima quiver variety of the quiver read off from it. At vanishing parameters it is the Higgs branch of the corresponding quiver gauge theory.
\end{theorem}

Theorem~\ref{thm:cobalanced} is central to the rest of the paper, and it is important to be clear about what it does and does not say. Cobalanced bow varieties are Higgs branches of Lagrangian quiver gauge theories, and hence cones. The converse is not true: a bow variety can be a cone even though no diagram in its Hanany--Witten class is cobalanced, and the ugly theories of section~\ref{sub:sqcd} are examples. Nor is every bow variety a quiver variety: the simplest one that is not is $T^*\C^\times$ \cite[Sec.~3.5]{Gaibisso:thesis}, which is the identity wall of section~\ref{sub:identity} for $N=1$. For a linear quiver, the class of \eqref{eq:balancedbow} contains a cobalanced diagram if and only if the quiver is good (Corollary~\ref{cor:goodcobalanced}). When it is, the diagram is that of the mirror quiver \cite{Hanany:1996ie,Gaiotto:2008ak}. When it is not, the quiver-variety description is unavailable; that the Coulomb branch of a bad quiver is not a cone is a separate statement, Proposition~\ref{prop:gbu}. The balanced condition is the mirror of the cobalanced one. The diagram \eqref{eq:balancedbow} is balanced, because no D3-brane of the quiver theory ends on one of its D5-branes.

Not every bow diagram defines a nonempty variety, and the criterion is again physical.

\begin{theorem}[{\cite{Gaibisso:2025}}]\label{thm:susy}
For affine type $A$, the bow variety of a diagram is nonempty if and only if the corresponding brane configuration is supersymmetric.
\end{theorem}

The condition can be decided from the dimension vector alone, by performing Hanany--Witten transitions (appendix~\ref{sub:nonempty}). It concerns nonemptiness, and not the trichotomy of section~\ref{subsub:gbu}: a supersymmetric configuration may well describe a bad theory, and most of the examples of section~\ref{sec:examples} are of this kind.

\subsection{Local models}
\label{sub:localmodels}

Two spaces serve as local models at an $\mathrm{x}$-point, and they appear repeatedly in what follows. Both consist of pairs $(u,\eta)$ of $n\times n$ matrices of different nature. The first, $u$, is invertible: it is an element of the group $\GL(n,\C)$. The second, $\eta$, is an arbitrary matrix: it is an element of the Lie algebra $\mathfrak{gl}(n,\C)$. In terms of the Nahm data, $\eta$ is the value of $\beta$ in a suitable complex gauge, and $u$ is the complexified gauge transformation that relates the two ends of a segment.

The first local model is $T^*\GL(n,\C)=\GL(n,\C)\times\mathfrak{gl}(n,\C)$, the cotangent bundle of the complexified gauge group, in which the cotangent fiber has been identified with the Lie algebra by means of the trace. It is the moduli space of Nahm data on a segment with $n$ D3-branes and no five-brane, when the gauge transformations at the two ends are kept as symmetries \cite{Kronheimer:1988,gaiotto_supersymmetric_2009}; these act on $u$ by multiplication on the left and on the right. The space is smooth, it has no distinguished point, and it is not a cone, because a rescaling of $\eta$ leaves the whole of $\GL(n,\C)$ fixed. This is the trivial wall of section~\ref{sub:walls}, and gluing it to anything has no effect: if $\mathcal{M}$ is a holomorphic symplectic variety with a Hamiltonian action of $\GL(n,\C)$, then
\begin{equation}\label{eq:unit}
	\big(T^*\GL(n,\C)\times\mathcal{M}\big)/\!\!/\!\!/\,\GL(n,\C)\;\cong\;\mathcal{M}\ ,
\end{equation}
because the moment map equation determines $\eta$, and the group can be used to set $u$ to the identity. At a cobalanced $\mathrm{x}$-point the local model is the product of $T^*\GL(n,\C)$ and of $T^*\C^n$. The second factor is the fundamental hypermultiplet that lives on the D5-brane, with scalars $(I,J)\in\C^n\times(\C^n)^\vee$, a column vector and a row vector (Remark~\ref{rem:TstarGL}).

The second local model is the one at an $\mathrm{x}$-point across which the number of D3-branes jumps from $m$ to $n>m$. There is no hypermultiplet in this case. The model is the subspace $\Hur(m,n)$ of $T^*\GL(n,\C)$ that consists of the pairs $(u,\eta)$ in which $\eta$ has the form
\begin{equation}\label{eq:normalform}
	\eta=\begin{pmatrix} h & 0 & g\\ f& 0 & e_0\\ 0&\id&e\end{pmatrix}
\end{equation}
in the block decomposition $n=m+(n-m-1)+1$ (Definition~\ref{def:hurtubise}). This shape is the so-called Hurtubise normal form of a solution of \eqref{eq:nahmmain} near such a D5-brane, where the solution has a pole as soon as $n-m>1$. The brane interpretation of the pole and of the entries of $\eta$ is the subject of section~\ref{subsub:branes}. The groups $\GL(m,\C)$ and $\GL(n,\C)$ of the two adjacent segments act on $u$ from the two sides, the first through the upper-left block, and their moment maps are $h$ and $u^{-1}\eta\,u$, up to signs. For $m=n$ one sets $\Hur(n,n)=T^*\GL(n,\C)$.

The matrices of the form \eqref{eq:normalform} make up an affine subspace $\mathcal{S}_{m,n}$ of the Lie algebra $\mathfrak{gl}(n,\C)$, which has a simple meaning. Let $Y$ be the nilpotent matrix given by the identity block of $\eta$. It has one Jordan block of size $n-m$ and $m$ blocks of size one, and we denote its orbit under conjugation by $\mathbb{O}_{[n-m,1^m]}$. Recall that, when a nilpotent matrix $Y$ is completed to an $\mathfrak{sl}(2)$-triple $(X,H,Y)$, the \emph{Slodowy slice} to its orbit is the affine space $Y+\ker\mathrm{ad}_X$. It meets the orbit only at $Y$, where it is transverse to it, and it is the standard model for the directions transverse to a nilpotent orbit \cite{Slodowy:1980}. The space $\mathcal{S}_{m,n}$ is a slice of the same kind, in a different gauge: it contains $Y$, it is transverse to the orbit there, and its dimension $m^2+m+n$ is the codimension of the orbit. For $m=0$ it is the space of companion matrices. We will call $\mathcal{S}_{m,n}$ a Slodowy slice as well, so that $\Hur(m,n)=\GL(n,\C)\times\mathcal{S}_{m,n}$.

\subsection{Monotonic bows}
\label{sub:monotonic}
 
The local models of consecutive $\mathrm{x}$-points can be combined, and when the number of D3-branes varies monotonically the result is again a local model of the same kind.
 
\begin{definition}\label{def:monotonic}
An interval of a bow diagram is \emph{monotonic} if the number of D3-branes does not decrease, or does not increase, from one of its ends to the other. A bow diagram is monotonic if all of its intervals are, and a bow variety is monotonic if some diagram in its Hanany--Witten class is.
\end{definition}
 
In other words, between two consecutive NS5-branes the D3-branes may end on the D5-branes or begin on them, but not both. A cobalanced diagram is monotonic, with a constant number of D3-branes on each interval.
 
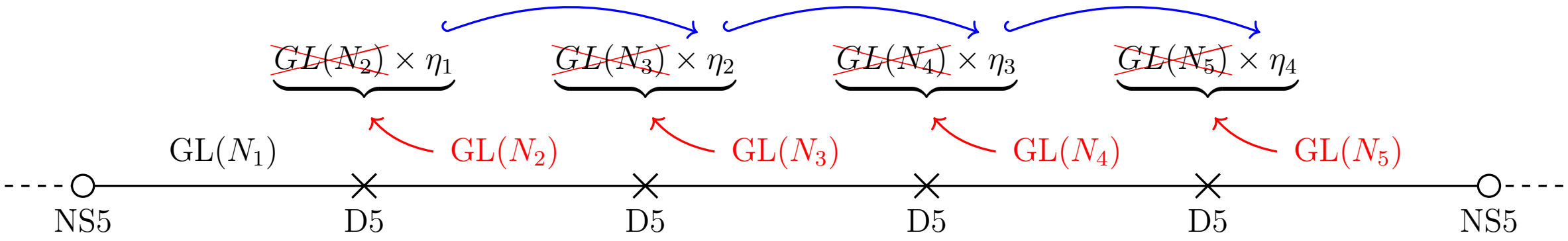
\begin{figure}[htbp]
	\centering
	\resizebox{\textwidth}{!}{%
	\begin{tikzpicture}[
		NS5/.style={circle, draw=black, thick, fill=white, minimum size=8pt, inner sep=0pt},
		D5/.style={cross out, draw=black, thick, minimum size=8pt, inner sep=0pt},
		D3/.style={thick, draw=black},
		gauge/.style={above=2pt, text=red, font=\normalsize},
		gaugeBlack/.style={above=2pt, text=black, font=\normalsize},
		flavor/.style={above=28pt, font=\normalsize}
	]
		\draw[D3, dashed] (0,0) -- (1,0);
		\draw[D3] (1,0) -- (19,0);
		\draw[D3, dashed] (19,0) -- (20,0);
 
		\node[NS5, label=below:{NS5}] (O1) at (1,0) {};
		\node[NS5, label=below:{NS5}] (O2) at (19,0) {};
 
		\node[D5, label=below:{D5}] (X1) at (4.6,0) {};
		\node[D5, label=below:{D5}] (X2) at (8.2,0) {};
		\node[D5, label=below:{D5}] (X3) at (11.8,0) {};
		\node[D5, label=below:{D5}] (X4) at (15.4,0) {};
 
		\node[gaugeBlack]      at (2.8,0)  {$\GL(N_1)$};
		\node[gauge]     (G2)  at (6.4,0)  {$\GL(N_2)$};
		\node[gauge]     (G3)  at (10.0,0) {$\GL(N_3)$};
		\node[gauge]     (G4)  at (13.6,0) {$\GL(N_4)$};
		\node[gauge]     (G5)  at (17.2,0) {$\GL(N_5)$};
 
		\node[flavor] (F2) at (X1) {$\underbrace{\crossedGL{N_2} \times \eta_1}$};
		\node[flavor] (F3) at (X2) {$\underbrace{\crossedGL{N_3} \times \eta_2}$};
		\node[flavor] (F4) at (X3) {$\underbrace{\crossedGL{N_4} \times \eta_3}$};
		\node[flavor] (F5) at (X4) {$\underbrace{\crossedGL{N_5} \times \eta_4}$};
 
		\draw[->, red, thick, shorten >=4pt, shorten <=2pt] (G2.west) to[bend left=20] (F2.south);
		\draw[->, red, thick, shorten >=4pt, shorten <=2pt] (G3.west) to[bend left=20] (F3.south);
		\draw[->, red, thick, shorten >=4pt, shorten <=2pt] (G4.west) to[bend left=20] (F4.south);
		\draw[->, red, thick, shorten >=4pt, shorten <=2pt] (G5.west) to[bend left=20] (F5.south);
 
		\draw[right hook->, blue, thick, shorten >=2pt, shorten <=2pt]
			([xshift=-10pt]F2.north east) to[bend left=20] ([xshift=-16pt]F3.north east);
		\draw[right hook->, blue, thick, shorten >=2pt, shorten <=2pt]
			([xshift=-10pt]F3.north east) to[bend left=20] ([xshift=-16pt]F4.north east);
		\draw[right hook->, blue, thick, shorten >=2pt, shorten <=2pt]
			([xshift=-10pt]F4.north east) to[bend left=20] ([xshift=-16pt]F5.north east);
	\end{tikzpicture}}
	\caption{Telescoping of normal forms on a monotonic interval between two NS5-branes, with $N_1\leq N_2\leq N_3\leq N_4\leq N_5$ D3-branes on its segments. The group of each segment (red) is used to set to the identity the matrix $u$ of the $\mathrm{x}$-point on its left, and its moment map equation then embeds each $\eta_i$ into the next (blue), as in \eqref{eq:nest}. Here the group of the last segment has been used as well, so that what is left is $\eta_4$, on which $\GL(N_1)$ acts through its upper-left block.}
	\label{fig:monotonic_interval}
\end{figure}

Consider a monotonic interval with $n$ segments and with $N_1\leq N_2\leq\dots\leq N_n$ D3-branes on them. Let $(u_i,\eta_i)$ be the data of the $\mathrm{x}$-point between the $i$-th segment and the next, so that $u_i\in\GL(N_{i+1},\C)$, together with the hypermultiplet $(I_i,J_i)$ when $N_i=N_{i+1}$. We divide by the groups of the inner segments. The group of the $(i+1)$-th segment acts on $u_i$ by multiplication, and can be used to set it to the identity. Its moment map equation then identifies $\eta_i$ with the block $h_{i+1}$ of the next normal form (the action and the moment maps are \eqref{normal_action} and \eqref{normal_moments} in appendix~\ref{sec:math}):
\begin{equation}\label{eq:nest}
	\eta_{i+1}=\begin{pmatrix} \eta_i & 0 & g_{i+1}\\ f_{i+1}& 0 & (e_0)_{i+1}\\ 0&\id&e_{i+1}\end{pmatrix}\qquad\text{if } N_{i+1}<N_{i+2}\ .
\end{equation}
A cobalanced $\mathrm{x}$-point is treated in the same way. All it does is shift the matrix that is passed on to the next segment by the moment map of its hypermultiplet,
\begin{equation}\label{eq:nestflat}
	\eta_{i+1}=\eta_i+I_{i+1}J_{i+1}\qquad\text{if } N_{i+1}=N_{i+2}\ ,
\end{equation}
where $\eta_{i+1}$ now denotes that matrix. Each normal form is thus nested inside the next (figure~\ref{fig:monotonic_interval}). The whole interval collapses to its last $\mathrm{x}$-point: what is left is a single pair $(u,\eta)$, with $u\in\GL(N_n,\C)$ and with $\eta$ a nested normal form that records all the others, together with the hypermultiplets of the cobalanced $\mathrm{x}$-points. Staying in the gauge $u_i=\id$ forces an element $g$ of the first group to act on the $i$-th segment as $\diag(g,\id)$, so that $g\in\GL(N_1,\C)$ and an element $g'\in\GL(N_n,\C)$ of the last group act as
\begin{equation}\label{eq:collapse}
	(u,\eta)\ \mapsto\ \big(\diag(g,\id)\,u\,g'^{-1}\,,\ \diag(g,\id)\,\eta\,\diag(g,\id)^{-1}\big)\ ,
\end{equation}
with moment maps $-h_1$ and $u^{-1}\eta\,u$, where $h_1$ is the innermost block of $\eta$ (for an interval that begins with a jump). These are the formulas of a single $\mathrm{x}$-point. A monotonic interval is therefore a local model of the same form as $\Hur(N_1,N_n)$, namely $\GL(N_n,\C)$ times an affine space of normal forms, and it reduces to $\Hur(N_1,N_n)$ when there is a single jump. An interval along which the number of D3-branes does not increase is treated in the same way, from right to left.
 
One case will be used repeatedly. If the number of D3-branes grows by one at each $\mathrm{x}$-point, from $m$ to $n$, there is no identity block at any step and no entry of $\eta$ is frozen, so that
\begin{equation}\label{eq:telescope}
	m\ \times\ (m+1)\ \times\ \cdots\ \times\ (n-1)\ \times\ n\qquad\text{collapses to}\qquad T^*\GL(n,\C)\ ,
\end{equation}
on which the group of the first segment acts through $\GL(m,\C)<\GL(n,\C)$. In particular an interval that starts from zero D3-branes is a copy of the trivial wall. More generally, $r$ consecutive $\mathrm{x}$-points with the same jump in rank collapse to a single building block, the higher rank triangle part of \cite{Nakajima:2026jee}. It carries an action of $\GL(r,\C)$, of which the collapse displays only the maximal torus, one $\C^\times$ for each $\mathrm{x}$-point \cite[Thm.~2.13]{Nakajima:2026jee}. For an interval that starts from zero D3-branes this is $\GL(n,\C)$ acting on $T^*\GL(n,\C)$ by right multiplication \cite[Ex.~2.3]{Nakajima:2026jee}.
 
Our three examples are of this kind. The bow \eqref{eq:sqcdbow} of SQCD and the bow \eqref{eq:trinionbow} of the sphere with three punctures are monotonic as they stand. The identity wall \eqref{eq:wallbow} has a single interval, along which the number of D3-branes rises to $N$ and then falls. Each of its two halves is monotonic and collapses by \eqref{eq:telescope} to a copy of $T^*\GL(N,\C)$, and the wall is the gluing of the two, that is, their holomorphic symplectic quotient by the group of the middle segment, \eqref{eq:unit}. An interval with one maximum can always be treated in this way. The bow \eqref{eq:balancedbow} of a linear quiver is monotonic whenever every gauge node has flavors, because each of its intervals then contains a single $\mathrm{x}$-point; the collapse has content when there are nodes without flavors, as in a tail $T[\U(N)]$. Monotonic bows are also the starting point for the 3D ultraviolet theories of the companion paper \cite{bows2}.

\subsection{Brane interpretation: the funnel and the normal form}
\label{subsub:branes}

\begin{figure}[t]
	\centering
	\begin{tikzpicture}[
	    font=\footnotesize,
	    dthree/.style={draw=bowpos, line width=0.9pt},
	    spect/.style={draw=black!62, line width=0.9pt},
	    leader/.style={draw=black!70, line width=0.35pt},
	    panel/.style={font=\normalsize\bfseries, anchor=north west, inner sep=0pt}]
	  \definecolor{bowblue}{RGB}{0,114,178}
	  \definecolor{bowpos}{RGB}{213,94,0}
	  \definecolor{bowstr}{RGB}{170,68,153}
	  \node[panel] at (-1.15cm,3.05cm) {(a)};
	  \node[panel] at (8.5cm,3.05cm) {(b)};
	  \node[panel] at (-1.15cm,-4.2cm) {(c)};
	  \begin{scope}[x=0.92cm,y=0.92cm]
	    \begin{scope}
	      \clip (0,-2.75) rectangle (5.4,2.75);
	      \shade[left color=bowblue!38, right color=white]
	        plot[domain=5.4:0.28, samples=80, smooth] (\x,{1.25+0.95/\x*exp(-\x/2.2)})
	        -- (0,4.3) -- (0,-4.5) --
	        plot[domain=0.28:5.4, samples=80, smooth] (\x,{-0.15-0.95/\x*exp(-\x/2.2)}) -- cycle;
	    \end{scope}
	    \begin{scope}
	      \clip (0,-2.75) rectangle (8.35,2.75);
	      \draw[dthree] plot[domain=0.28:8.3, samples=160, smooth] (\x,{1.25+0.95/\x*exp(-\x/2.2)});
	      \draw[dthree] (0,0.55) -- (8.3,0.55);
	      \draw[dthree] plot[domain=0.28:8.3, samples=160, smooth] (\x,{-0.15-0.95/\x*exp(-\x/2.2)});
	    \end{scope}
	    \draw[spect] (-1.25,-1.85) -- (8.3,-1.85);
	    \draw[spect] (-1.25,-2.25) -- (8.3,-2.25);
	    \draw[line width=1.8pt] (0,-2.75) -- (0,2.75);
	    \node[above] at (0,2.75) {D5};
	    \draw[leader, {Stealth[length=3.5pt]}-{Stealth[length=3.5pt]}] (-0.62,-0.9) -- (-0.62,2.3);
	    \node[rotate=90, anchor=south, inner sep=2pt, font=\scriptsize] at (-0.62,0.7) {along the D5};
	    \draw[bowstr, line width=0.8pt, decorate, decoration={snake, amplitude=1.2pt, segment length=5.5pt}]
	      (1.9,-1.85) -- (1.9,-0.38);
	    \node[right=1.5pt] at (1.9,-1.15) {$f,\,g$};
	    \node[anchor=west] (mouthlabel) at (1.15,2.4) {pole $\rho_i/2s$};
	    \draw[leader] (mouthlabel.west) -- (0.42,1.75);
	    \node[anchor=south] at (5.6,1.5) {$k$ D3-branes ending on the D5};
	    \node[anchor=south] at (5.9,-1.8) {$m$ D3-branes passing through};
	    \foreach \y/\a in {1.25/1, 0.55/2, -0.15/3}
	      \node[anchor=west, inner sep=2pt] at (8.3,\y) {$z_{\a}$};
	    \draw[-{Stealth[length=5pt]}, line width=0.5pt] (0,-3.3) -- (8.55,-3.3) node[right] {$s$};
	    \draw[line width=0.5pt] (0,-3.22) -- (0,-3.38);
	    \draw[line width=0.5pt] (2.4,-3.22) -- (2.4,-3.38);
	    \node[anchor=south, inner sep=1.5pt, font=\scriptsize] at (2.4,-3.22) {$s\sim 1/|z_a-z_b|$};
	    \draw[decorate, decoration={brace, mirror, amplitude=3.5pt}, line width=0.5pt]
	      (0.05,-3.5) -- (2.35,-3.5) node[midway, below=4pt] {mouth};
	    \draw[decorate, decoration={brace, mirror, amplitude=3.5pt}, line width=0.5pt]
	      (2.45,-3.5) -- (8.3,-3.5) node[midway, below=4pt] {thin end};
	  \end{scope}
	  \begin{scope}[shift={(11.35cm,-0.3cm)}, x=1cm, y=1cm]
	    \draw[bowblue, line width=0.9pt] plot[smooth cycle] coordinates {(0.02,-2.59) (0.38,-2.58) (0.73,-2.50) (1.06,-2.36) (1.37,-2.16) (1.63,-1.91) (1.85,-1.62) (2.04,-1.31) (2.20,-0.99) (2.34,-0.65) (2.45,-0.31) (2.52,0.05) (2.55,0.41) (2.53,0.77) (2.44,1.12) (2.29,1.45) (2.08,1.75) (1.82,2.00) (1.51,2.19) (1.18,2.32) (0.82,2.40) (0.46,2.42) (0.10,2.41) (-0.26,2.36) (-0.62,2.29) (-0.96,2.19) (-1.30,2.06) (-1.62,1.90) (-1.92,1.68) (-2.17,1.42) (-2.37,1.12) (-2.51,0.79) (-2.58,0.43) (-2.59,0.07) (-2.53,-0.29) (-2.41,-0.63) (-2.25,-0.95) (-2.05,-1.25) (-1.82,-1.54) (-1.57,-1.80) (-1.30,-2.04) (-1.01,-2.25) (-0.69,-2.42) (-0.34,-2.54)};
	    \draw[black!45, line width=0.6pt] plot[smooth cycle] coordinates {(0.10,-2.02) (0.37,-2.00) (0.63,-1.92) (0.87,-1.78) (1.07,-1.59) (1.23,-1.37) (1.35,-1.12) (1.44,-0.86) (1.54,-0.60) (1.64,-0.35) (1.76,-0.10) (1.86,0.15) (1.92,0.42) (1.94,0.70) (1.89,0.97) (1.78,1.22) (1.61,1.43) (1.39,1.60) (1.14,1.71) (0.87,1.76) (0.60,1.76) (0.33,1.71) (0.06,1.64) (-0.21,1.58) (-0.48,1.53) (-0.75,1.50) (-1.02,1.45) (-1.28,1.36) (-1.52,1.23) (-1.73,1.05) (-1.89,0.82) (-1.99,0.56) (-2.02,0.29) (-1.99,0.02) (-1.89,-0.24) (-1.75,-0.48) (-1.58,-0.69) (-1.39,-0.89) (-1.21,-1.09) (-1.03,-1.31) (-0.85,-1.51) (-0.65,-1.70) (-0.43,-1.86) (-0.17,-1.97)};
	    \draw[black!45, line width=0.6pt] plot[smooth cycle] coordinates {(0.13,-1.66) (0.36,-1.64) (0.57,-1.55) (0.73,-1.39) (0.84,-1.18) (0.89,-0.96) (0.88,-0.73) (0.85,-0.50) (0.87,-0.27) (1.02,-0.09) (1.20,0.04) (1.37,0.20) (1.49,0.40) (1.56,0.62) (1.55,0.85) (1.46,1.06) (1.31,1.23) (1.10,1.34) (0.88,1.37) (0.65,1.33) (0.44,1.23) (0.27,1.08) (0.11,0.91) (-0.08,0.78) (-0.31,0.82) (-0.52,0.91) (-0.74,0.98) (-0.97,1.01) (-1.20,0.97) (-1.40,0.86) (-1.56,0.69) (-1.64,0.47) (-1.65,0.24) (-1.59,0.02) (-1.45,-0.17) (-1.27,-0.31) (-1.06,-0.41) (-0.85,-0.50) (-0.67,-0.64) (-0.59,-0.86) (-0.53,-1.08) (-0.43,-1.29) (-0.29,-1.47) (-0.10,-1.60)};
	    \draw[bowpos, line width=0.9pt] plot[smooth cycle] coordinates {(0.14,-1.51) (0.35,-1.49) (0.53,-1.39) (0.65,-1.23) (0.70,-1.03) (0.68,-0.82) (0.58,-0.64) (0.43,-0.50) (0.23,-0.43) (0.02,-0.45) (-0.16,-0.55) (-0.28,-0.72) (-0.33,-0.92) (-0.31,-1.12) (-0.22,-1.31) (-0.06,-1.45)};
	    \draw[bowpos, line width=0.9pt] plot[smooth cycle] coordinates {(-1.00,-0.19) (-0.79,-0.16) (-0.61,-0.07) (-0.49,0.09) (-0.45,0.29) (-0.49,0.49) (-0.60,0.66) (-0.77,0.78) (-0.96,0.84) (-1.17,0.81) (-1.34,0.71) (-1.47,0.55) (-1.52,0.35) (-1.48,0.15) (-1.37,-0.02) (-1.20,-0.14)};
	    \draw[bowpos, line width=0.9pt] plot[smooth cycle] coordinates {(0.79,0.20) (1.00,0.21) (1.18,0.29) (1.32,0.43) (1.41,0.62) (1.41,0.82) (1.33,1.00) (1.19,1.14) (1.00,1.22) (0.80,1.21) (0.62,1.12) (0.48,0.98) (0.40,0.79) (0.39,0.59) (0.46,0.40) (0.60,0.26)};
	    \foreach \px/\py/\a in {0.95/0.75/1, -1.05/0.35/2, 0.20/-1.05/3} {
	      \fill (\px,\py) circle (1.4pt);
	      \node[anchor=south west, inner sep=1.2pt, font=\scriptsize] at (\px,\py) {$z_{\a}$};
	    }
	    \node[anchor=south west, inner sep=1pt] (thinlabel) at (1.5,2.38) {thin end};
	    \draw[leader] (thinlabel.south west) -- (1.25,1.10);
	    \node[anchor=north west, inner sep=1pt] (mouthb) at (1.78,-2.3) {mouth};
	    \draw[leader] (mouthb.north west) -- (1.66,-1.87);
	    \draw[-{Stealth[length=5pt]}, line width=0.6pt] (-1.22,1.6) -- (-2.12,2.5);
	    \node[anchor=west, inner sep=1pt] at (-2.0,2.66) {$s\to 0$};
	  \end{scope}
	  \begin{scope}[shift={(0cm,-5.6cm)}, x=1cm, y=1cm]
	    \node[anchor=east, font=\small] at (-0.15,0) {$\eta\;=$};
	    \matrix (eta) [matrix of math nodes, anchor=west, left delimiter={(}, right delimiter={)},
	        nodes={minimum width=0.92cm, minimum height=0.6cm, inner sep=0pt, font=\small,
	               text height=1.6ex, text depth=0.6ex, anchor=center},
	        row sep=1.2pt, column sep=1.2pt] at (0.2,0)
	      { |[fill=black!12]| h & 0 & |[fill=bowstr!22]| g \\
	        |[fill=bowstr!22]| f & 0 & |[fill=bowpos!28]| e_0 \\
	        0 & |[fill=bowblue!22]| \id & |[fill=bowpos!28]| e \\ };
	    \node[above=0.5pt, font=\scriptsize, text=black!68] at (eta-1-1.north) {$m$};
	    \node[above=0.5pt, font=\scriptsize, text=black!68] at (eta-1-2.north) {$k-1$};
	    \node[above=0.5pt, font=\scriptsize, text=black!68] at (eta-1-3.north) {$1$};
	    \node[right=13pt, font=\scriptsize, text=black!68] at (eta-1-3.east) {$m$};
	    \node[right=13pt, font=\scriptsize, text=black!68] at (eta-2-3.east) {$1$};
	    \node[right=13pt, font=\scriptsize, text=black!68] at (eta-3-3.east) {$k-1$};
	    \foreach \col/\yy/\txt in {
	        bowblue!22/0.75/{$\id$: residue of the pole (mouth of the funnel); no moduli},
	        bowpos!28/0.25/{$e_0,e$: positions $z_a$ of the $k$ D3 ends, roots of $p(z)$},
	        bowstr!22/-0.25/{$f,g$: strings from the $m$ D3-branes to the funnel},
	        black!12/-0.75/{$h$: positions of the $m$ D3-branes passing through}} {
	      \filldraw[fill=\col, draw=black!45, line width=0.3pt] (5.0,\yy-0.12) rectangle ++(0.3,0.24);
	      \node[anchor=west] at (5.4,\yy) {\txt};
	    }
	  \end{scope}
	\end{tikzpicture}
	\caption{The Nahm pole is the mouth of a funnel, and the free entries of the Hurtubise normal form are its moduli. \textnormal{\textbf{(a)}} Side view of $k=3$ D3-branes ending on a D5-brane at $s=0$, with $m=2$ more passing through. Far from the D5-brane the $k$ branes are separate, at the roots $z_a$ of the polynomial $p(z)$ of \eqref{eq:charpoly}; for $s\lesssim1/|z_a-z_b|$ they merge into a funnel whose radius grows as $1/s$, which is the pole \eqref{eq:nahmpole}. \textnormal{\textbf{(b)}} The same configuration seen from the D5-brane: curves of constant $s$ on its worldvolume, in the plane through the three spike centers $z_a$. At the thin end they are $k$ loops, which merge as $s$ decreases into a single loop that only knows the total charge $k$. The curves are level sets of $\sum_a|x-x_a|^{-1}$. \textnormal{\textbf{(c)}} The normal form \eqref{eq:normalform}, shaded as the corresponding objects in (a). The drawing is schematic and not to scale.}
	\label{fig:funnel}
\end{figure}
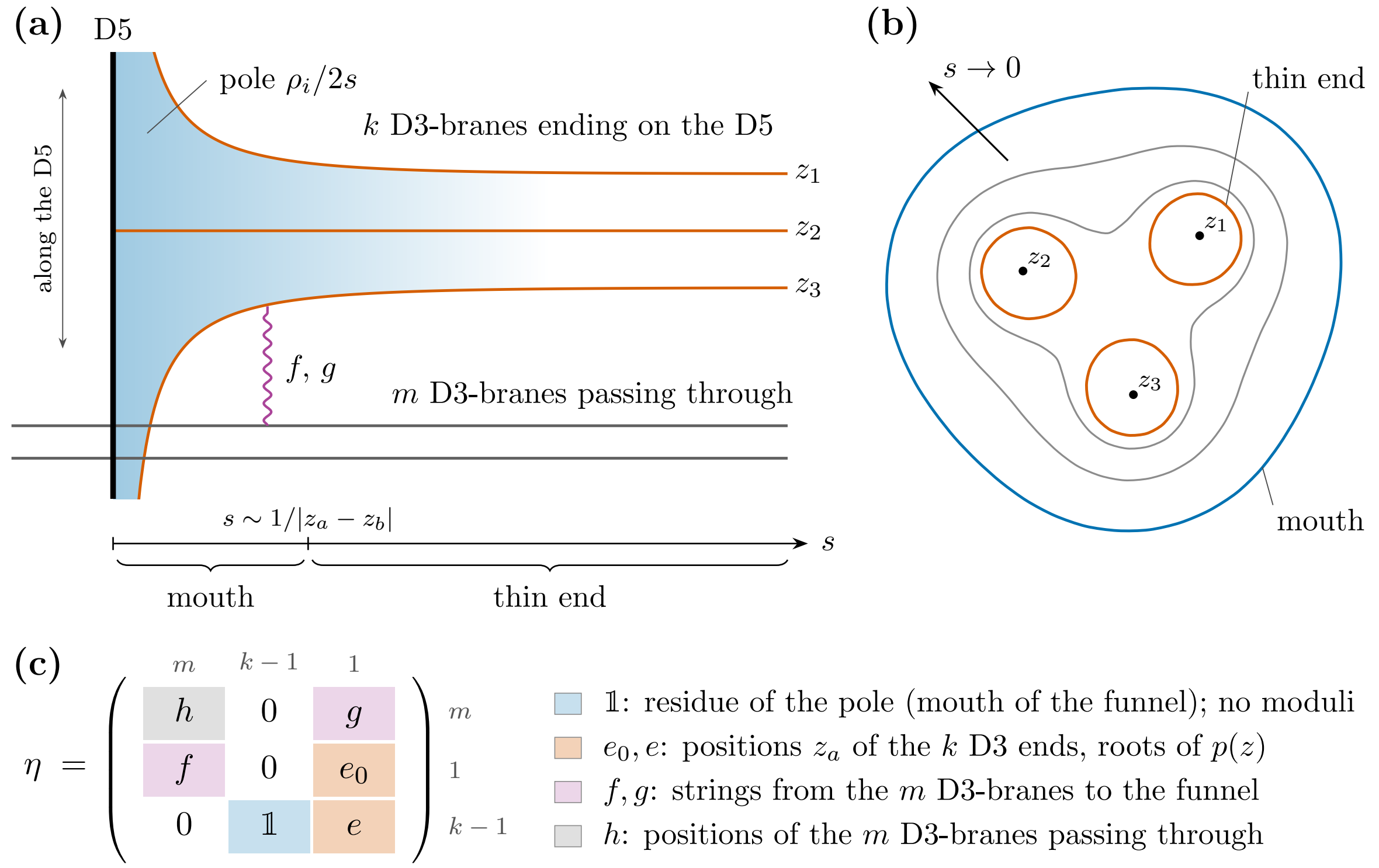

The pole \eqref{eq:nahmpole} and the peculiar shape of the normal form \eqref{eq:normalform} have a simple interpretation in terms of branes. It answers two questions: why 4D SYM with a singular boundary condition is the right description of D3-branes ending on a D5-brane, and what each entry of the normal form measures. Nothing in this subsection is needed for the proofs; the picture is summarized in figure~\ref{fig:funnel}.

\subsubsection{From D1--D3 to D3--D5}

Let $k\coloneqq n-m>0$ D3-branes end on a single D5-brane placed at $s=0$, with $m$ more passing through it. The $T_i$ are the positions of the D3-branes in the three directions along the D5-brane that are transverse to them.\footnote{In the conventions of section~\ref{sub:vacuumeqs} the $T_i$ are anti-Hermitian, so positions are the eigenvalues of $\mathrm{i}T_i$. We do not keep track of this factor in the text.} Two T-dualities along the directions common to all the branes turn this into $k$ D-strings ending on a D3-brane, with $m$ more passing through it. Both systems have four Neumann--Dirichlet directions, and the brane that ends has codimension three inside the one it ends on, so in both cases the BPS equations are Nahm's equations in $s$ \cite{Diaconescu:1996rk}. The normal form was first obtained in this setting, for monopoles whose Nahm data jump in rank \cite{Hurtubise:1989}.

The D1--D3 system was analyzed in detail in \cite{Constable:1999ac} (see \cite{Myers:2003bw} for a review), and we borrow their results. The solution $T_i=\rho_i/2s$ of Nahm's equations, with $\rho=(\rho_1,\rho_2,\rho_3)$ the $k$-dimensional irreducible representation of the Lie algebra $\su{2}$, describes the $k$ branes spreading into a noncommutative two-sphere of radius
\begin{equation}\label{eq:funnelradius}
	R(s)=\frac{\pi\ell_\text{s}^2}{s}\,\sqrt{k^2-1}\ ,
\end{equation}
with $\ell_\text{s}$ the string length: a \emph{funnel} that opens up into the D5-brane as $s\to0$. Seen from the D5-brane, the same configuration is a \emph{bion} \cite{Callan:1997kz,Gibbons:1997xz}, i.e.\ a magnetic monopole of charge $k$ for the worldvolume gauge field, which pulls the D5-brane into a spike of height
\begin{equation}\label{eq:bionprofile}
	s(r)=\frac{\pi\ell_\text{s}^2\,k}{r}
\end{equation}
at distance $r$ from the monopole. The two profiles agree up to corrections of relative order $1/k^2$, and the energies, the couplings to the Ramond--Ramond fields and the spectra of small fluctuations likewise agree at large $k$ \cite{Constable:1999ac}.

\subsubsection{The pole as the mouth of the funnel}

The two descriptions are reliable in complementary regimes \cite{Constable:1999ac}. The nonabelian theory on the D3-branes requires slowly varying fields, $s\gg\ell_\text{s}$, whereas the abelian theory on the D5-brane requires $R\gg\ell_\text{s}$, that is $s\ll k\,\ell_\text{s}$. The pole therefore sits at the end of the funnel where the D3-branes have already turned into the D5-brane. It is the \emph{mouth} of the funnel and not its \emph{thin end}; the latter is what \cite{Constable:1999ac} calls the core of the bion. Three consequences are worth recording.
\begin{itemize}
	\item In the field theory limit $\ell_\text{s}\to0$ the region in which the 4D description fails shrinks onto the wall, the D5-brane becomes rigid, and what remains is 4D SYM with the pole \eqref{eq:nahmpole} as an exact boundary condition \cite{gaiotto_supersymmetric_2009}. That nothing is lost in the truncation to SYM is supported by the fact that the BPS funnel solves the equations of motion of the full nonabelian Born--Infeld action \cite{Constable:1999ac}.
	\item Seen from the D5-brane, $s\to0$ is $r\to\infty$, where by Gauss's law only the total charge $k$ is visible. This is why the residue of the pole is universal and carries no moduli.
	\item The representation $\rho$ counts D5-branes, not D3-branes. It is irreducible whenever all $k$ D3-branes end on the same D5-brane, wherever they sit along it, and a reducible $\rho$ describes D3-branes ending on several D5-branes \cite{Constable:1999ac,gaiotto_supersymmetric_2009}, that is on several $\mathrm{x}$-points (see Remark~\ref{rem:handsaw} in appendix~\ref{sec:math}). For $k=1$ there is no pole at all, in agreement with the fact that $\Hur(m,m+1)$ has no frozen entries, although the abelian bion still has a spike. The brane picture is quantitatively reliable only at large $k$, whereas the algebraic statements below hold for every $k$.
\end{itemize}

\subsubsection{Reading the normal form}

Let $Y$ be the nilpotent matrix given by the identity block of $\eta$ in \eqref{eq:normalform}, and complete it to an $\mathfrak{sl}(2)$-triple with $H\coloneqq \diag(0,\dots,0,k-1,k-3,\dots,1-k)$. Write $e\coloneqq (e_1,\dots,e_{k-1})$. A direct computation shows that, for any $\eta$ of that form,
\begin{equation}\label{eq:singulargauge}
	\alpha(s)\coloneqq -\frac{H}{2s}\ ,\quad
	\beta(s)\coloneqq s^{H/2}\,\eta\,s^{-H/2}=
	\begin{pmatrix}
		h & 0 & s^{\frac{k-1}{2}}\,g\\[3pt]
		s^{\frac{k-1}{2}}f & 0 & s^{k-1}e_0\\[3pt]
		0 & s^{-1}\,\id & \big(s^{k-1-j}e_j\big)_{j=1}^{k-1}
	\end{pmatrix}
\end{equation}
solves the complex Nahm equation \eqref{eq:nahmmain}. This is the singular complex gauge behind the normal form. The spectrum of $\beta(s)$ does not depend on $s$, and is given by
\begin{equation}\label{eq:charpoly}
	\det(z-\eta)=\det(z-h)\,p(z)-f\,\mathrm{adj}(z-h)\,g\ ,\quad
	p(z)\coloneqq z^k-e_{k-1}z^{k-1}-\dots-e_1z-e_0\ ,
\end{equation}
with $\mathrm{adj}$ the adjugate matrix. With \eqref{eq:singulargauge} and \eqref{eq:charpoly} at hand, the entries of $\eta$ can be read as follows.
\begin{itemize}
	\item \emph{The identity block} is the residue of the pole, $\beta\simeq Y/s$, i.e.\ the mouth of the funnel. It is the only part of $\eta$ that is frozen.
	\item \emph{The singlets $(e_0,e)$}, which form the last column of $\eta$, are the coefficients of $p(z)$. When $f=g=0$ the $n$ eigenvalues of $\beta$ split into those of $h$ and the $k$ roots $z_a$ of $p$. The latter are the positions, in the complex plane selected by $\beta$, at which the $k$ D3-branes end on the D5-brane; on the D5-brane they are the centers of $k$ bion spikes. The singlets are invisible at the mouth and enter \eqref{eq:singulargauge} at higher orders in $s$: the elementary symmetric function of degree $L$ in the $z_a$ appears at order $s^{L-1}$, for $L=1,\dots,k$. This is a multipole expansion. Far along the D5-brane the spike profile of $k$ unit charges, $s(x)=\pi\ell_\text{s}^2\sum_a|x-x_a|^{-1}$, is that of a single charge $k$, corrected by multipole moments of order $L$ that are suppressed by $r^{-L}\sim s^L$ relative to it, just as the symmetric function of degree $L$ is suppressed by $s^L$ relative to the pole. Moreover the $k$ positions $z_a$ are determined by the $k$ power sums $\sum_az_a^L$ with $L=1,\dots,k$, which are components of the multipole moments of order $L$, so that no higher multipole carries new information. The same truncation appears in \cite{Constable:1999ac} as the statement that fluctuations of the funnel carry angular momentum at most $k-1$ on the noncommutative sphere.
	\item \emph{The pair $(f,g)$} consists of the strings stretched between the funnel and the $m$ D3-branes that pass through. They transform in the antifundamental and fundamental representation of $\GL(m)$, and have opposite charges under the $\U(1)$ of the D5-brane, which is the subgroup of $\U(k)$ commuting with $\rho$ and which acts on the one-dimensional space that the algebraic description attaches to the D5-brane, the apex of the triangle \eqref{eq:triangle} in appendix~\ref{sub:triangles}; the singlets are neutral. Under $\rho$ they have spin $\tfrac{k-1}{2}$, and this is why they vanish as $s^{(k-1)/2}$ at the mouth, as stated below \eqref{eq:nahmpole}.
	\item \emph{The block $h$} is the complex position of the $m$ D3-branes that pass through, and transforms in the adjoint representation of $\GL(m)$.
\end{itemize}
The remaining datum, the group element $u\in\GL(n)$, is canonically conjugate to $\eta$ in the symplectic form of $T^*\GL(n)$, and plays no role in this discussion.

\begin{remark}[Creating a pole]\label{rem:creatingpole}
A pole of rank $k$ can be produced from $\mathrm{x}$-points that have none. A chain of $k$ $\mathrm{x}$-points with dimensions $m,m+1,\dots,m+k$ has one D3-brane ending on each D5-brane. None of them carries a pole, and by \eqref{eq:telescope} the chain collapses to $T^*\GL(n)$, with a residual action of $\GL(m)$. In the brane picture one now slides the $\tfrac12k(k-1)$ D3-brane segments suspended between consecutive D5-branes off to infinity along the D5-branes, and then removes the $k-1$ D5-branes that have been emptied, each together with the fundamental hypermultiplet of $\U(m)$ that it still supports. One D5-brane is left, with all $k$ D3-branes ending on it. Holomorphically, the net effect is the symplectic reduction of $T^*\GL(n)$ by a unipotent subgroup, which yields $\Hur(m,n)$ \cite{Bielawski:1997,Nakajima:2016hyt}. The number of quaternionic dimensions that are removed,
\begin{equation}
	(k-1)\,m+\tfrac12\,k(k-1)=\tfrac12\dim_\C\mathbb{O}_{[k,1^m]}\ ,
\end{equation}
with $\mathbb{O}_{[k,1^m]}$ the nilpotent orbit of $Y$, labeled by the partition $[k,1^m]$ of $n=m+k$, is the dimension of that subgroup.
\end{remark}

The simplest case, two D3-branes that end on one D5-brane, can be solved in closed form. It is worked out in appendix~\ref{sub:k2funnel}, where the comparison between the funnel and the bion can be followed order by order.

\subsection{Symmetries}
\label{sub:symmetries}

A bow variety has two kinds of symmetry, and both enter the comparison with the partition function.

The first is carried by the D5-branes. Each D5-brane supports a $\U(1)$ gauge field, which from the point of view of the D3-branes is a global symmetry. Its complexification is a copy of $\C^\times$ that acts on the fields at the corresponding $\mathrm{x}$-point: on the hypermultiplet $(I,J)$ with charges $\pm1$ if the $\mathrm{x}$-point is cobalanced, and on the entries $(g,f)$ of the normal form \eqref{eq:normalform} otherwise, the other entries of $\eta$ being neutral. Together these form a torus of rank the number of $\mathrm{x}$-points, whose diagonal acts as a gauge transformation, and hence trivially. When the bow variety is the Coulomb branch of a quiver, as in \eqref{eq:balancedbow}, the $\mathrm{x}$-points are the NS5-branes of the quiver theory, and this torus is the Cartan torus of its topological symmetry. A chain of balanced nodes enhances it to a nonabelian group \cite{Gaiotto:2008ak}. In the bow these are consecutive $\mathrm{x}$-points with the same jump in rank, and the action of the enhanced group on the bow variety is constructed in \cite{Nakajima:2026jee}. The corresponding real masses are the FI parameters of the quiver, which are the differences of the positions of consecutive NS5-branes.

The second is the scaling action \eqref{eq:scaling} induced by the ultraviolet R-symmetry. It rescales the hypermultiplets of the five-branes with weight one and the matrices $\eta$ with weight two, so that the symplectic form has weight two; the action on the linear-algebraic data is spelled out in appendix~\ref{sub:equivariant}, and it is the scaling action of \cite[Sec.~2(v)]{Nakajima:2026jee}. At an $\mathrm{x}$-point with a jump in rank this does not preserve the normal form \eqref{eq:normalform}, whose identity block would be rescaled, and it has to be accompanied by a gauge transformation that restores it. The entries of $\eta$ then acquire different weights, and this is the origin of the shifts in the charges \eqref{eq:trinioncharges} below. In the examples of section~\ref{sec:examples} the resulting action is the grading of the Coulomb branch by twice the R-spin of the monopole operators. We expect this to hold in general, but we have not found the statement in the literature. By Proposition~\ref{prop:gbu} the action is good exactly when the theory is good or ugly. It should not be confused with the scalings of Claim~\ref{cl:vacuum}, which are defined by the local geometry at each vacuum and need not extend to the whole variety. Hanany--Witten transitions commute with both kinds of symmetry \cite[Prop.~4.2]{Nakajima:2026jee}, so that charges can be computed in whichever diagram of a class is most convenient, as we do in section~\ref{sec:examples}. 

We denote by $\mathbb{T}$ the torus generated by the symmetries of the D5-branes and by the scaling action. The frames of section~\ref{sec:other} are defined in terms of its orbits.

\subsection{Strata, slices, and the theory at every vacuum}
\label{sub:strataslices}\label{subsub:unitary}

The stratification of a bow variety has the same origin as that of any Hamiltonian reduction \cite{Sjamaar:1991}. A point is represented by bow data with a closed orbit, and such data split into a direct sum of a stable summand and of summands in which D3-branes have detached from the D5-branes that they cross \cite[Sec.~4]{Nakajima:2016hyt}. The strata are labeled by the stable summand, and the detached branes span the slice. We state the result for the Coulomb branches of linear quivers, where it takes a particularly simple form; the general statement is recalled in appendix~\ref{sub:strataproof}.

Consider a linear quiver with gauge ranks $\mathbf{v}$ and flavors $\mathbf{w}$ as in \eqref{eq:balancedbow}, at vanishing masses and FI parameters, and set
\begin{equation}\label{eq:weights}
	\lambda\coloneqq \sum\nolimits_i w_i\Lambda_i\ ,\qquad \mu\coloneqq \lambda-\sum\nolimits_i v_i\alpha_i\ ,
\end{equation}
where $\Lambda_i$ and $\alpha_i$ are the fundamental weights and the simple roots of the Lie algebra $\mathfrak{sl}(n)$. A weight is \emph{dominant} if its coefficients on the fundamental weights are non-negative, and we write $\kappa\leq\kappa'$ if $\kappa'-\kappa$ is a combination of simple roots with non-negative integer coefficients. The coefficient of $\Lambda_i$ in $\mu$ is $N_{\text{f},i}-2N_{\text{c},i}$, the number of flavors seen by the $i$-th node minus twice its rank, so the theory is good if and only if $\mu$ is dominant. We write $\mathcal{M}_\text{C}(\mu,\lambda)$ for the Coulomb branch, that is for the bow variety of \eqref{eq:balancedbow}.

\begin{theorem}[{\cite[Thm.~7.13]{Nakajima:2016hyt}}]\label{thm:strata}
\begin{enumerate}
\item The strata of $\mathcal{M}_\text{C}(\mu,\lambda)$ are in bijection with the dominant weights $\kappa$ such that $\mu\leq\kappa\leq\lambda$, and all of them are nonempty.
\item The closure of the stratum $\mathcal{L}_\kappa$ is the union of the strata $\mathcal{L}_{\kappa'}$ with $\kappa'\leq\kappa$.
\item Write $\lambda-\kappa=\sum_i v^\kappa_i\alpha_i$. The stratum $\mathcal{L}_\kappa$ has complex dimension $2\sum_i(v_i-v_i^\kappa)$, and the transverse slice to it is $\mathcal{M}_\text{C}(\kappa,\lambda)$. This is the Coulomb branch of the quiver $\mathcal{T}_\kappa$ with ranks $\mathbf{v}^\kappa$ and the same flavors $\mathbf{w}$, which is good because $\kappa$ is dominant.
\end{enumerate}
None of these statements requires $\mu$ to be dominant.
\end{theorem}

In terms of the branes of the quiver theory, the stratum $\mathcal{L}_\kappa$ is the locus where $v^\kappa_i$ of the D3-branes of the $i$-th gauge node sit on the D5-branes and can break on them, so that the Higgs branch of $\mathcal{T}_\kappa$ opens up. Nothing in the statement refers to goodness.

The slices are Coulomb branches of good theories, and therefore cones. For bow varieties this can also be seen directly, without the general results that stand behind Claim~\ref{cl:vacuum}. Near any of its points a bow variety is the product of the stratum and of a Nakajima quiver variety at vanishing parameters \cite[Prop.~4.4]{Nakajima:2016hyt}, and the latter is a cone for the scaling of its linear data. The same local description holds for bows of general type \cite[Sec.~3.6]{Gaibisso:thesis}. The same local description shows that bow varieties have symplectic singularities (appendix~\ref{subsub:sympsing}). Combined with Claim~\ref{cl:vacuum}, the theorem gives the theory at every vacuum.

\begin{proposition}\label{prop:unitary}
Let $p$ be a vacuum in the stratum $\mathcal{L}_\kappa$ of $\mathcal{M}_\text{C}(\mu,\lambda)$.
\begin{enumerate}
\item The cone at $p$ is
\begin{equation}\label{eq:rgunitary}
	\RG_p\big(\mathcal{M}_\text{C}(\mu,\lambda)\big)\;\cong\;\C^{2\sum_i(v_i-v_i^\kappa)}\times\mathcal{M}_\text{C}(\kappa,\lambda)\ ,
\end{equation}
so that the theory at $p$ is the good quiver $\mathcal{T}_\kappa$ together with $\sum_i(v_i-v_i^\kappa)$ free twisted hypermultiplets.
\item There is a unique minimal stratum $\mathcal{L}_{\kappa_{\min}}$, with $\kappa_{\min}$ the smallest dominant weight such that $\kappa_{\min}\geq\mu$. It is a point if and only if the theory is good, and in that case $\mathcal{M}_\text{C}\cong\RG_p(\mathcal{M}_\text{C})$ at this point.
\end{enumerate}
\end{proposition}

\begin{proof}
By Theorem~\ref{thm:strata} the slice to $\mathcal{L}_\kappa$ is the Coulomb branch of a good theory, so it is a cone by Proposition~\ref{prop:gbu}, and \eqref{eq:rgunitary} follows from parts (2) and (3) of Claim~\ref{cl:vacuum}, in the form of Theorem~\ref{thm:rg}. For (2), represent weights by the partial sums of the corresponding integer vectors. Then $\kappa\geq\kappa'$ is the pointwise order, and dominance is concavity. The pointwise minimum of two concave sequences is concave, so a smallest dominant $\kappa_{\min}\geq\mu$ exists, and $\kappa_{\min}\leq\lambda$ because $\lambda$ is itself dominant. Its stratum has dimension zero iff $\kappa_{\min}=\mu$, i.e.\ iff $\mu$ is dominant.
\end{proof}

In words: \emph{every vacuum of a linear unitary quiver, however bad, flows to a good linear quiver with the same flavors and smaller ranks, plus free twisted hypermultiplets.} A bad theory has no vacuum that is a stratum by itself.

The same proposition settles when the quiver-variety description of section~\ref{sub:HW} is available.

\begin{corollary}\label{cor:goodcobalanced}
The Hanany--Witten class of the diagram \eqref{eq:balancedbow} of a linear quiver contains a cobalanced diagram if and only if the quiver is good.
\end{corollary}

\begin{proof}
If the quiver is good, the class contains the diagram of its mirror, which is cobalanced \cite{Hanany:1996ie,Gaiotto:2008ak}. Conversely, by Theorem~\ref{thm:cobalanced} a cobalanced diagram gives a Nakajima quiver variety of finite type $A$, in which the origin is a stratum by itself \cite{Nakajima:1994,Nakajima:1998}. The strata are the symplectic leaves, and Hanany--Witten transitions are isomorphisms of Poisson varieties, so the minimal stratum of the Coulomb branch is a point, and the quiver is good by Proposition~\ref{prop:unitary}.
\end{proof}

In particular an ugly quiver has no cobalanced diagram, although its Coulomb branch is a cone.

\begin{example}[Unitary SQCD]\label{ex:sqcd}
For $\U(N)$ with $F$ flavors the weights are integers, $\lambda=F$, $\mu=F-2N$ and $\kappa=F-2r$ with $0\leq r\leq\min(N,\lfloor F/2\rfloor)$, and the strata form a chain. The stratum $r$ has complex dimension $2(N-r)$, its closure contains the strata $r'\geq r$, and at a vacuum in it one finds $\U(r)$ with $F$ flavors and $N-r$ free twisted hypermultiplets. If $F<2N$, the minimal stratum has $r=\lfloor F/2\rfloor$ and complex dimension $2(N-\lfloor F/2\rfloor)>0$. This reproduces the result of \cite{Assel:2017jgo}, see also \cite{Yaakov:2013fza,Assel:2018exy}; we return to it in section~\ref{sub:sqcd}. For $F\leq1$ there is a single stratum and every vacuum is free.
\end{example}

The examples of section~\ref{sec:examples} use the theorem through two special cases.

\begin{corollary}\label{cor:strata}
Consider the Coulomb branch of a linear unitary quiver at vanishing masses and FI parameters.
\begin{enumerate}
\item If the quiver has at most one flavor in total, the Coulomb branch is smooth and consists of a single stratum.
\item If the quiver has a single gauge node, the strata form a chain, as in Example~\ref{ex:sqcd}.
\end{enumerate}
\end{corollary}

\begin{proof}
In (1) the weight $\lambda$ is zero or fundamental, and no other dominant weight lies below it, so the only stratum is the one with $\kappa=\lambda$, whose slice is a point. In (2) the weights are integers, and the order of Theorem~\ref{thm:strata} is a total order.
\end{proof}

Part (1) is an instance of a general fact: a bow variety is smooth, and does not depend on its parameters, whenever every interval of the diagram contains a segment without D3-branes \cite[Prop.~4.15]{Gaibisso:2024}; see also \cite[Ch.~5]{Gaibisso:thesis}. The bows of sections~\ref{sub:identity} and~\ref{sub:trinion} are of this kind.

For circular quivers, that is for affine type $A$, the strata and slices of balanced bow varieties are given by \cite[Thm.~7.26]{Nakajima:2016hyt}. The strata acquire an additional label, a partition, and the slices an additional factor, a product of centered Uhlenbeck spaces. This detects globally bad quivers. For the circular quiver $\U(N)^n$ without flavors every node is balanced, but the strata are of the form $\mathcal{M}^{\text{reg}}\times S^{k}(\C\times\C^\times)$ \cite[Prop.~6.5]{Nakajima:2016hyt}, and none of them is a point. Strata and slices of Coulomb branches of affine quivers are also relevant in six dimensions. For the quivers of affine $E_8$ shape that describe the Higgs branches of the 6D $(1,0)$ orbi-instanton theories of type $A$, they form the Hasse diagram of the Higgs branch RG flows between these theories, in the language of the double affine Grassmannian \cite{Fazzi:2023ulb}; see also \cite{Fazzi:2022hal,Fazzi:2022yca}. The Hasse diagrams of the Higgs branches of other 6D SCFTs and of little string theories have been obtained from their magnetic quivers \cite{Bourget:2022tmw,Mansi:2023faa,Lawrie:2023uiu,Lawrie:2024zon}, and directly from the 6D generalized quivers by slice subtraction \cite{Ahmed:2025rpd}; decay and fission has been extended to orthosymplectic quivers in \cite{Lawrie:2024wan}. For 3D quivers and Coulomb branches obtained from six dimensions see \cite{DelZotto:2023ahf,DelZotto:2023nrb,Lawrie:2025exx}.

\section{Frames and frame orbits}
\label{sec:other}

Two descriptions of bad theories are available that do not require the moduli space to be a cone. One is the decomposition of the sphere partition function into frames. The other is the decay and fission algorithm \cite{Bourget:2023dkj,Bourget:2024mgn}, which generates the phases of a quiver theory by combinatorial moves. Each of them attaches to a bad theory a finite collection of good theories of lower rank, and so does the stratification of its Coulomb branch, Proposition~\ref{prop:unitary}. In this section we explain how the three are related. Decay and fission enumerates the strata, whereas the partition function sees something finer: certain orbits of the global symmetry inside the strata.

\subsection{The frame decomposition}
\label{subsub:frames}\label{sub:frames}

A bad theory does not flow to a single SCFT, and its Coulomb branch is not a cone. One statement occasionally made about bad theories is therefore not correct, namely that ``the mirror of a bad theory is a non-Lagrangian SCFT''. There is no single SCFT to be mirror to, as was noted for symplectic SQCD in \cite{Bourget:2023cgs}. Its place is taken, geometrically, by the collection of cones $\RG_p(\mathcal{M}_\text{C})$, one for each stratum. For linear unitary quivers none of the corresponding theories is non-Lagrangian: by Proposition~\ref{prop:unitary} each is a good quiver with free twisted hypermultiplets, and has an ordinary mirror. At the level of the squashed three-sphere partition function it is the following, established in \cite{Giacomelli:2023ums,Giacomelli:2024sex} and refined in \cite{Comi:2025bad}.

\begin{claim}[Frame decomposition]\label{cl:frames}
For a bad theory $\mathcal{T}$,
\begin{equation}\label{eq:framedec}
	Z_{S^3_b}[\mathcal{T}]\;=\;\sum_{\text{frames }i}\ \Big[\prod\nolimits_{a}\delta\big(\text{FI}_a-c_{i,a}\big)\Big]\times Z_{S^3_b}\big[\widetilde{\mathcal{T}}_i\big]\times(\text{free chirals})_i\ ,
\end{equation}
a distribution rather than a function of the mass and FI parameters. Each $\widetilde{\mathcal{T}}_i$ is a good theory of lower rank. The product of delta functions may be empty for some frame. Each Dirac delta records a set of monopole operators acquiring a VEV, spontaneously breaking the topological symmetry and selecting the corresponding vacuum.
\end{claim}

Compare this with Proposition~\ref{prop:unitary}. Both sides produce a finite list of good theories of lower rank accompanied by free fields. The theories $\mathcal{T}_\kappa$ attached to the strata are therefore the natural geometric candidates for the $\widetilde{\mathcal{T}}_i$. The correspondence is not a bijection, however: several frames may belong to one stratum, and a stratum may contribute none.

\begin{claim}[Broken theories \cite{Comi:2025bad}]\label{cl:broken}
A bad theory is \emph{broken} if all frames in \eqref{eq:framedec} are identical, i.e.\ related by the action of a global symmetry that reshuffles the parameters. A broken theory then possesses a single vacuum up to global symmetry, and the number of frames is the orbit count \eqref{eq:framecount}, $|\mathcal{W}_G|/|\mathcal{W}_H|$, with $H<G$ the subgroup preserved by the monopole VEV.
\end{claim}
\noindent In the language of section~\ref{sub:frames-orbits}, a theory is broken when the orbits in question are all related by the Weyl group of the global symmetry, and therefore lie in a single stratum.

For our purposes the useful summary is the following expectation, at vanishing masses and FI parameters, which the examples of section~\ref{sec:examples} are designed to test: 
\emph{$Z_{S^3_b}$ is an ordinary function when $\mathcal{M}_\text{C}\cong\RG_p(\mathcal{M}_\text{C})$ for some vacuum $p$; it is a distribution when no vacuum has this property.}
The formulation in terms of $\RG_p$, rather than of the dimension of the minimal stratum, is needed to include ugly theories: there the minimal stratum is a positive-dimensional $\C^{2k}$ of free twisted hypermultiplets, but $\mathcal{M}_\text{C}$ is still a cone and $Z_{S^3_b}$ is still a function. For a gauge theory with hypermultiplets one half of this expectation is a property of the matrix integral, which converges absolutely exactly when the theory is not bad \cite{Kapustin:2010mh}, that is, when the R-symmetry acts on the Coulomb branch with positive weights. The same is true if the R-symmetry is allowed to mix with the topological symmetry (appendix~\ref{subsub:spherepf}).

An extreme case is $T^*\GL(N,\C)$, which we met in section~\ref{sub:localmodels} as the moduli space of a segment of D3-branes without five-branes. It is smooth, so it consists of a single stratum, and $\RG_p$ gives $N^2$ free hypermultiplets at every $p$. It admits no good action of the form \eqref{eq:scaling}, since it is not contractible. The points fixed by scaling the cotangent fibers form the whole zero section $\GL(N,\C)$ instead of a vertex, and correspondingly the partition function is a Dirac delta supported at the identity. The $|\mathcal{W}_G|=N!$ frames of Claim \ref{cl:broken} are accounted for by the Weyl group; we return to this example in section~\ref{sub:identity}.

As stated in the introduction, we take the classification of broken theories as input. Our claim is that in all of these cases the relevant moduli space is a bow variety, so that the loss of conicality is a change in the geometry and not a loss of it, and $\RG_p$ extracts from that geometry the local SCFT at every vacuum.

\subsection{Frames as orbits of the global symmetry}
\label{sub:frames-orbits}

The comparison above left a question open: which strata of the Coulomb branch contribute a frame, and how many times. The answer involves the global symmetry.

The Coulomb branch is acted on by the torus $\mathbb{T}$ of section~\ref{sub:symmetries}: the Cartan torus of the topological symmetry, together with the $\C^\times$ of \eqref{eq:scaling} that complexifies the R-symmetry. A chiral operator $\mathcal{O}$ on the Coulomb branch has definite charges under $\mathbb{T}$, namely its R-spin $\Delta$ and its topological charges $q_a$. The parameters of the partition function are real masses for these symmetries, and it is convenient to evaluate the charges on them. In the conventions of \cite{Comi:2025bad}, with $Y_a$ the FI parameters, $m$ the axial mass and $Q\coloneqq b+b^{-1}$ (with $b$ the squashing parameter of the three-sphere), we set
\begin{equation}\label{eq:chi}
	\chi(\mathcal{O})\coloneqq\Delta(\mathcal{O})\,(\mathrm{i}Q-2m)+\sum\nolimits_a q_a(\mathcal{O})\,Y_a\ ,
\end{equation}
so that a free chiral multiplet with the charges of $\mathcal{O}$ contributes $s_b\big(\tfrac{\mathrm{i}Q}{2}-\chi(\mathcal{O})\big)$.

At a generic vacuum $\mathbb{T}$ is completely broken. The vacua of interest are those that preserve as much of it as possible: the fixed points, if there are any, and otherwise the orbits whose points are fixed by a subtorus. 
\begin{definition}\label{def:frameorbit}
    Let $\Gamma\coloneqq\mathbb{T}\cdot p$ be a $\mathbb{T}$-orbit in a stratum $\mathcal{L}\subset\mathcal{M}_\text{C}$, and let $\mathbb{S}\subset\mathbb{T}$ be the subgroup fixing $\Gamma$ (i.e.\ fixing $p$). We call $\Gamma$ a \emph{frame orbit} if
    \begin{enumerate}
        \item it is closed in $\mathcal{M}_\text{C}$, and
        \item it contains every vacuum in $\mathcal{L}$ that is fixed by the same $\mathbb{S}$, i.e.
        \begin{equation}\label{eq:frameorbit}
            \Gamma=\mathcal{L}\cap(\mathcal{M}_\text{C})^{\mathbb{S}}\ .
        \end{equation}
    \end{enumerate}
\end{definition}
The definition is geometric and makes no reference to the partition function, but the name anticipates Conjecture~\ref{conj:frames}. Physically, a frame orbit is a family of vacua swept out by the broken part of $\mathbb{T}$, which does not end on a more symmetric vacuum and has no other moduli compatible with the unbroken part. While the following conjecture, that we test on examples in section \ref{sec:examples}, is the main reason for introducing the above definition, we also offer some IR physics justification in the next subsection.

\begin{conjecture}\label{conj:frames}
The frames of Claim~\ref{cl:frames} correspond one to one to the frame orbits,
\begin{equation}\label{eq:frameformula}
	Z_{S^3_b}[\mathcal{T}]\;=\sum_{\substack{\text{frame}\\ \text{orbits }\Gamma}}\ \ \prod_{a=1}^{\dim_\C \Gamma}\delta\big(\chi(u_a)\big)\ \times\prod_{\text{free }\phi}s_b\big(\tfrac{\mathrm{i}Q}{2}-\chi(\phi)\big)\ \times\ Z_{S^3_b}\big[\mathcal{T}_\kappa\big]\ ,
\end{equation}
with the three factors determined by the geometry at $\Gamma$ as described below.
\end{conjecture}
The three factors are read off as follows.
\begin{itemize}
	\item The $u_a$ are the operators that take an expectation value on $\Gamma$. They are coordinates on the orbit, which is a product of copies of $\C^\times$, and their charges are the directions of $\mathbb{T}$ that are broken there. The deltas thus set to zero the real masses that would lift the orbit. A fixed point comes with no delta.
	\item The free fields $\phi$ are the remaining directions tangent to the stratum at $\Gamma$, with their charges under the unbroken part of $\mathbb{T}$. Together with the orbit they make up the free twisted hypermultiplets of \eqref{eq:rgunitary}.
	\item $\mathcal{T}_\kappa$ is the good theory of Proposition~\ref{prop:unitary}, for the stratum that contains $\Gamma$. Its Coulomb branch is the slice, on which the unbroken part of $\mathbb{T}$ acts through a combination of the R-symmetry and the topological symmetry of $\mathcal{T}_\kappa$. The shifted FI parameters that appear in the frames originate here.
\end{itemize}
A delta is thus the partition function of a twisted hypermultiplet in its dual guise as a free vector multiplet: an orbit $\C^\times$ is a cylinder, parametrized by a real scalar and a dual photon. This agrees with \cite{Comi:2025bad}, where the delta is counted as a chiral multiplet of vanishing R-charge, and is traced to the BF coupling of a vector multiplet to the background field for the topological symmetry.

This explains several features of the frame decomposition. A stratum contributes as many frames as it has frame orbits, and this number can be zero or larger than one; this is why frames and strata are not in bijection. A frame without deltas is a fixed point of $\mathbb{T}$, so a theory is \emph{evil} in the sense of \cite{Comi:2025bad} exactly when $\mathbb{T}$ has no fixed point on the Coulomb branch. Generic real masses then leave no supersymmetric vacuum, and the partition function vanishes away from the support of the deltas. For a good or an ugly theory, on the other hand, the Coulomb branch is a cone, its only frame orbit is the tip, and \eqref{eq:frameformula} has a single term without deltas, in line with the expectation stated at the end of section~\ref{subsub:frames}. Finally, a theory is \emph{broken} when all of its frame orbits are related by the Weyl group of the global symmetry. They then lie in a single stratum and carry the same $\mathcal{T}_\kappa$, and their number is a ratio of orders of Weyl groups as in \eqref{eq:framecount}.

We have not derived Conjecture~\ref{conj:frames}. It is the structure one expects if the partition function localizes onto the vacua preserved by the real masses, a noncompact family of such vacua producing a distribution instead of a function. In section~\ref{sec:examples} we verify it in three cases in which the left-hand side is known.

\subsection{The physics of frame orbits}
\label{sub:orbitproperties}
 
Definition~\ref{def:frameorbit} selects certain orbits by two geometric conditions. Here we explain what the conditions mean for the dynamics of the 3D theory, and why the orbits that satisfy both are the ones that the partition function should see. In short, a frame orbit is a family of vacua related by spontaneously broken symmetries, or a single vacuum if nothing is broken; the breaking cannot be undone by a symmetry transformation; and the symmetry that is left determines the vacua.
 
Let $p$ be a vacuum in a stratum $\mathcal{L}$, let $\Gamma=\mathbb{T}\cdot p$ be its orbit, and let $\mathbb{S}\subset\mathbb{T}$ be the unbroken torus at $p$, that is, the identity component of the stabilizer. Since $\mathbb{T}$ is connected and rescales $\Omega$, it maps each stratum to itself. The orbit consists of the vacua that are related to $p$ by the broken symmetries. Its compact directions are their Goldstone bosons, which for a topological symmetry are dual photons. Supersymmetry pairs each Goldstone boson with a real scalar, and the complexified torus moves $p$ along both.
 
Real masses, which are the parameters of the partition function, probe these vacua. A real mass $\xi$ for the symmetries in $\mathbb{T}$ adds to the potential the norm squared of the vector field that $\xi$ generates on $\mathcal{M}_\text{C}$, so the vacuum $p$ survives if and only if $\xi$ lies in the Lie algebra of $\mathbb{S}$. On the sphere the real mass of an operator $\mathcal{O}$ combines with its coupling to the curvature, which is fixed by its R-charge, into the quantity $\chi(\mathcal{O})$ of \eqref{eq:chi}, and a flat direction along which $\mathcal{O}$ has an expectation value survives only where $\chi(\mathcal{O})$ vanishes. This is the condition that the deltas of \eqref{eq:frameformula} impose on the operators that condense on $\Gamma$.
 
\subsubsection{A vacuum that can be Higgsed to needs no frame}
\label{subsub:closedorbits}
 
Suppose that the operators with an expectation value at $p$ that are charged under some $\U(1)$ in $\mathbb{T}$ all have charges of the same sign. The complexified $\U(1)$ then rescales all of these expectation values to zero at once. The vacuum $p$ moves along its orbit toward a vacuum $p_0$ in which the $\U(1)$ is restored, and whose stratum is the same or a deeper one; the orbit is not closed, because $p_0$ lies in its closure and not on it.
 
\begin{proposition}\label{prop:orbits}
$\Gamma$ fails to be closed in $\mathcal{M}_\text{C}$ if and only if there is a one-parameter subgroup $\lambda:\C^\times\to\mathbb{T}$ such that $p_0=\lim_{t\to0}\lambda(t)\cdot p$ exists and does not lie in $\Gamma$. In that case $p_0\in\overline{\mathcal{L}}$, the unbroken torus at $p_0$ contains $\mathbb{S}$ and has larger rank, and
\begin{equation}\label{eq:orbitRG}
	\RG_p(\mathcal{M}_\text{C})\;\cong\;\RG_{q}\big(\RG_{p_0}(\mathcal{M}_\text{C})\big)
\end{equation}
for a suitable vacuum $q$ of the theory at $p_0$. Moreover, $p_0$ can be chosen on a closed orbit.
\end{proposition}
 
\begin{proof}
$\mathcal{M}_\text{C}$ is affine, so the first statement is the Hilbert--Mumford criterion \cite{Kempf:1978}, which also provides a $\lambda$ whose limit lies on the closed orbit in $\overline{\Gamma}$. The limit $p_0$ is fixed by $\lambda$, which does not fix $p$, and by $\mathbb{S}$, which commutes with $\lambda$. For small $t$ the vacuum $\lambda(t)\cdot p$ is close to $p_0$ and lies in $\mathcal{L}$, so \eqref{eq:orbitRG} follows from parts (2) and (5) of Theorem~\ref{thm:rg}.
\end{proof}
 
The orbit is closed, then, when no symmetry can be restored by moving along it. In terms of operators, this happens if and only if some monomial that contains every charged generator of $\C[\mathcal{M}_\text{C}]$ with a nonzero expectation value at $p$ is neutral under $\mathbb{T}$: charged operators condense in combinations of total charge zero, as the two monopole operators with expectation values $c$ and $c^{-1}$ do on the orbits \eqref{eq:sqcdorbits} of SQCD, and a neutral condensate is not rescaled by any symmetry.
 
When $\Gamma$ is not closed, \eqref{eq:orbitRG} says that the vacuum $p$ is not new. It is a point $q$ on the moduli space of the theory at $p_0$, reached from the vertex by an expectation value charged under the restored symmetry, that is, by a Higgsing in the mirror description. The partition function of the theory at $p_0$ is a single function of the masses and not a sum over the points of its moduli space, so we do not expect $p$ to contribute a frame of its own.
 
The partition function distinguishes the two kinds of orbit directly. A closed orbit $\C^\times$ is a cylinder, infinite at both ends, the moduli space of a free vector multiplet. An orbit $\C^\times$ that ends on a more symmetric vacuum closes up to a copy of $\C$, the moduli space of a chiral multiplet. If $\sigma$ is the real scalar along the orbit and $\chi$ the real mass that lifts it, the integral over $\sigma$ is, semiclassically,
\begin{equation}\label{eq:deltavspole}
	\int_{-\infty}^{\infty}\!d\sigma\,e^{2\pi\mathrm{i}\chi\sigma}=\delta(\chi)
	\qquad\text{or}\qquad
	\int_{0}^{\infty}\!d\sigma\,e^{2\pi\mathrm{i}\chi\sigma}=\frac{\mathrm{i}}{2\pi(\chi+\mathrm{i}0)}\ .
\end{equation}
The cylinder gives a delta. The plane gives a pole, which is already present in the contribution of the more symmetric vacuum: $\chi=0$ is the value of the mass at which its flat direction opens up.
 
\subsubsection{A conformal theory has a single frame}
\label{subsub:coneframe}
 
A good or an ugly theory flows to a single SCFT, accompanied by free fields in the ugly case, and its partition function is an ordinary function of the masses: one frame, without deltas. Physically, a conformal theory on the sphere has a unique vacuum, because its moduli are operators of positive dimension and the coupling to the curvature lifts them. The statement about orbits is the same one, with the dilatation in place of the curvature. The good $\C^\times$-action of a cone complexifies the R-symmetry by the dilatation, which takes every vacuum to the vertex, so every other vacuum lies on the moduli space of the SCFT at the vertex in the sense just described.
 
\begin{proposition}\label{prop:coneframe}
If $\mathbb{T}$ contains a good $\C^\times$-action, the only frame orbit is the vertex of the cone.
\end{proposition}
 
\begin{proof}
A good action contracts every orbit to the vertex. The vertex is therefore the only closed orbit, and it is a frame orbit because it is the only fixed point of the good action.
\end{proof}
 
By Proposition~\ref{prop:gbu} this applies to good and ugly theories. The right-hand side of \eqref{eq:frameformula} is then the partition function of the good theory at the vertex, multiplied in the ugly case by that of the free twisted hypermultiplets.
 
The first condition of Definition~\ref{def:frameorbit} is essential here. On the Coulomb branch $xy=z^n$ of $\U(1)$ with $n\geq2$ flavors, the vacua in which only the monopole operator $x$ has an expectation value form an orbit that contains every vacuum of its stratum with the same unbroken torus, and so do those in which only $y$ does. Both orbits satisfy the second condition, and only closedness prevents an SCFT from having three frames.
 
\subsubsection{The unbroken symmetry determines the vacuum}
\label{subsub:isolatedorbits}
 
Among the closed orbits, the second condition of Definition~\ref{def:frameorbit} selects those that are determined by the symmetry they preserve. For a generic real mass $\xi$ in the Lie algebra of $\mathbb{S}$, the vacua of $\mathcal{L}$ that survive are $\mathcal{L}\cap(\mathcal{M}_\text{C})^{\mathbb{S}}$, and the condition asks that they be the orbit $\Gamma$ and nothing else. The only massless fields along the stratum are then the Goldstone bosons of the broken symmetries and their superpartners, which are the source of the deltas in \eqref{eq:frameformula}. Every other free field $\phi$ is charged under $\mathbb{S}$ and acquires a mass: $\chi(\phi)$ does not vanish identically on the support of the deltas, and the factors $s_b\big(\tfrac{\mathrm{i}Q}{2}-\chi(\phi)\big)$ are finite at generic parameters. If the condition fails, some $\phi$ is neutral and stays massless whatever the masses. It is a flat direction that no parameter of the partition function controls, and it would contribute $s_b\big(\tfrac{\mathrm{i}Q}{2}\big)$, which is a pole. The condition concerns only the directions along the stratum; those transverse to it belong to the interacting theory $\mathcal{T}_\kappa$.
 
\begin{proposition}\label{prop:isolated}
Let $\Gamma$ be closed.
\begin{enumerate}
\item $\Gamma$ is a connected component of $\mathcal{L}\cap(\mathcal{M}_\text{C})^{\mathbb{S}}$ if and only if every direction tangent to $\mathcal{L}$ at $p$, other than those along $\Gamma$, is charged under $\mathbb{S}$. Otherwise $\Gamma$ moves in a continuous family of closed orbits in $\mathcal{L}$ with the same unbroken torus.
\item If $\Gamma$ is a frame orbit, its unbroken symmetry is maximal in $\mathcal{L}$: no vacuum in $\mathcal{L}$ has a stabilizer strictly larger than, and containing, that of $p$.
\item There are finitely many frame orbits, at most one for each stratum and each unbroken subgroup of $\mathbb{T}$.
\end{enumerate}
\end{proposition}
 
\begin{proof}
(1) $\mathcal{L}$ is smooth and $\mathbb{S}$ is a torus, so $\mathcal{L}\cap(\mathcal{M}_\text{C})^{\mathbb{S}}$ is smooth, with tangent space $(T_p\mathcal{L})^{\mathbb{S}}\supseteq T_p\Gamma$ at $p$. If the two spaces are equal, $\Gamma$ is open in this locus. It is also closed and connected, hence a component. If they differ, $\Gamma$ is not open. By Luna's slice theorem \cite{Luna:1973}, applied to $\mathbb{T}/\mathbb{S}$ acting on the affine variety $(\mathcal{M}_\text{C})^{\mathbb{S}}$, where $p$ has a finite stabilizer and a closed orbit, the orbits near $\Gamma$ in this locus are also closed and have finite stabilizers in $\mathbb{T}/\mathbb{S}$.
(2) A vacuum in $\mathcal{L}$ that is fixed by the stabilizer of $p$ lies on $\Gamma$ by \eqref{eq:frameorbit}, and all points of $\Gamma$ have the same stabilizer, because $\mathbb{T}$ is abelian.
(3) A torus acting on an affine variety has finitely many stabilizers, there are finitely many strata, and by \eqref{eq:frameorbit} a frame orbit is determined by its stratum and its stabilizer.
\end{proof}
 
A frame orbit therefore stands for its whole stratum. By part (2) of Theorem~\ref{thm:rg} the theory in the deep infrared is the same at every vacuum in $\mathcal{L}$, namely $\mathcal{T}_\kappa$ with the same number of free twisted hypermultiplets, and the frame orbit is where it is seen with as much of the ultraviolet symmetry as the stratum allows. The other vacua in $\mathcal{L}$ near $\Gamma$ are reached by giving expectation values to the free fields $\phi$, which breaks more of $\mathbb{T}$ and leaves $\mathcal{T}_\kappa$ untouched. A stratum can have several frame orbits, as is the case for $\Gamma_r^+$ and $\Gamma_r^-$ in SQCD. They share the same $\mathcal{T}_\kappa$, but the unbroken symmetry acts on it differently, and each gives a frame.
 
Bad SQCD with $F\geq N$ shows that both conditions are needed. In the notation of \eqref{eq:quadric}, the vacua in which a single monopole operator condenses lie on orbits that end on the fixed point $P$, and violate the first condition. Those with $c_+c_-\neq0,1$, in which two monopole operators of opposite charges condense, lie on closed orbits, but in a family parametrized by the neutral invariant $c_+c_-$, a flat direction of the free hypermultiplets at $P$, and violate the second. The frame orbits are the point $P$ and the orbits $\Gamma_r^\pm$, at $c_+c_-=1$.
 
In summary, the strata record which theory governs a vacuum, and the frame orbits record in addition how the ultraviolet symmetries act there: the embedding of $\mathbb{S}$ into the symmetries of $\mathcal{T}_\kappa$ and of the free fields is the map from the parameters of the ultraviolet theory to those of the infrared one. In geometric terms, the closed orbits are the points of the quotient $\mathcal{M}_\text{C}/\!\!/\,\mathbb{T}=\Spec\C[\mathcal{M}_\text{C}]^{\mathbb{T}}$. Decompose this quotient according to the stratum $\mathcal{L}$ and the unbroken torus $\mathbb{S}$. A frame orbit is then a piece that consists of a single point.

\subsection{Magnetic quivers and bows}
\label{sub:magnetic}

The second approach originates in the study of Higgs branches of theories with eight supercharges in various dimensions. There the Higgs branch is described as the Coulomb branch of an auxiliary 3D quiver gauge theory, its magnetic quiver \cite{Cabrera:2019izd}, and the decay and fission algorithm \cite{Bourget:2023dkj,Bourget:2024mgn} produces the phase diagram of that Coulomb branch from the quiver alone. A quiver may \emph{decay}, by lowering some of its ranks, or undergo \emph{fission}, by splitting into two quivers;\footnote{The terminology loosely echoes that of six dimensions, where the fission and fusion of generalized quivers produce all known 6D SCFTs from a small set of progenitor theories \cite{Heckman:2018pqx}, in line with their atomic classification \cite{Heckman:2015bfa}. No comparable classification is available in three dimensions.} the only requirement is that the products be good. Each product labels a phase and is the quiver of the interacting theory found in that phase, so that its Coulomb branch is the transverse slice.

For linear quivers this is the content of Proposition~\ref{prop:unitary}. A quiver with the same flavors and lower ranks is good if and only if the corresponding weight $\kappa$ is dominant. The products of successive decays are therefore the theories $\mathcal{T}_\kappa$, the phases are the strata, and the order in which decays can follow one another is the order of the weights. Fission does not take place, because one of the two pieces of a linear quiver would be left without flavors and could not be good. It becomes possible for circular quivers, where the strata carry the additional label recalled at the end of section~\ref{subsub:unitary}; we expect that label to be the counterpart of fission, but we have not worked out the comparison.

Two differences should be kept in mind. First, the algorithm is formulated for good quivers \cite{Bourget:2025wsp}, whose phase diagram has a lowest element, the origin of the Coulomb branch. Proposition~\ref{prop:unitary} needs no such assumption. Applied to a bad quiver it returns the same list of decay products, with one difference: the quiver itself is not among them, and the diagram ends on the stratum of $\kappa_{\min}$, which is not a point. Bad SQCD is the simplest example. Its decay products are the good theories with the same flavors and rank at most half their number. They form a chain in which each step lowers the rank by one and has a Kleinian singularity as transverse slice (section~\ref{sub:sqcd}). Second, the algorithm counts strata. It is blind to the orbits of section~\ref{sub:frames-orbits}, and hence to the multiplicity of the frames and to their deltas.

For a bow variety the decays have a direct meaning. The proof of Theorem~\ref{thm:strata} in \cite{Nakajima:2016hyt} uses Hanany--Witten transitions to move all NS5-branes of the bow to one side of the D5-branes. The NS5-branes and the D3-branes suspended between them then form a linear quiver, and the strata of the bow variety are labeled by the Higgs phases of this quiver, that is by the part of its gauge group that is left unbroken. A decay is a step in this Higgs mechanism. In this sense the strata of a bad Coulomb branch are those of an ordinary hyperk\"ahler quotient, taken in the S-dual brane configuration.

That the phases of a good quiver are its decay and fission products is a conjecture in general \cite{Bourget:2025wsp}. In affine type $A$ its agreement with the stratification of \cite{Nakajima:2016hyt} has been checked by the authors of the algorithm (private communication, reported in \cite[App.~C]{Fazzi:2023ulb}). It has been proven for abelian quivers, from the one-loop exact metric on the Coulomb branch \cite{Lamouret:2026tlk}. For flavored quivers of finite ADE type the strata are known without assuming goodness, from the description of the Coulomb branch as a slice in the affine Grassmannian \cite{Braverman:2016pwk,Muthiah:2019jif} and from the general analysis of \cite{Webster:2026leaves}, where the comparison with decay and fission is also made. The route through bow varieties that we follow is available at present only in finite and affine type $A$, where the Coulomb branch is a bow variety whose strata and slices are known \cite{Nakajima:2016hyt}. Beyond type $A$ the two ingredients exist separately: bow varieties of general type have a stratification with quiver varieties as local models \cite[Sec.~3.6]{Gaibisso:thesis}, but to our knowledge are not known to be Coulomb branches, while the bow varieties that have been identified with Coulomb branches \cite{Nakajima:2026jee,FHN} do not yet have a description of their strata (section~\ref{sec:conc}). Where it applies, the route through bows adds the transverse slices, a picture in which a decay is a D3-brane that detaches from the D5-branes, and the action of the global symmetry, which is what the frames are sensitive to.

\subsection{A dictionary}
\label{sub:dictionary}

Table~\ref{tab:dictionary} collects the correspondences of this section. The first three rows are theorems for linear quivers: they follow from Theorem~\ref{thm:strata} and Proposition~\ref{prop:unitary}. The remaining rows are the content of Conjecture~\ref{conj:frames}, and are verified in the examples of section~\ref{sec:examples}. They can be tested further, since the two sides are computed independently: the left column from the action of $\mathbb{T}$ on the bow variety, and the middle column by the electric dualization algorithm \cite{Giacomelli:2024sex}, which applies to any unitary quiver.

\begin{table}[t]
\centering
\renewcommand{\arraystretch}{1.25}
\small
\begin{tabular}{@{}>{\raggedright\arraybackslash}p{5.4cm}>{\raggedright\arraybackslash}p{5.4cm}>{\raggedright\arraybackslash}p{3.6cm}@{}}
\toprule
Bow variety & Partition function & Decay and fission \\
\midrule
stratum $\mathcal{L}_\kappa$ and its slice $\mathcal{M}_\text{C}(\kappa,\lambda)$ & & decay product $\mathcal{T}_\kappa$ and its Coulomb branch \\
closure order of the strata & & order of the decays \\
minimal stratum is a point & & the quiver is good: the diagram has a lowest element \\
\midrule
frame orbit $\Gamma$ of $\mathbb{T}$ & frame & \\
charges (\ref{eq:chi}) of the coordinates on $\Gamma$ & arguments of the Dirac deltas, for the monopole operators with a VEV & \\
other directions tangent to the stratum at $\Gamma$ & free chiral multiplets & \\
slice to the stratum of $\Gamma$ & good theory $\mathcal{T}_\kappa$ of the frame & \\
action of the unbroken part of $\mathbb{T}$ on the slice & shifted FI parameters of $\mathcal{T}_\kappa$ & \\
fixed point of $\mathbb{T}$ & frame without deltas & \\
no fixed point of $\mathbb{T}$ & evil theory & \\
frame orbits related by the Weyl group & broken theory, with $|\mathcal{W}_G|/|\mathcal{W}_H|$ frames & \\
$T^*\GL(N,\C)$ & $\delta(X-Y)$, the identity wall & \\
\bottomrule
\end{tabular}
\caption{Three descriptions of the vacua of a unitary quiver of type $A$. The rows above the line are theorems for linear quivers, and the partition function does not enter them. Those below the line are the content of Conjecture~\ref{conj:frames}, verified in the examples of section~\ref{sec:examples}; decay and fission does not see them.}
\label{tab:dictionary}
\end{table}

\section{Good, bad, broken, evil, ugly and their bows}
\label{sec:examples}

In the three examples of this section every ingredient of the previous two can be made explicit: the bow, its strata and slices, the frame orbits, and the frames of the partition function. The first is the identity wall, which is broken. The second is SQCD with unitary gauge group, which is good, ugly, bad or evil depending on the number of flavors. The third comes from class $\mathcal{S}$, a sphere with one full and two simple punctures; it is broken again, but its Coulomb branch involves a Nahm pole.

\subsection{The identity wall: broken \texorpdfstring{$T[\U(N)]\bowtie T[\U(N)]$}{T[U(N)] glued to T[U(N)]}}
\label{sub:identity}

\subsubsection{The theory and its bow}

Gauging the diagonal $\U(N)$ that acts on the Higgs branches of two copies of $T[\U(N)]$ produces the linear quiver
\begin{equation}\label{eq:wallquiver}
	1-2-\cdots-(N-1)-N-(N-1)-\cdots-2-1
\end{equation}
without fundamental flavors. The central node has $2N-2$ flavors for $N$ colors, so the theory is bad, as observed in \cite{Gaiotto:2011xs}. Each tail contributes a $\U(N)$ to the topological symmetry, and the diagonal $\U(1)$ acts trivially. As a function of the corresponding FI parameters $\vec X$ and $\vec Y$, the partition function is the identity wall \cite{Bottini:2021vms,Comi:2025bad}
\begin{equation}\label{eq:wallZ}
	Z_{S^3_b}=\sum_{\sigma\,\in\, S_N}\ \frac{\prod_{j=1}^N\delta\big(X_j-Y_{\sigma(j)}\big)}{\Delta_N(\vec X;m)}\ ,
\end{equation}
where $\Delta_N$ is the measure of an $\mathcal{N}=4$ vector multiplet,
\begin{equation}\label{eq:wallmeasure}
	\frac{1}{\Delta_N(\vec X;m)}=\prod_{i\neq j}s_b\Big(\tfrac{\mathrm{i}Q}{2}-(X_i-X_j)\Big)\ \prod_{i,j}s_b\Big(\tfrac{\mathrm{i}Q}{2}-(\mathrm{i}Q-2m)-(X_i-X_j)\Big)\ .
\end{equation}
All $N!$ frames are identical, there is no interacting part, and the theory is broken.

\begin{figure}[t]
	\centering
\begin{tikzpicture}[scale=1.05, font=\footnotesize, lab/.style={font=\scriptsize}, note/.style={font=\scriptsize, text=black!70}]
  \def\dx{1.5}
  \node[anchor=west] at (-1.6,2.3) {(a)};
  \foreach \i/\n in {0/1,1/2,2/3,3/2,4/1} {
    \foreach \j in {1,...,\n}
      \draw[line width=0.7pt] (\dx*\i,{2.3+0.2*(\j-(\n+1)/2)}) -- (\dx*\i+\dx,{2.3+0.2*(\j-(\n+1)/2)});
  }
  \foreach \i in {0,...,5} \draw[line width=1pt] (\dx*\i,1.6) -- (\dx*\i,3.0);
  \node[lab] at (2.5*\dx,3.25) {six NS5-branes};
  \draw[{Stealth[length=4pt]}-{Stealth[length=4pt]}, line width=0.5pt] (2.5*\dx,1.4) -- (2.5*\dx,0.85);
  \node[note, anchor=west] at (2.5*\dx+0.1,1.12) {S-duality};
  \node[anchor=west] at (-1.6,0) {(b)};
  \foreach \i/\n in {0/1,1/2,2/3,3/2,4/1} {
    \foreach \j in {1,...,\n}
      \draw[line width=0.7pt] (\dx*\i,{0.2*(\j-(\n+1)/2)}) -- (\dx*\i+\dx,{0.2*(\j-(\n+1)/2)});
    \node[lab] at (\dx*\i+0.5*\dx,-0.62) {$\n$};
  }
  \foreach \i in {0,...,5} {
    \draw[fill=white, line width=0.7pt] (\dx*\i,0) circle (0.27);
    \draw[line width=0.7pt] (\dx*\i-0.19,-0.19) -- (\dx*\i+0.19,0.19) (\dx*\i-0.19,0.19) -- (\dx*\i+0.19,-0.19);
  }
  \node[lab] at (-0.5*\dx,-0.62) {$0$};
  \node[lab] at (5.5*\dx,-0.62) {$0$};
  \node[lab] at (2.5*\dx,-1.05) {six D5-branes};
\end{tikzpicture}
	\caption{The identity wall for $N=3$. (a) The brane configuration of the quiver (\ref{eq:wallquiver}): D3-branes suspended between $2N$ NS5-branes. (b) Its S-dual, in which the NS5-branes have become D5-branes, drawn as points in the plane of the figure. The number of D3-branes changes by one at each D5-brane. The numbers are those of the bow diagram (\ref{eq:wallbow}).}
	\label{fig:wallbranes}
\end{figure}
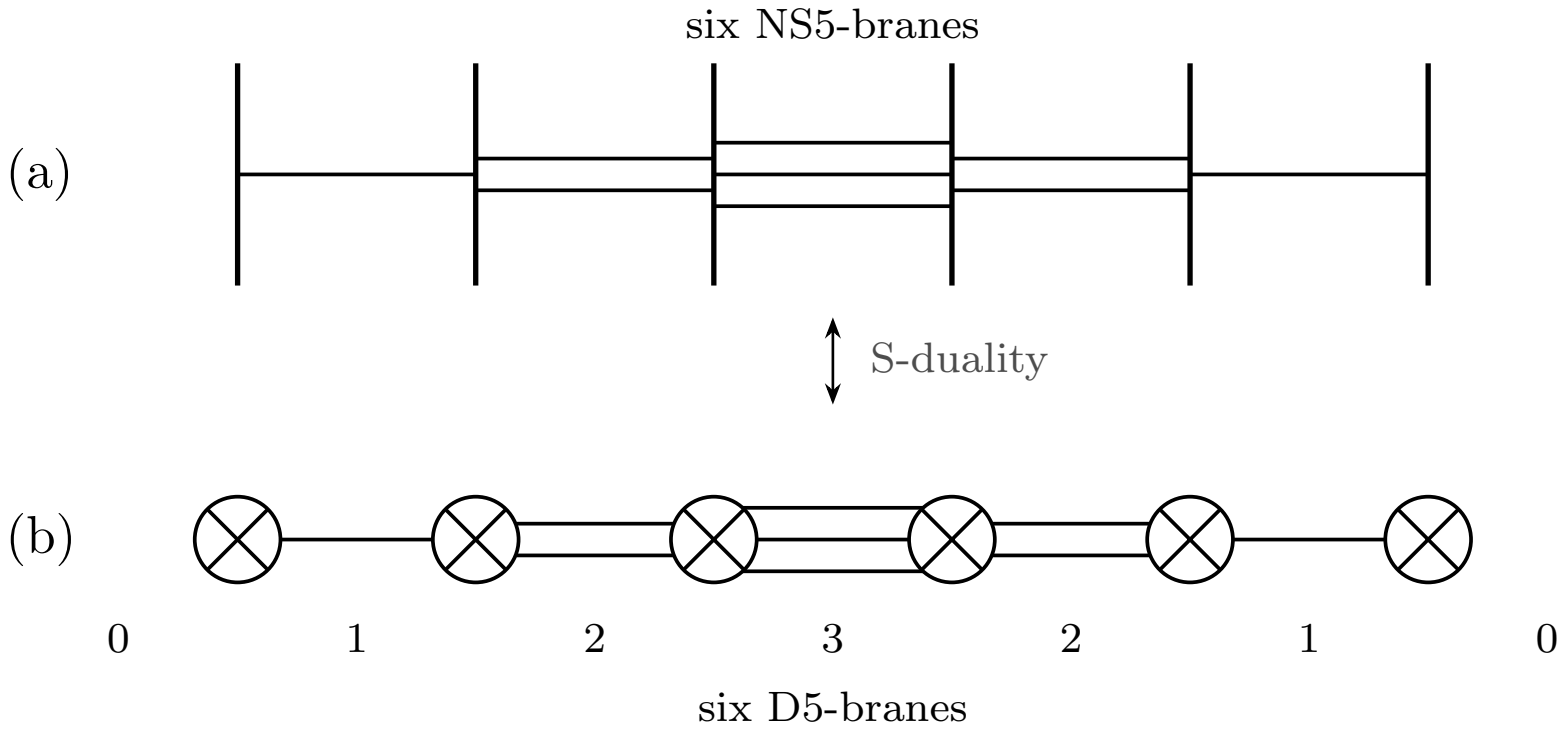

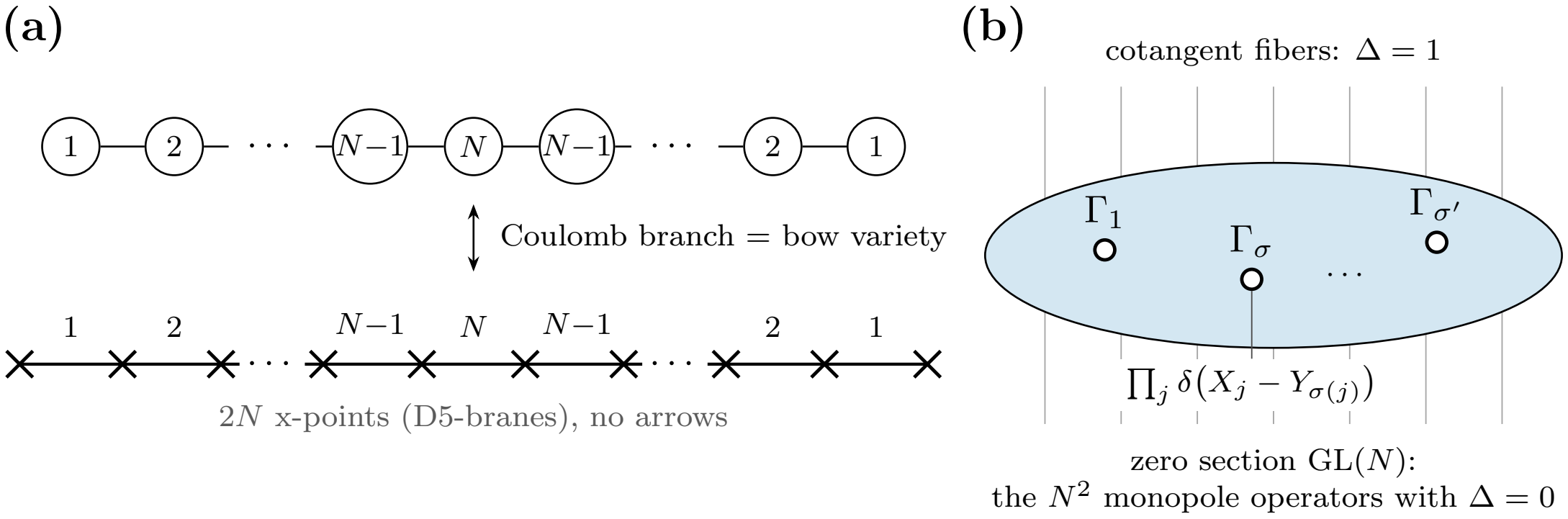
\begin{figure}[t]
	\centering
	\begin{tikzpicture}[
	    font=\footnotesize,
	    panel/.style={font=\normalsize\bfseries, anchor=north west, inner sep=0pt},
	    lead/.style={draw=black!70, line width=0.35pt},
	    orbit/.style={circle, draw=black, line width=0.9pt, fill=white, inner sep=0pt, minimum size=5.2pt},
	    Dfive/.style={cross out, draw=black, line width=0.9pt, minimum size=6pt, inner sep=0pt},
	    gnode/.style={circle, draw=black, line width=0.5pt, inner sep=0pt, minimum size=15pt, font=\scriptsize}]
	  \definecolor{strat}{RGB}{0,114,178}
	  \node[panel] at (-0.35cm,2.55cm) {(a)};
	  \node[panel] at (8.45cm,2.55cm) {(b)};
	  \begin{scope}[shift={(0.3cm,1.25cm)}]
	    \foreach \i/\x/\lab in {1/0/1, 2/0.95/2, 3/2.75/N{-}1, 4/3.7/N, 5/4.65/N{-}1, 6/6.45/2, 7/7.4/1}
	      \node[gnode] (q\i) at (\x,0) {$\lab$};
	    \draw[line width=0.5pt] (q1) -- (q2) -- (1.45,0) (2.25,0) -- (q3) -- (q4) -- (q5) -- (5.15,0) (5.95,0) -- (q6) -- (q7);
	    \node at (1.85,0) {$\cdots$};
	    \node at (5.55,0) {$\cdots$};
	  \end{scope}
	  \draw[{Stealth[length=4pt]}-{Stealth[length=4pt]}, line width=0.5pt] (4.0,0.72) -- (4.0,0.1);
	  \node[anchor=west, font=\scriptsize] at (4.1,0.41) {Coulomb branch $=$ bow variety};
	  \begin{scope}[shift={(0.3cm,-0.75cm)}]
	    \draw[line width=0.8pt] (-0.47,0) -- (1.55,0) (2.15,0) -- (5.25,0) (5.85,0) -- (7.87,0);
	    \node at (1.85,0) {$\cdots$};
	    \node at (5.55,0) {$\cdots$};
	    \foreach \x in {-0.47, 0.475, 1.38, 2.32, 3.225, 4.175, 5.08, 6.02, 6.925, 7.87} \node[Dfive] at (\x,0) {};
	    \foreach \x/\lab in {0/1, 0.95/2, 2.75/N{-}1, 3.7/N, 4.65/N{-}1, 6.45/2, 7.4/1}
	      \node[above=3pt, font=\scriptsize] at (\x,0) {$\lab$};
	    \node[below=6pt, font=\scriptsize, text=black!65] at (3.7,0) {$2N$ $\mathrm{x}$-points (D5-branes), no arrows};
	  \end{scope}
	  \begin{scope}[shift={(11.35cm,0.25cm)}]
	    \foreach \x in {-2.1,-1.4,-0.7,0,0.7,1.4,2.1}
	      \draw[black!35, line width=0.35pt] (\x,-1.55) -- (\x,1.55);
	    \filldraw[fill=strat!17, draw=black, line width=0.5pt] (0,0) ellipse [x radius=2.65, y radius=0.85];
	    \node[orbit] (o1) at (-1.55,0.05) {};
	    \node[orbit] (o2) at (-0.2,-0.22) {};
	    \node[orbit] (o3) at (1.5,0.12) {};
	    \node[font=\scriptsize] at (0.68,-0.18) {$\cdots$};
	    \node[anchor=south, inner sep=2.5pt] at (o1.north) {$\Gamma_{1}$};
	    \node[anchor=south, inner sep=2.5pt] at (o2.north) {$\Gamma_{\sigma}$};
	    \node[anchor=south, inner sep=2.5pt] at (o3.north) {$\Gamma_{\sigma'}$};
	    \node[anchor=north, font=\scriptsize, align=center, text width=5.2cm] at (0,-1.62) {zero section $\GL(N)$:\\ the $N^2$ monopole operators with $\Delta=0$};
	    \node[anchor=south, font=\scriptsize] at (0,1.6) {cotangent fibers: $\Delta=1$};
	    \node[anchor=north, font=\scriptsize, fill=white, inner sep=1.5pt] (dl) at (-0.2,-0.95) {$\prod_j\delta\big(X_j-Y_{\sigma(j)}\big)$};
	    \draw[lead] (o2) -- (dl.north);
	  \end{scope}
	\end{tikzpicture}
	\caption{The identity wall. \textnormal{\textbf{(a)}} The quiver obtained by gluing two $T[\U(N)]$ tails, and the bow diagram of its Coulomb branch, with the number of D3-branes on each segment. \textnormal{\textbf{(b)}} The Coulomb branch $T^*\GL(N)$. It consists of a single stratum. The frame orbits are the $N!$ tori $\Gamma_\sigma$ in the zero section, one for each permutation, and each of them is a frame with $N$ deltas.}
	\label{fig:wall}
\end{figure}

In the S-dual brane configuration there are $2N$ D5-branes and no NS5-brane, and the number of D3-branes grows by one at each D5-brane until it reaches $N$, and then decreases by one,
\begin{equation}\label{eq:wallbow}
	0\ \times\ 1\ \times\ 2\ \times\ \cdots\ \times\ N\ \times\ \cdots\ \times\ 2\ \times\ 1\ \times\ 0\ .
\end{equation}
The bow diagram has no arrows (figures~\ref{fig:wallbranes} and~\ref{fig:wall}). There are no Hanany--Witten transitions to perform, and no cobalanced presentation. One D3-brane ends on each D5-brane, so there are no Nahm poles, and by \eqref{eq:telescope} each half of the diagram collapses to a copy of $T^*\GL(N)$. The gauge group of the middle segment glues the two halves, and by \eqref{eq:unit} the Coulomb branch is
\begin{equation}\label{eq:wallspace}
	\mathcal{M}_\text{C}\;=\;\big(T^*\GL(N)\times T^*\GL(N)\big)/\!\!/\!\!/\,\GL(N)\;\cong\;T^*\GL(N)\ ,
\end{equation}
of quaternionic dimension $N^2$, the sum of the ranks in \eqref{eq:wallquiver}. We write a point as $(g,x)$, with $g$ an invertible matrix and $x$ a cotangent vector. The two factors of the topological symmetry act on $g$ by left and right multiplication, and the R-symmetry rescales $x$. The entries of $g$ are therefore $N^2$ monopole operators of vanishing R-spin, in the bifundamental representation; these are the operators that were found to condense in \cite{Comi:2025bad}. This is the trivial wall of section~\ref{sub:localmodels}, and the space assigned to the cylinder in \cite{Moore:2011ee}. For $N=1$ it is $T^*\C^\times$, the example of \cite[Sec.~3.5]{Gaibisso:thesis}. In the language of section~\ref{sub:walls}, the two S-duality walls have fused to the trivial wall: \eqref{eq:wallspace} is the gluing of two intervals into one, and $T^*\GL(N)$ is the moduli space of an interval on which no wall is left.

\subsubsection{Strata, orbits, and frames}

A quiver without flavors has $\lambda=0$ in Proposition~\ref{prop:unitary}, so the only stratum is $\kappa=0$ (Corollary~\ref{cor:strata}). This is as it should be for a smooth space. The slice is a point, and at every vacuum the theory consists of $N^2$ free twisted hypermultiplets.

The torus $\mathbb{T}$ is made of the diagonal matrices on the two sides and of the rescaling of $x$. It has no fixed points, since $g$ is invertible. The vacua with the largest unbroken symmetry are those with $x=0$ and $g$ the product of a diagonal matrix $D$ and a permutation matrix $P_\sigma$. They form $N!$ orbits,
\begin{equation}\label{eq:wallorbits}
	\Gamma_\sigma=\big\{(D\,P_\sigma,\,0)\big\}\cong(\C^\times)^N\ ,\qquad \sigma\in S_N\ ,
\end{equation}
which together make up the normalizer of the maximal torus of $\GL(N)$. Each of them is closed and is the whole set of vacua fixed by its stabilizer, so it is a frame orbit in the sense of section~\ref{sub:frames-orbits}; the Weyl group permutes them.

The data of \eqref{eq:frameformula} are now immediate. On $\Gamma_\sigma$ the $N$ nonzero entries of $g$ have an expectation value, and their charges \eqref{eq:chi} are $X_{\sigma(j)}-Y_j$. The remaining directions are the other $N^2-N$ entries of $g$, with charges $X_i-X_j$ once the deltas are imposed, and the $N^2$ entries of $x$, with charges $(\mathrm{i}Q-2m)+X_i-X_j$. Their contribution to \eqref{eq:frameformula} is \eqref{eq:wallmeasure}. We conclude that \eqref{eq:frameformula} reproduces \eqref{eq:wallZ}: there are $N!$ frames with $N$ deltas each, the frames are the elements of the Weyl group as in \eqref{eq:framecount}, and the measure in the denominator is the contribution of the $N^2$ free twisted hypermultiplets, $N$ of which appear as deltas. The theory is broken because the frame orbits are permuted by the Weyl group, and they are all there is: a single stratum and a trivial slice.

\subsection{Good, bad, evil and ugly SQCD}
\label{sub:sqcd}

\subsubsection{The bow and the Coulomb branch}

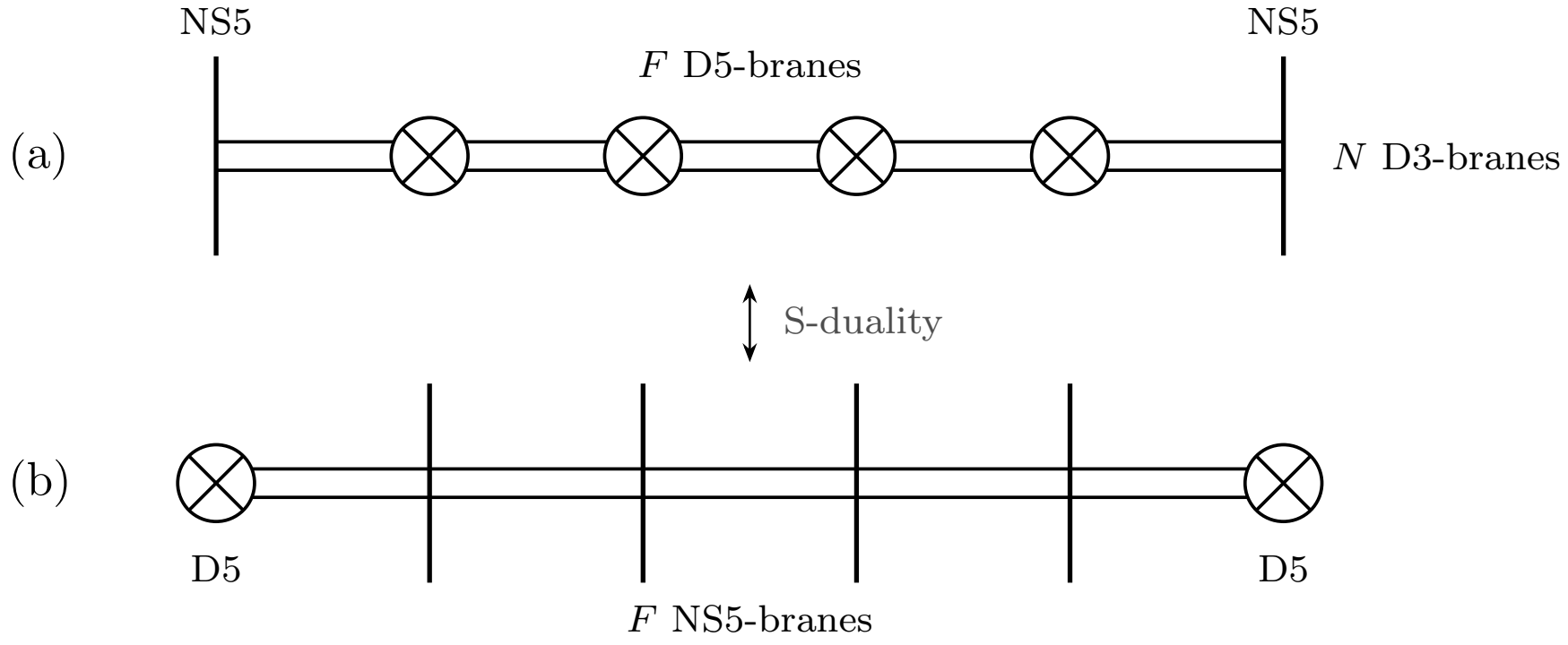
\begin{figure}[t]
	\centering
\begin{tikzpicture}[scale=1.05, font=\footnotesize, lab/.style={font=\scriptsize}, note/.style={font=\scriptsize, text=black!70}]
  \def\dx{1.5}
  \node[anchor=west] at (-1.6,2.3) {(a)};
  \foreach \j in {-1,1} \draw[line width=0.7pt] (0,{2.3+0.1*\j}) -- (5*\dx,{2.3+0.1*\j});
  \foreach \i in {0,5} \draw[line width=1pt] (\dx*\i,1.6) -- (\dx*\i,3.0);
  \foreach \i in {1,...,4} {
    \draw[fill=white, line width=0.7pt] (\dx*\i,2.3) circle (0.27);
    \draw[line width=0.7pt] (\dx*\i-0.19,2.11) -- (\dx*\i+0.19,2.49) (\dx*\i-0.19,2.49) -- (\dx*\i+0.19,2.11);
  }
  \node[lab] at (0,3.25) {NS5}; \node[lab] at (5*\dx,3.25) {NS5};
  \node[lab] at (2.5*\dx,2.95) {$F$ D5-branes};
  \node[lab, anchor=west] at (5*\dx+0.2,2.3) {$N$ D3-branes};
  \draw[{Stealth[length=4pt]}-{Stealth[length=4pt]}, line width=0.5pt] (2.5*\dx,1.4) -- (2.5*\dx,0.85);
  \node[note, anchor=west] at (2.5*\dx+0.1,1.12) {S-duality};
  \node[anchor=west] at (-1.6,0) {(b)};
  \foreach \j in {-1,1} \draw[line width=0.7pt] (0,{0.1*\j}) -- (5*\dx,{0.1*\j});
  \foreach \i in {1,...,4} \draw[line width=1pt] (\dx*\i,-0.7) -- (\dx*\i,0.7);
  \foreach \i in {0,5} {
    \draw[fill=white, line width=0.7pt] (\dx*\i,0) circle (0.27);
    \draw[line width=0.7pt] (\dx*\i-0.19,-0.19) -- (\dx*\i+0.19,0.19) (\dx*\i-0.19,0.19) -- (\dx*\i+0.19,-0.19);
  }
  \node[lab] at (0,-0.6) {D5}; \node[lab] at (5*\dx,-0.6) {D5};
  \node[lab] at (2.5*\dx,-0.95) {$F$ NS5-branes};
\end{tikzpicture}
	\caption{$\U(N)$ SQCD with $F$ flavors, drawn for $N=2$ and $F=4$. (a) The brane configuration of the theory: $N$ D3-branes between two NS5-branes, crossed by $F$ D5-branes. (b) Its S-dual, which is recorded by the balanced bow \eqref{eq:sqcdbow}: $N$ D3-branes end on each of the two D5-branes and cross $F$ NS5-branes.}
	\label{fig:sqcdbranes}
\end{figure}

\begin{figure}[t]
	\centering
\begin{tikzpicture}[
    font=\footnotesize,
    Dfive/.style={cross out, draw=black, line width=0.9pt, minimum size=6pt, inner sep=0pt},
    Dfree/.style={cross out, draw=strat, line width=1.1pt, minimum size=6pt, inner sep=0pt},
    NSfive/.style={-{Stealth[length=7pt,width=6.5pt]}, line width=0.8pt},
    dl/.style={above=3pt, font=\scriptsize},
    hd/.style={font=\scriptsize, text=black!65},
    rowlab/.style={anchor=west, align=left, font=\footnotesize}]
  \definecolor{strat}{RGB}{0,114,178}
  \def\bowunit{0.8}
  \newcommand{\bowrow}[2]{%
    \foreach \lab [count=\i from 0] in {#1} {
      \ifnum\lab=0 \draw[black!40, line width=0.5pt] (\i*\bowunit,0) -- ++(\bowunit,0);
      \else \draw[line width=0.8pt] (\i*\bowunit,0) -- ++(\bowunit,0); \fi
      \node[dl] at (\i*\bowunit+0.5*\bowunit,0) {$\lab$};
    }
    \foreach \j [count=\i from 1] in {#2} {
      \ifcase\j \draw[NSfive] (\i*\bowunit-0.25,0) -- (\i*\bowunit+0.25,0);
      \or \node[Dfive] at (\i*\bowunit,0) {};
      \or \node[Dfree] at (\i*\bowunit,0) {};
      \fi
    }}
  \node[hd, anchor=west] at (1.9,1.0) {balanced form};
  \node[hd, anchor=west] at (8.45,1.0) {after Hanany--Witten transitions};
  \node[rowlab] at (0,0.1) {good\\ $F=4$};
  \begin{scope}[shift={(1.45cm,0cm)}] \bowrow{0,2,2,2,2,2,0}{1,0,0,0,0,1} \end{scope}
  \draw[{Stealth[length=4pt]}-{Stealth[length=4pt]}, line width=0.5pt] (7.25,0) -- (7.75,0);
  \begin{scope}[shift={(8.0cm,0cm)}] \bowrow{0,1,2,2,2,1,0}{0,0,2,2,0,0} \end{scope}
  \node[hd, anchor=west] at (13.75,0) {cobalanced};
  \node[rowlab] at (0,-1.35) {bad\\ $F=2$};
  \begin{scope}[shift={(1.45cm,-1.45cm)}] \bowrow{0,2,2,2,0}{1,0,0,1} \end{scope}
  \draw[{Stealth[length=4pt]}-{Stealth[length=4pt]}, line width=0.5pt] (7.25,-1.45) -- (7.75,-1.45);
  \begin{scope}[shift={(8.0cm,-1.45cm)}] \bowrow{0,1,2,2,0}{0,0,2,1} \end{scope}
  \node[hd, anchor=west, align=left] at (13.75,-1.45) {one D5\\[-1pt] freed};
  \node[rowlab] at (0,-2.8) {evil\\ $F=1$};
  \begin{scope}[shift={(1.45cm,-2.9cm)}] \bowrow{0,2,2,0}{1,0,1} \end{scope}
  \draw[{Stealth[length=4pt]}-{Stealth[length=4pt]}, line width=0.5pt] (7.25,-2.9) -- (7.75,-2.9);
  \begin{scope}[shift={(8.0cm,-2.9cm)}] \bowrow{0,1,2,0}{0,1,1} \end{scope}
  \node[hd, anchor=west, align=left] at (13.75,-2.9) {none\\[-1pt] freed};
\end{tikzpicture}
	\caption{The bow of $\U(2)$ SQCD with $F$ flavors, in its balanced form \eqref{eq:sqcdbow} and after Hanany--Witten transitions that move the two D5-branes inward as far as possible. The numbers are those of D3-branes. For $F=4$ both D5-branes are freed (blue), and the diagram is that of the mirror quiver, $\U(1)-\U(2)-\U(1)$ with two flavors on the middle node. For $F=2$ one D5-brane is freed and $2N-F=2$ D3-branes still end on the other. For $F=1$ D3-branes end on both.}
	\label{fig:sqcdbow}
\end{figure}
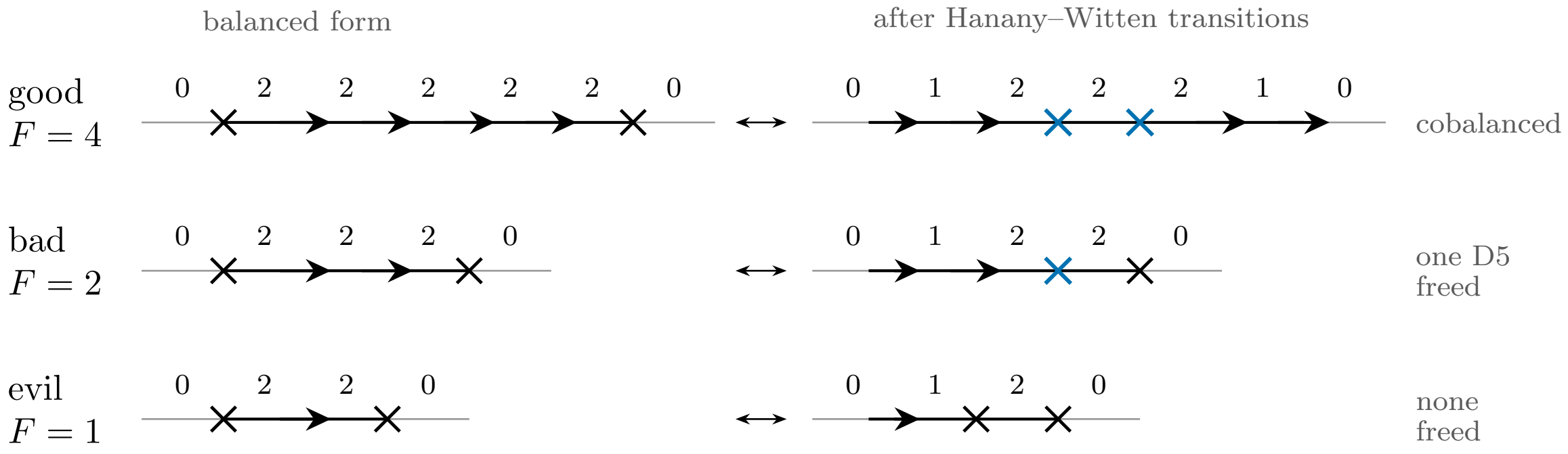

Consider $\U(N)$ with $F$ fundamental hypermultiplets. The theory is good for $F\geq2N$, ugly for $F=2N-1$ and bad otherwise; among the bad theories, those with $F<N$ are evil \cite{Comi:2025bad}. In the brane configuration of the theory $N$ D3-branes are suspended between two NS5-branes and cross $F$ D5-branes. The bow of the Coulomb branch is the S-dual configuration, with two $\mathrm{x}$-points and $F$ arrows,
\begin{equation}\label{eq:sqcdbow}
	0\ \times\ N\ \rightarrow\ N\ \rightarrow\ \cdots\ \rightarrow\ N\ \times\ 0\ ,
\end{equation}
in the notation of \eqref{eq:HWrule}; see figure~\ref{fig:sqcdbranes}. It is \eqref{eq:balancedbow} for a single gauge node. The diagram is balanced: the number of D3-branes does not jump across any arrow. This is the form in which the stratification theorem is stated (Theorem~\ref{thm:strata}), and it exists whether the theory is good or bad. $N$ D3-branes end on each D5-brane. A Hanany--Witten transition that moves a D5-brane across an NS5-brane detaches one of them: by \eqref{eq:HWrule}, after $k$ steps the diagram begins with
\begin{equation}
	0\ \rightarrow\ 1\ \rightarrow\ 2\ \rightarrow\ \cdots\ \rightarrow\ k\ \times\ N\ \rightarrow\ \cdots
\end{equation}
and $N-k$ D3-branes still end on the D5-brane. It therefore takes $N$ NS5-branes to free one D5-brane, and the trichotomy becomes a statement about how many there are (figure~\ref{fig:sqcdbow}).
\begin{itemize}
	\item If $F\geq 2N$ both D5-branes can be freed. The diagram is then cobalanced, the Coulomb branch is a Nakajima quiver variety by Theorem~\ref{thm:cobalanced}, and its quiver is the familiar mirror of SQCD.
	\item If $N\leq F<2N$ only one of them can be freed, and $2N-F$ D3-branes are left ending on the other.
	\item If $F<N$ neither can.
\end{itemize}

In the last two cases there is no cobalanced presentation: the would-be mirror quiver has negative ranks. The bow variety is nevertheless well defined and nonempty for every $N$ and $F$, of quaternionic dimension $N$. This agrees with the criterion of \cite{Gaibisso:2025}, by which a bow variety is nonempty if and only if the brane configuration is supersymmetric (Theorem~\ref{thm:susy}): the configuration is supersymmetric whether the theory is good or not.

The Coulomb branch admits a very concrete description \cite[Sec.~2(xii)]{Braverman:2016pwk}, which coincides with the one found in \cite{Assel:2017jgo} from the abelianized relations of \cite{Bullimore:2015lsa}. It is the space of four polynomials in one variable,
\begin{equation}\label{eq:sqcdX}
	Q(z)\,\widetilde Q(z)+U^+(z)\,U^-(z)=z^F\ ,\quad Q \text{ monic of degree } N\ ,\quad \deg U^\pm\leq N-1\ ,
\end{equation}
with $\widetilde Q$ determined by the other three. The coefficients of $Q$ are the Casimir invariants of the adjoint scalar, and those of
\begin{equation}\label{eq:sqcdDelta}
	U^\pm(z)=\sum_{a=0}^{N-1}u^\pm_a\,z^a\ ,\qquad \Delta(u^\pm_a)=\frac F2-a\ ,
\end{equation}
are the monopole operators of topological charge $\pm1$: the bare ones for $a=N-1$, and dressed ones for lower $a$. The variable $z$ has R-spin one, so that $Q$, $\widetilde Q$ and $U^\pm$ are homogeneous of R-spin $N$, $F-N$ and $\tfrac F2$. The theory is bad when some of the $u^\pm_a$ have non-positive R-spin.

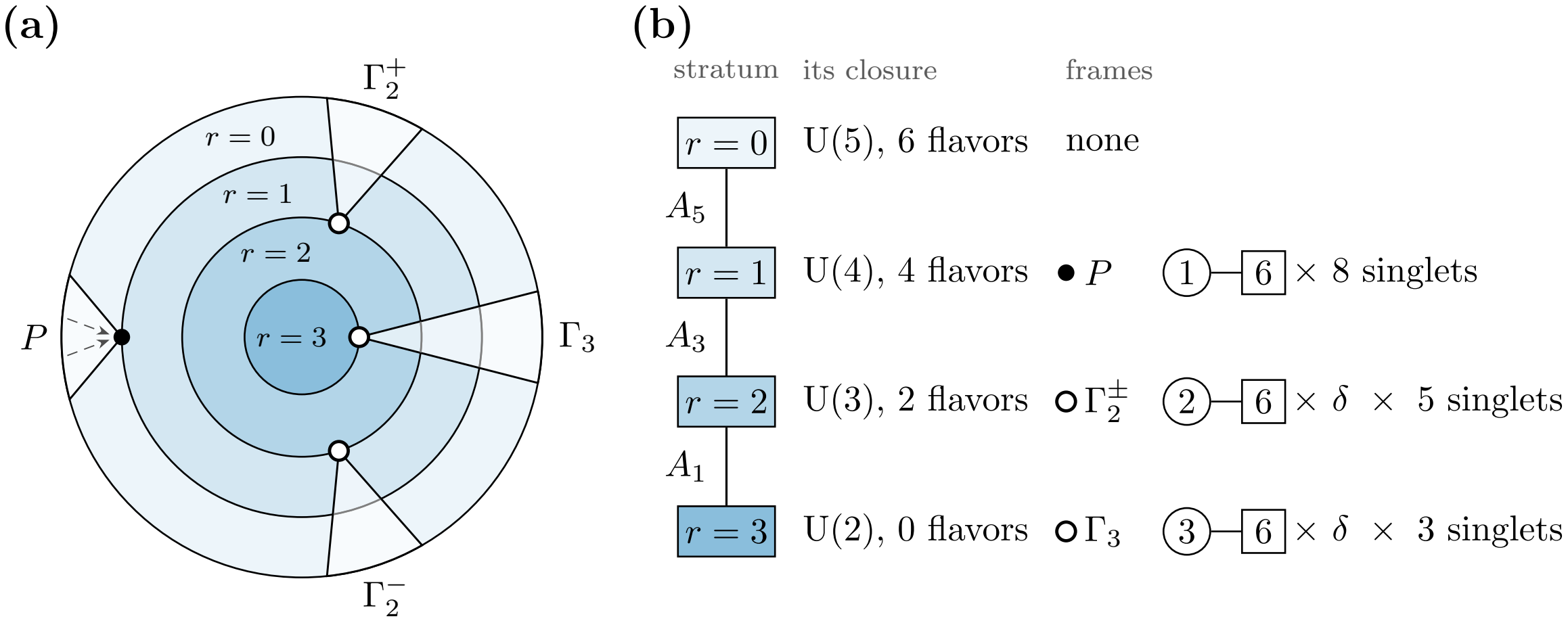
\begin{figure}[t]
	\centering
	\begin{tikzpicture}[
	    font=\footnotesize,
	    panel/.style={font=\normalsize\bfseries, anchor=north west, inner sep=0pt},
	    lead/.style={draw=black!70, line width=0.35pt},
	    cone/.style={draw=black, line width=0.55pt, fill=white, fill opacity=0.62},
	    fixedpt/.style={circle, fill=black, inner sep=0pt, minimum size=4.6pt},
	    orbit/.style={circle, draw=black, line width=0.9pt, fill=white, inner sep=0pt, minimum size=5.2pt},
	    gnode/.style={circle, draw=black, line width=0.5pt, inner sep=0pt, minimum size=13pt, font=\footnotesize},
	    fnode/.style={rectangle, draw=black, line width=0.5pt, inner sep=0pt, minimum size=12pt, font=\footnotesize},
	    hd/.style={font=\scriptsize, text=black!65}]
	  \definecolor{strat}{RGB}{0,114,178}
	  \node[panel] at (-2.95cm,3.25cm) {(a)};
	  \node[panel] at (3.2cm,3.25cm) {(b)};
	  \begin{scope}
	    \def\Ra{2.35}\def\Rb{1.76}\def\Rc{1.17}\def\Rd{0.56}
	    \fill[strat!7]  (0,0) circle (\Ra);
	    \fill[strat!17] (0,0) circle (\Rb);
	    \fill[strat!30] (0,0) circle (\Rc);
	    \fill[strat!46] (0,0) circle (\Rd);
	    \foreach \R in {\Ra,\Rb,\Rc,\Rd} \draw[line width=0.5pt] (0,0) circle (\R);
	    \filldraw[cone] (180:\Rb) -- (165:\Ra) arc (165:195:\Ra) -- cycle;
	    \filldraw[cone] (72:\Rc) -- (60:\Ra) arc (60:84:\Ra) -- cycle;
	    \filldraw[cone] (-72:\Rc) -- (-84:\Ra) arc (-84:-60:\Ra) -- cycle;
	    \filldraw[cone] (0:\Rd) -- (-11:\Ra) arc (-11:11:\Ra) -- cycle;
	    \foreach \R/\a/\b in {\Rb/64.2/79.8, \Rb/-79.8/-64.2, \Rc/-7.4/7.4, \Rb/-9.6/9.6}
	      \draw[line width=0.5pt, black!50] (\a:\R) arc (\a:\b:\R);
	    \draw[lead, densely dashed, -{Stealth[length=3.5pt]}] (175.5:2.3) -- (179.2:1.88);
	    \draw[lead, densely dashed, -{Stealth[length=3.5pt]}] (184.5:2.3) -- (180.8:1.88);
	    \node[fixedpt] (P)  at (180:\Rb) {};
	    \node[orbit]   (Op) at (72:\Rc) {};
	    \node[orbit]   (Om) at (-72:\Rc) {};
	    \node[orbit]   (Oc) at (0:\Rd) {};
	    \node[font=\scriptsize] at (107:2.055) {$r=0$};
	    \node[font=\scriptsize] at (107:1.465) {$r=1$};
	    \node[font=\scriptsize] at (107:0.865) {$r=2$};
	    \node[font=\scriptsize] at (-0.1,0)   {$r=3$};
	    \node at (180:2.62) {$P$};
	    \node at (72:2.66)  {$\Gamma_2^+$};
	    \node at (-72:2.66) {$\Gamma_2^-$};
	    \node at (0:2.7)    {$\Gamma_3$};
	  \end{scope}
	  \begin{scope}[shift={(4.15cm,0cm)}]
	    \node[hd] at (0,2.62) {stratum};
	    \node[hd, anchor=west] at (0.6,2.62) {its closure};
	    \node[hd, anchor=west] at (3.17,2.62) {frames};
	    \foreach \y/\r/\sh/\cl in {1.9/0/7/{$\U(5)$, $6$ flavors}, 0.63/1/17/{$\U(4)$, $4$ flavors}, -0.63/2/30/{$\U(3)$, $2$ flavors}, -1.9/3/46/{$\U(2)$, $0$ flavors}} {
	      \node[draw=black, line width=0.5pt, fill=strat!\sh, minimum width=27pt, minimum height=14pt, inner sep=0pt] (s\r) at (0,\y) {$r=\r$};
	      \node[anchor=west] at (0.6,\y) {\cl};
	    }
	    \foreach \a/\b/\k in {0/1/5, 1/2/3, 2/3/1}
	      \draw[line width=0.6pt] (s\a) -- (s\b) node[midway, left=1pt] {$A_{\k}$};
	    \node[anchor=west] at (3.17,1.9) {none};
	    \foreach \y/\r in {0.63/1, -0.63/2, -1.9/3} {
	      \node[gnode] (g\r) at (4.5,\y) {$\r$};
	      \node[fnode] (f\r) at (5.25,\y) {$6$};
	      \draw[line width=0.5pt] (g\r) -- (f\r);
	    }
	    \node[fixedpt] at (3.32,0.63) {};
	    \node[anchor=west, inner sep=2pt] at (3.42,0.63) {$P$};
	    \node[anchor=west, inner sep=2pt] at (5.45,0.63) {$\times\ 8$ singlets};
	    \node[orbit] at (3.32,-0.63) {};
	    \node[anchor=west, inner sep=2pt] at (3.42,-0.63) {$\Gamma_2^\pm$};
	    \node[anchor=west, inner sep=2pt] at (5.45,-0.63) {$\times\ \delta\ \times\ 5$ singlets};
	    \node[orbit] at (3.32,-1.9) {};
	    \node[anchor=west, inner sep=2pt] at (3.42,-1.9) {$\Gamma_3$};
	    \node[anchor=west, inner sep=2pt] at (5.45,-1.9) {$\times\ \delta\ \times\ 3$ singlets};
	  \end{scope}
	\end{tikzpicture}
	\caption{Strata, slices and frames for $\U(5)$ with six flavors. \textnormal{\textbf{(a)}} The Coulomb branch, with the closures of its four strata drawn as nested disks in the manner of \cite{Assel:2017jgo}; their complex dimensions decrease inwards, from ten to four. The torus $\mathbb{T}$ has one fixed point $P$ (dot) and three closed orbits (circles). The white wedges are the transverse slices at these loci, which are Coulomb branches of good theories, and the dashed lines are the orbits that end on $P$. \textnormal{\textbf{(b)}} The same data as a chain. Consecutive strata are separated by a Kleinian singularity. Each frame orbit is a frame of the partition function, drawn as in \cite{Comi:2025bad}: a gauge node and a flavor node for the interacting part, a $\delta$ for a delta function, and the number of free chiral singlets. The stratum $r=0$ carries no frame, and the stratum $r=2$ carries two.}
	\label{fig:sqcd}
\end{figure}

\subsubsection{Strata and slices}

For SQCD the weights of Proposition~\ref{prop:unitary} are integers, and the strata form a chain (Corollary~\ref{cor:strata}), labeled by
\begin{equation}
	r=0,1,\dots,\min\big(N,\lfloor F/2\rfloor\big)\ .
\end{equation}
In terms of \eqref{eq:sqcdX}, the stratum $r$ is the locus where $z^r$ is the highest power of $z$ that divides all four polynomials.\footnote{The four polynomials can have a common root only at $z=0$, by \eqref{eq:sqcdX}, and where they do the Jacobian of \eqref{eq:sqcdX} drops rank. The locus where $z$ divides all of them is thus an irreducible subvariety of the singular locus, of the same dimension, and therefore the whole of it; one then iterates.} Dividing them by $z^r$ shows that its closure is the Coulomb branch of $\U(N-r)$ with $F-2r$ flavors. The transverse slice is the Coulomb branch of the good theory $\U(r)$ with $F$ flavors, and between the strata $r-1$ and $r$ it is the Kleinian singularity $A_{F-2r+1}$. In the brane configuration of the theory, the stratum $r$ is where $r$ of the D3-branes sit on the D5-branes and can break on them, so that the Higgs branch of $\U(r)$ with $F$ flavors opens up.

This is the nested structure found by Assel and Cremonesi \cite{Assel:2017jgo}, who verified the absence of further singular loci for $N=2,3$ and obtained the product structure from the relations near the singular loci. Here it follows for all $N$ and $F$ from the stratification theorem of \cite{Nakajima:2016hyt}, and it is rigid: strata are labeled by dominant weights, which for a single gauge node are totally ordered. In other words, for the balanced bow \eqref{eq:sqcdbow} the partial order of Theorem~\ref{thm:strata} collapses to a filtration of the Coulomb branch by the closures of its strata, each contained in the previous one, and the Hasse diagram is a line. When the theory is bad the chain does not end on a point. Its last element, $r=\lfloor F/2\rfloor$, is the Coulomb branch of $\U(N-\lfloor F/2\rfloor)$ with one flavor or none, which is smooth and of positive dimension.

\subsubsection{Fixed points and orbits}

The torus $\mathbb{T}$ has rank two: the R-symmetry and the topological symmetry. Its frame orbits can be found by hand.

\begin{proposition}\label{prop:sqcdorbits}
Let $F\leq 2N-2$. The frame orbits of $\mathbb{T}$ on the Coulomb branch \eqref{eq:sqcdX} are the following.
\begin{enumerate}
	\item If $F\geq N$, the fixed point
	\begin{equation}\label{eq:sqcdP}
		P\,:\qquad Q=z^N\ ,\quad \widetilde Q=z^{F-N}\ ,\quad U^\pm=0\ ,
	\end{equation}
	which lies in the stratum $r=F-N$.
	\item For every $r$ with $\max(F-N+1,0)\leq r\leq\lfloor F/2\rfloor$, the two orbits
	\begin{equation}\label{eq:sqcdorbits}
		\Gamma_r^\pm\,:\qquad Q=z^N\ ,\quad \widetilde Q=0\ ,\quad U^\pm=c\,z^r\ ,\quad U^\mp=c^{-1}z^{F-r}\ ,\qquad c\in\C^\times\ ,
	\end{equation}
	which lie in the stratum $r$ and coincide when $F=2r$.
\end{enumerate}
A stratum with $r<F-N$ contains no frame orbit: its vacua with unbroken symmetry lie on two orbits that end on $P$.
\end{proposition}

\begin{proof}
A vacuum preserves a combination of the R-symmetry and of $q$ times the topological symmetry when all operators charged under it vanish. By \eqref{eq:sqcdDelta}, this leaves $Q=z^N$, a single coefficient $\tilde c$ of $\widetilde Q$, that of $z^{F-N}$, and one monopole operator of each sign, $c_+=u^+_a$ and $c_-=u^-_b$ with $a=\tfrac F2+q$ and $b=\tfrac F2-q$; each of these is present only if its label is an integer in the allowed range. Equation \eqref{eq:sqcdX} then reduces to
\begin{equation}\label{eq:quadric}
	\tilde c+c_+\,c_-=1\ .
\end{equation}
If both monopole operators are present, the solutions with $\tilde c=0$ form the orbit \eqref{eq:sqcdorbits} with $r=\min(a,b)$, and this requires $r>F-N$. The solutions with $\tilde c\neq0$ lie in the stratum of $P$; they are closed orbits as well, but they come in a one-parameter family, labeled by the invariant $c_+c_-$, and are flat directions of the free hypermultiplets at $P$. If only one monopole operator is present, then $\tilde c=1$, which requires $F\geq N$, and the solutions form a line through $P$, whose points other than $P$ lie in the stratum $r=a$ or $r=b$, with $r\leq F-N$. These orbits are not closed.
\end{proof}

On $\Gamma_r^\pm$ two monopole operators of opposite charge condense, with product one, and the unbroken symmetry is the combination of the R-symmetry and the topological symmetry under which they are neutral. There are $2N-F-1$ such orbits when $F\geq N$, and $F+1$ when $F<N$.

\subsubsection{Frames}

The partition function of bad SQCD was obtained in \cite{Giacomelli:2023ums,Comi:2025bad}. Schematically, and omitting contact terms,
\begin{equation}\label{eq:sqcdZ}
\begin{split}
	Z_{S^3_b}\big[\U(N),F\big]\;=\;&\sum_{\widetilde N}\ \sum_{\beta=\pm1}\ \delta\Big(Y_1-Y_2+\beta\,\big(\tfrac F2-\widetilde N\big)(\mathrm{i}Q-2m)\Big)\\
	&\qquad\times\big(2N-2\widetilde N-1\text{ chirals}\big)\times Z_{S^3_b}\big[\U(\widetilde N),F\big]\\[2pt]
	&+\ \big(4N-2F\text{ chirals}\big)\times Z_{S^3_b}\big[\U(F-N),F\big]\ ,
\end{split}
\end{equation}
where $Y_1-Y_2$ is the FI parameter, the sum runs over $\max(F-N+1,0)\leq\widetilde N\leq\lfloor F/2\rfloor$, only one value of $\beta$ occurs when $F=2\widetilde N$, and the last term is absent in the evil case. Table~\ref{tab:sqcddict} compares it with \eqref{eq:frameformula}, and figure~\ref{fig:sqcd} shows an example.\footnote{For $N\leq5$ we have verified by computer algebra that the fixed loci are those of Proposition~\ref{prop:sqcdorbits}, and that the entries of table~\ref{tab:sqcddict} reproduce the formulas of \cite[Sec.~4.1]{Comi:2025bad} factor by factor.}

\begin{table}[t]
\centering
\renewcommand{\arraystretch}{1.25}
\begin{tabular}{@{}p{7.2cm}p{7.6cm}@{}}
\toprule
Coulomb branch & Partition function \\
\midrule
fixed point $P$ & frame without delta, $\U(F-N)$ with $F$ flavors \\
orbit $\Gamma_r^\pm$ & frame with one delta, $\U(\widetilde N)$ with $F$ flavors, $\widetilde N=r$ and $\beta=\pm1$ \\
charge \eqref{eq:chi} of the monopole operator $u^\pm_r$ that condenses on $\Gamma^\pm_r$ & argument of the delta \\
other directions tangent to the stratum at $\Gamma_r^\pm$, with charges $w\,(\mathrm{i}Q-2m)$ for $w=1,\dots,N-r$ and $w=-1,\dots,-(N-r-1)$ & the $2N-2\widetilde N-1$ chirals \\
action of the unbroken symmetry on the slice & FI parameter $\beta\,(N-\tfrac F2)(\mathrm{i}Q-2m)$ of $\U(\widetilde N)$ \\
directions tangent to the stratum at $P$: $u^\pm_a$ with $F-N\leq a\leq N-1$ & the $4N-2F$ chirals \\
\bottomrule
\end{tabular}
\caption{Bad SQCD: the geometry of the frame orbits against the frames of \eqref{eq:sqcdZ}.}
\label{tab:sqcddict}
\end{table}

The geometric description of \cite{Assel:2017jgo} and the frame decomposition of \cite{Giacomelli:2023ums,Comi:2025bad} are two views of the same stratified space, and they answer different questions. The first lists the strata, each with its own infrared theory. The second lists the frame orbits, and these do not populate the strata evenly. A stratum carries a frame only if its closure, the Coulomb branch of $\U(N-r)$ with $F-2r$ flavors, has no more flavors than colors: with equal numbers it contains the fixed point, and with fewer flavors the two orbits $\Gamma^\pm_r$. The shallower strata are invisible to the partition function. Their most symmetric vacua flow into $P$, along the Coulomb branch of the good theory that lives there.

Three further remarks. The fixed point $P$ is the symmetric vacuum of \cite{Assel:2017jgo}, and its frame is the dual theory of \cite{Yaakov:2013fza}; it is neither the top nor the bottom of the chain. It exists if and only if one of the two D5-branes of the bow can be freed, and the $2N-F$ D3-branes left on the other match the $2N-F$ free twisted hypermultiplets found at $P$. The evil theories are those in which neither can be freed and $\mathbb{T}$ has no fixed point; all of their frames carry a delta, and a generic FI parameter leaves no vacuum. Finally, the most singular locus of \cite{Assel:2017jgo} is the deepest frame, and for even $F$ its delta is simply $\delta(Y_1-Y_2)$: there the R-symmetry of the ultraviolet theory is unbroken, and it is the topological symmetry alone that is spontaneously broken.

Unlike the identity wall, bad SQCD is not broken. Its frame orbits lie in different strata, the monopole operators that condense on them have different dressing, and the interacting theories of the frames differ.

\subsection{A sphere with one full and two simple punctures}
\label{sub:trinion}

\subsubsection{The theory and its bow}

Our last example comes from class $\mathcal{S}$. Consider the 6D theory of type $A_{N-1}$ on a sphere with one full puncture and two simple punctures. For $N=2$ this is the trinion, four free hypermultiplets. For $N\geq3$ the configuration is bad. It does not define a 4D theory by itself; it appears when two simple punctures of a larger surface collide, as in the strongly coupled limit of 4D $\SU(N)$ SQCD with $2N$ flavors \cite{Gaiotto:2009we}. Its Higgs branch at finite area was studied by Gaiotto, Moore and Tachikawa \cite[Sec.~4.2]{Gaiotto:2011xs}. By 3D mirror symmetry this Higgs branch is the Coulomb branch of a star-shaped quiver \cite{Benini:2010uu}: a $\U(N)$ node attached to a $T[\U(N)]$ tail and to two $\U(1)$ nodes. One $\U(1)$ decouples, and removing it leaves the linear quiver
\begin{equation}\label{eq:trinionquiver}
	1-2-\cdots-(N-1)-N-1
\end{equation}
with one fundamental flavor on the node of rank $N$. That node sees $N+1$ flavors, so the quiver is bad for $N\geq3$. The balanced tail carries the $\U(N)$ symmetry of the full puncture, each simple puncture contributes a $\U(1)$, and a diagonal $\U(1)$ acts trivially. The partition function of the star-shaped quiver was studied in \cite[Sec.~5]{Comi:2025bad} with the dualization algorithm. It is a sum of $N!/2$ identical frames, and the theory is broken.

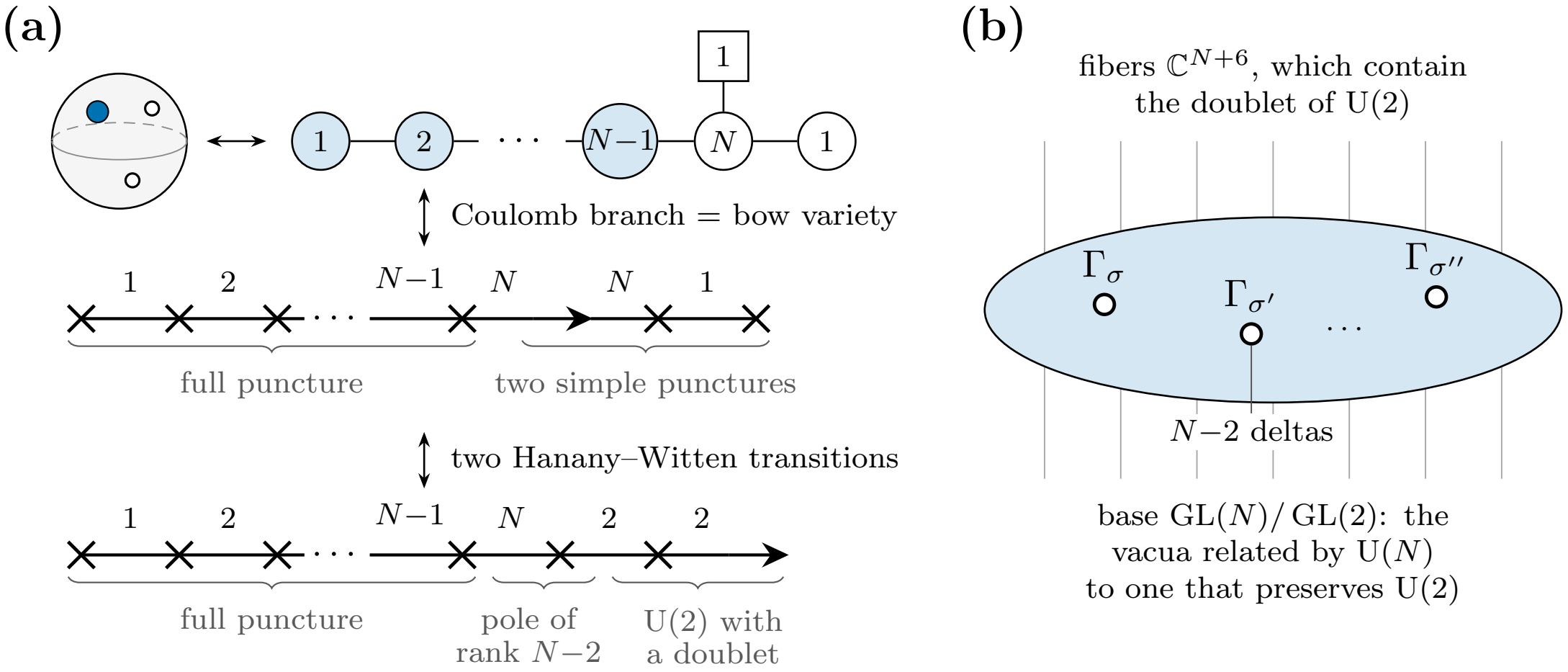
\begin{figure}[t]
	\centering
	\begin{tikzpicture}[
	    font=\footnotesize,
	    panel/.style={font=\normalsize\bfseries, anchor=north west, inner sep=0pt},
	    lead/.style={draw=black!70, line width=0.35pt},
	    orbit/.style={circle, draw=black, line width=0.9pt, fill=white, inner sep=0pt, minimum size=5.2pt},
	    Dfive/.style={cross out, draw=black, line width=0.9pt, minimum size=6pt, inner sep=0pt},
	    NSfive/.style={-{Stealth[length=7pt,width=6.5pt]}, line width=0.8pt},
	    gnode/.style={circle, draw=black, line width=0.5pt, inner sep=0pt, minimum size=15pt, font=\scriptsize},
	    fnode/.style={rectangle, draw=black, line width=0.5pt, inner sep=0pt, minimum size=13pt, font=\scriptsize},
	    hd/.style={font=\scriptsize, text=black!65},
	    br/.style={decorate, decoration={brace, mirror, amplitude=3pt}, line width=0.4pt, draw=black!65}]
	  \definecolor{strat}{RGB}{0,114,178}
	  \node[panel] at (-0.35cm,3.3cm) {(a)};
	  \node[panel] at (8.45cm,3.3cm) {(b)};
	  \begin{scope}[shift={(0.75cm,2.05cm)}]
	    \filldraw[fill=black!4, draw=black, line width=0.5pt] (0,0) circle (0.62);
	    \draw[black!45, line width=0.35pt] (-0.62,0) arc (180:360:0.62 and 0.17);
	    \draw[black!45, line width=0.35pt, densely dashed] (0.62,0) arc (0:180:0.62 and 0.17);
	    \node[circle, fill=strat, draw=black, line width=0.4pt, inner sep=0pt, minimum size=5.6pt] at (-0.2,0.27) {};
	    \node[circle, fill=white, draw=black, line width=0.6pt, inner sep=0pt, minimum size=3.6pt] at (0.3,0.3) {};
	    \node[circle, fill=white, draw=black, line width=0.6pt, inner sep=0pt, minimum size=3.6pt] at (0.12,-0.36) {};
	  \end{scope}
	  \draw[{Stealth[length=4pt]}-{Stealth[length=4pt]}, line width=0.5pt] (1.55,2.05) -- (2.1,2.05);
	  \begin{scope}[shift={(2.6cm,2.05cm)}]
	    \foreach \i/\x/\lab/\sh in {1/0/1/17, 2/0.95/2/17, 3/2.75/N{-}1/17, 4/3.7/N/0, 5/4.65/1/0}
	      \node[gnode, fill=strat!\sh] (q\i) at (\x,0) {$\lab$};
	    \node[fnode] (fl) at (3.7,0.78) {$1$};
	    \draw[line width=0.5pt] (q1) -- (q2) -- (1.45,0) (2.25,0) -- (q3) -- (q4) -- (q5) (q4) -- (fl);
	    \node at (1.85,0) {$\cdots$};
	  \end{scope}
	  \draw[{Stealth[length=4pt]}-{Stealth[length=4pt]}, line width=0.5pt] (3.55,1.62) -- (3.55,1.08);
	  \node[anchor=west, font=\scriptsize] at (3.65,1.35) {Coulomb branch $=$ bow variety};
	  \begin{scope}[shift={(0.4cm,0.42cm)}]
	    \draw[line width=0.8pt] (0,0) -- (2.05,0) (2.65,0) -- (4.15,0) (4.68,0) -- (6.2,0);
	    \draw[NSfive] (4.15,0) -- (4.7,0);
	    \node at (2.35,0) {$\cdots$};
	    \foreach \x in {0, 0.9, 1.8, 3.5, 5.3, 6.2} \node[Dfive] at (\x,0) {};
	    \foreach \x/\lab in {0.45/1, 1.35/2, 3.02/N{-}1, 3.88/N, 4.95/N, 5.75/1}
	      \node[above=3pt, font=\scriptsize] at (\x,0) {$\lab$};
	    \draw[br] (-0.12,-0.2) -- (3.62,-0.2) node[midway, below=4pt, hd] {full puncture};
	    \draw[br] (4.05,-0.2) -- (6.32,-0.2) node[midway, below=4pt, hd] {two simple punctures};
	  \end{scope}
	  \draw[{Stealth[length=4pt]}-{Stealth[length=4pt]}, line width=0.5pt] (3.55,-0.62) -- (3.55,-1.14);
	  \node[anchor=west, font=\scriptsize] at (3.65,-0.88) {two Hanany--Witten transitions};
	  \begin{scope}[shift={(0.4cm,-1.75cm)}]
	    \draw[line width=0.8pt] (0,0) -- (2.05,0) (2.65,0) -- (5.95,0);
	    \draw[NSfive] (5.95,0) -- (6.5,0);
	    \node at (2.35,0) {$\cdots$};
	    \foreach \x in {0, 0.9, 1.8, 3.5, 4.4, 5.3} \node[Dfive] at (\x,0) {};
	    \foreach \x/\lab in {0.45/1, 1.35/2, 3.02/N{-}1, 3.95/N, 4.85/2, 5.7/2}
	      \node[above=3pt, font=\scriptsize] at (\x,0) {$\lab$};
	    \draw[br] (-0.12,-0.2) -- (3.62,-0.2) node[midway, below=4pt, hd] {full puncture};
	    \draw[br] (3.78,-0.2) -- (4.72,-0.2) node[midway, below=4pt, xshift=-4pt, hd, align=center] {pole of\\[-1pt] rank $N{-}2$};
	    \draw[br] (4.88,-0.2) -- (6.45,-0.2) node[midway, below=4pt, xshift=4pt, hd, align=center] {$\U(2)$ with\\[-1pt] a doublet};
	  \end{scope}
	  \begin{scope}[shift={(11.35cm,0.5cm)}]
	    \foreach \x in {-2.1,-1.4,-0.7,0,0.7,1.4,2.1}
	      \draw[black!35, line width=0.35pt] (\x,-1.55) -- (\x,1.55);
	    \filldraw[fill=strat!17, draw=black, line width=0.5pt] (0,0) ellipse [x radius=2.65, y radius=0.85];
	    \node[orbit] (o1) at (-1.55,0.05) {};
	    \node[orbit] (o2) at (-0.2,-0.22) {};
	    \node[orbit] (o3) at (1.5,0.12) {};
	    \node[font=\scriptsize] at (0.68,-0.18) {$\cdots$};
	    \node[anchor=south, inner sep=2.5pt] at (o1.north) {$\Gamma_{\sigma}$};
	    \node[anchor=south, inner sep=2.5pt] at (o2.north) {$\Gamma_{\sigma'}$};
	    \node[anchor=south, inner sep=2.5pt] at (o3.north) {$\Gamma_{\sigma''}$};
	    \node[anchor=south, font=\scriptsize, align=center] at (0,1.6) {fibers $\C^{N+6}$, which contain\\ the doublet of $\U(2)$};
	    \node[anchor=north, font=\scriptsize, fill=white, inner sep=1.5pt] (dl) at (-0.2,-0.95) {$N{-}2$ deltas};
	    \draw[lead] (o2) -- (dl.north);
	    \node[anchor=north, font=\scriptsize, align=center, text width=5.4cm] at (0,-1.62) {base $\GL(N)/\GL(2)$: the vacua related by $\U(N)$\\ to one that preserves $\U(2)$};
	  \end{scope}
	\end{tikzpicture}
	\caption{A sphere with one full and two simple punctures. \textnormal{\textbf{(a)}} The sphere, with the full puncture drawn as a filled dot; the quiver \eqref{eq:trinionquiver}, whose shaded tail belongs to the full puncture; and the two bow diagrams \eqref{eq:trinionbow} and \eqref{eq:trinionbowHW} of its Coulomb branch, with the number of D3-branes on each segment. Crosses are D5-branes and arrows are NS5-branes. \textnormal{\textbf{(b)}} The Coulomb branch, a vector bundle over $\GL(N)/\GL(2)$. It consists of a single stratum. The frame orbits are $N!/2$ tori $\Gamma_\sigma$ in the zero section, and each of them is a frame with $N-2$ deltas.}
	\label{fig:trinion}
\end{figure}

The S-dual brane configuration has $N+2$ D5-branes and one NS5-brane,
\begin{equation}\label{eq:trinionbow}
	0\ \times\ 1\ \times\ 2\ \times\ \cdots\ \times\ N\ \rightarrow\ N\ \times\ 1\ \times\ 0\ .
\end{equation}
Its left half is that of the identity wall \eqref{eq:wallbow}. One D3-brane ends on each of the first $N$ D5-branes, which is the full puncture, and by \eqref{eq:telescope} and \eqref{eq:unit} this half contributes a copy of $T^*\GL(N)$ that drops out of the quotient. On the right, $N-1$ D3-branes end on a single D5-brane. This is the Nahm pole of a simple puncture, and the NS5-brane is the other simple puncture (figure~\ref{fig:trinion}). Without the last two D5-branes the diagram would describe the bifundamental hypermultiplet of the NS5-brane, a pair of $N\times N$ matrices $A$ and $B$, which is the sphere with two full punctures and one simple puncture \cite[Sec.~3.6]{Gaiotto:2011xs}. The pole constrains its moment map, and the Coulomb branch is
\begin{equation}\label{eq:trinionspace}
	\mathcal{M}_\text{C}\;=\;\big\{(A,B)\ :\ AB\in\mathcal{S}\big\}\ ,
\end{equation}
where $\mathcal{S}=\mathcal{S}_{1,N}\subset\mathfrak{gl}(N)$ is the Slodowy slice of section~\ref{sub:localmodels}, the space of normal forms \eqref{eq:normalform} with $m=1$ and $n=N$. It has dimension $N+2$, so the quaternionic dimension of $\mathcal{M}_\text{C}$ is $\tfrac12(N^2+N+2)$, the sum of the ranks in \eqref{eq:trinionquiver}. This is the description of \cite{Gaiotto:2011xs}. The symmetry $\U(N)$ acts on the columns of $A$ and on the rows of $B$, and the entries of the two matrices are monopole operators of \eqref{eq:trinionquiver}.

Two Hanany--Witten transitions \eqref{eq:HWrule} move the NS5-brane to the right end,
\begin{equation}\label{eq:trinionbowHW}
	0\ \times\ 1\ \times\ 2\ \times\ \cdots\ \times\ N\ \times\ 2\ \times\ 2\ \rightarrow\ 0\ .
\end{equation}
Now $N-2$ D3-branes end on one D5-brane, with a pole of rank $N-2$, and the remaining two cross one more D5-brane before they end on the NS5-brane. In this presentation the bow variety reads
\begin{equation}\label{eq:trinionHW}
	\mathcal{M}_\text{C}\;\cong\;\big(\Hur(2,N)\times T^*\C^2\big)/\!\!/\!\!/\,\GL(2)\ .
\end{equation}
Here $\Hur(2,N)$ is the space of pairs $(u,\eta')$ of section~\ref{sub:localmodels}, which is the Higgs branch of a sphere with a full puncture and a puncture of type $[N-2,1,1]$, and $T^*\C^2$ is a hypermultiplet in the doublet of $\GL(2)$, contributed by the D5-brane that the two D3-branes cross. The equivalence of \eqref{eq:trinionspace} and \eqref{eq:trinionHW} was conjectured in \cite[Sec.~4.2]{Gaiotto:2011xs}, for special unitary groups, as the reason why two colliding simple punctures leave behind an $\SU(2)$ gauge group. As a statement about holomorphic symplectic varieties it is an instance of Theorem~\ref{thm:HW}.

The second presentation makes the structure of the space transparent. The moment map equation of $\GL(2)$ determines the block $h$ of $\eta'$ in terms of the doublet, and $\GL(2)$ acts freely on $u$. The Coulomb branch is therefore a vector bundle over the homogeneous space $\GL(N)/\GL(2)$, with fiber $\C^{N+6}$. Its zero section is the orbit under $\GL(N)$ of a vacuum that preserves $\U(2)$.

\subsubsection{Strata, orbits, and frames}

A linear quiver with a single flavor has a fundamental weight for $\lambda$ in Proposition~\ref{prop:unitary}. No other dominant weight lies below a fundamental weight of $\mathfrak{sl}(n)$, so there is a single stratum, as for the identity wall (Corollary~\ref{cor:strata}). The Coulomb branch is smooth, the slice is a point, and at every vacuum the theory consists of $\tfrac12(N^2+N+2)$ free twisted hypermultiplets. No vacuum preserves $\U(N)$, since $A$ and $B$ cannot both vanish, as noted in \cite{Gaiotto:2011xs}.

The torus $\mathbb{T}$ is made of the Cartan torus of $\U(N)$, of the two $\U(1)$ symmetries of the simple punctures, and of the R-symmetry. We denote the corresponding real masses by $X_1,\dots,X_N$, by $Y_1$ and $Y_2$, and by $m$. The FI parameters of \eqref{eq:trinionquiver} are the differences of consecutive entries of $(X_1,\dots,X_N,Y_1,Y_2)$.

\begin{proposition}\label{prop:trinionorbits}
Let $N\geq3$. The torus $\mathbb{T}$ has no fixed point on the Coulomb branch \eqref{eq:trinionspace}. Its frame orbits are the tori $\Gamma_\sigma\cong(\C^\times)^{N-2}$ on which $A$ and $B$ vanish except for the entries
\begin{equation}\label{eq:trinionorbits}
	A_{i+2,\,\sigma(i)}=d_i\ ,\qquad B_{\sigma(i),\,i+1}=d_i^{-1}\ ,\qquad d_i\in\C^\times\ ,\quad i=1,\dots,N-2\ ,
\end{equation}
one for each ordered choice $\sigma(1),\dots,\sigma(N-2)$ of distinct elements of $\{1,\dots,N\}$. There are $N!/2$ of them, and the Weyl group of $\U(N)$ permutes them.
\end{proposition}

\begin{proof}
A point of \eqref{eq:trinionspace} is fixed by the Cartan torus of $\U(N)$ only if $A=B=0$, which is excluded. For the orbits we use \eqref{eq:trinionHW}. The torus acts linearly on the fibers of the bundle, so the fixed locus of any of its subgroups contains, together with a vacuum, the point of the zero section below it. A frame orbit therefore lies in the zero section, the space of cosets of $\GL(2)$ in $\GL(N)$. There $\mathbb{T}$ acts on $u$ from one side through $\U(N)$, and from the other side by diagonal matrices in the block of the pole, through the R-symmetry and one of the two $\U(1)$ symmetries. Up to the $\U(1)$ that acts trivially, the unbroken part of $\mathbb{T}$ has rank at most four, and rank four requires $u$ to be the product of a diagonal matrix and a permutation matrix. In terms of $A$ and $B$ these cosets are \eqref{eq:trinionorbits}. Every tangent direction at such a vacuum that does not point along the orbit is charged under the unbroken torus (table~\ref{tab:triniondict}), so $\Gamma_\sigma$ is a frame orbit. When the unbroken torus is smaller, a count of dimensions shows that its fixed locus is larger than the orbit.\footnote{Let $S$ be the unbroken torus at the coset of $u$, viewed as a subgroup of the maximal torus of $\GL(N)$ obtained by conjugating the diagonal matrices with $u$, and let $Z(S)$ be its centralizer. The fixed locus of $S$ through the coset has dimension $\dim Z(S)-\dim\big(Z(S)\cap\GL(2)\big)$, and for $N\geq4$ the orbit has dimension $N+2-\dim S$. Since $\dim Z(S)-N$ is even and $\dim\big(Z(S)\cap\GL(2)\big)$ is two or four, the two can agree only if $\dim S$ is four or two, and the second possibility is excluded by inspection; $N=3$ is similar. For $N=3$ and $N=4$ we have also checked the statement by listing the vacua of the zero section according to which entries of $A$ and $B$ vanish.}
\end{proof}

On $\Gamma_\sigma$ the product $AB$ is the normal form with all parameters set to zero. The moment map $BA$ of $\U(N)$ is nilpotent, with Jordan blocks of sizes $N-2$, $1$ and $1$, and $\U(N)$ is broken to the $\U(2)$ that acts on the two basis vectors not selected by $\sigma$. Its $\SU(2)$ subgroup is the gauge group of \cite{Gaiotto:2011xs}; we come back to the abelian factor at the end of this section.

The data of \eqref{eq:frameformula} can now be read off. The $N-2$ nonzero entries of $B$ take an expectation value on $\Gamma_\sigma$. They are monopole operators with one unit of flux on each node of the tail of \eqref{eq:trinionquiver} from the $\sigma(i)$-th to the one of rank $N$, dressed $i-1$ times, and their charges \eqref{eq:chi} are
\begin{equation}\label{eq:trinioncharges}
	\chi_i\;=\;X_{\sigma(i)}-Y_1+\Big(i-\frac{N-1}{2}\Big)(\mathrm{i}Q-2m)\ ,\qquad i=1,\dots,N-2\ .
\end{equation}
The undressed ones have R-spin $\tfrac12(3-N)$, which is not positive, and this is why the quiver is bad. The other $N^2+4$ tangent directions are free chirals, and there is no interacting part. Equation \eqref{eq:frameformula} therefore gives
\begin{equation}\label{eq:trinionZ}
	Z_{S^3_b}\;=\;\sum_{\sigma}\ \prod_{i=1}^{N-2}\delta\big(\chi_i\big)\ \times\ \big(N^2+4\text{ chirals}\big)\ ,
\end{equation}
a sum of $N!/2$ terms that differ by a permutation of the $X_j$. The chirals are listed in table~\ref{tab:triniondict}.

This agrees with \cite[Sec.~5.6]{Comi:2025bad}, where the form of the frames for general $N$ was inferred from explicit computations at low $N$. There are $N!/2$ frames, permuted by the Weyl group of $\U(N)$ modulo that of the unbroken group. The deltas of \eqref{eq:trinionZ} are the ones found there,\footnote{In the notation of \cite{Comi:2025bad}, $X_j=U_j$, $Y_1=-(W_2+Z_2)$ and $Y_2=-(W_1+Z_2)$, on the support of the additional delta mentioned below.} where they are interpreted as a nilpotent expectation value for the moment map of $\U(N)$, of the same type $[N-2,1,1]$. The doublet is the single twisted hypermultiplet that each frame contains besides the free chirals. For $N=3$ and $N=4$, where the frames are written out in full, the chirals agree with table~\ref{tab:triniondict} one by one.\footnote{For $N\leq6$ we have computed the tangent weights at $\Gamma_\sigma$ by computer algebra, and they are those of table~\ref{tab:triniondict}. For $N=3,4$ they reproduce the frames of \cite[secs.~5.2 and 5.3]{Comi:2025bad} factor by factor.} The star-shaped quiver has one more delta and one more chiral in every frame. They come from the $\U(1)$ that we removed, which multiplies the Coulomb branch by a cylinder $T^*\C^\times$.

\begin{table}[t]
\centering
\renewcommand{\arraystretch}{1.25}
\begin{tabular}{@{}p{7.6cm}p{7.2cm}@{}}
\toprule
Coulomb branch & Partition function \\
\midrule
orbit $\Gamma_\sigma$ & one of the $N!/2$ frames \\
charges \eqref{eq:trinioncharges} of the entries of $B$ that condense on $\Gamma_\sigma$ & arguments of the $N-2$ deltas of the nilpotent VEV \\
moment map $BA$ on $\Gamma_\sigma$, nilpotent of type $[N-2,1,1]$, and unbroken $\U(2)$ with masses $X_a$ & nilpotent VEV of the moment map; $\U(N)$ broken to $\SU(2)$ once the decoupled $\U(1)$ is included \\
doublet in the fiber, with charges $\tfrac12(\mathrm{i}Q-2m)\pm(X_a-Y_2)$ & twisted hypermultiplet in the doublet of $\SU(2)$ \\
directions with charges $w\,(\mathrm{i}Q-2m)\pm(X_a-Y_1)$ for $w=-\tfrac{N-3}{2},\dots,\tfrac{N-1}{2}$; neutral directions with charges $w\,(\mathrm{i}Q-2m)$, of which there are $N-1-w$ for $1\leq w\leq N-2$ and $N-2+w$ for $3-N\leq w\leq-1$ & the other chirals of the frame \\
factor $T^*\C^\times$ of the decoupled $\U(1)$ & one more delta, and a chiral of charge $\mathrm{i}Q-2m$ \\
\bottomrule
\end{tabular}
\caption{A sphere with one full and two simple punctures: the geometry of the frame orbits against the frames of \cite{Comi:2025bad}.}
\label{tab:triniondict}
\end{table}

The theory is broken in the sense of section~\ref{sub:frames-orbits}: its frame orbits are permuted by the Weyl group of $\U(N)$, and their number is \eqref{eq:framecount} with $H=\U(2)$. The geometry behind this is the bundle structure of \eqref{eq:trinionHW}. The Coulomb branch is fibered over a single orbit of the global symmetry, and the frames are the most symmetric vacua of that orbit. We expect the same structure for the other star-shaped quivers with a full tail that are conjectured to be broken in \cite[Sec.~4.3]{Comi:2025bad}, but we have not studied them.

The comparison with the identity wall is instructive. Both Coulomb branches are smooth and consist of a single stratum, and neither has a fixed point. For the wall the base is the group $\GL(N)$ itself, the condensing monopole operators have vanishing R-spin, and the two $\U(N)$ symmetries are broken to their diagonal. Here the Hanany--Witten transitions produce a pole of rank $N-2$. The condensing operators then carry R-spin, so that the deltas involve the axial mass, and a $\U(2)$ survives together with its doublet. For $N=3$ there is no pole, and of the fourteen complex dimensions ten are accounted for by the broken generators and four by the doublet, which is the counting of \cite{Gaiotto:2011xs}. 
When $\U(N)$ is gauged, as happens when the sphere is glued to another surface along its full puncture, the $N-2$ deltas Higgs the gauge group to $\U(2)$, and the additional delta of the star-shaped quiver reduces it to the $\SU(2)$ of \cite{Gaiotto:2011xs,Comi:2025bad}.

We have treated a single surface. It suggests that, for surfaces with a full puncture, the brane diagram supplies both the space and its most symmetric vacua, and that statements about colliding punctures become Hanany--Witten transitions. A systematic dictionary between punctured surfaces and bows is left for future work.

\section{Future directions}
\label{sec:conc}

We have argued that bow varieties are the natural geometric setting for (good and) bad 3D $\mathcal{N}=4$ theories of unitary type, and that the frames of the partition function are a feature of the action of the global symmetry on them. Several directions suggest themselves.

The first concerns class $\mathcal{S}$. The example of section~\ref{sub:trinion} is the simplest instance of a relation between punctured surfaces and bows. The sphere with two full punctures is the bow without arrows of section~\ref{sub:identity}, and the sphere with two full punctures and a simple one is obtained from two such bows joined by a bifundamental hypermultiplet \cite[Sec.~3.6]{Gaiotto:2011xs}. It would be very interesting to have a one-to-one map between suitably generalized bows and Higgs branches of class $\mathcal{S}$ that extends these cases to arbitrary punctures and genus. Since the mirror of a sphere with three punctures is a star-shaped quiver with three legs \cite{Benini:2010uu},\footnote{The Higgs branches of these quivers have a well-studied multiplicative relative. Character varieties of punctured surfaces, with the monodromies at the punctures in the closures of fixed conjugacy classes, are realized by multiplicative quiver varieties of crab-shaped quivers, whose singularities and symplectic resolutions are analyzed in \cite{Schedler:2018vrt}.} the generalization must allow for junctions at which several intervals meet. Bows of this kind would describe on the same footing the Sicilian theories and the broken theories with several $T[\U(N)]$ tails of \cite{Comi:2025bad}, and the gluing of surfaces in the 2D TQFT of \cite{Moore:2011ee} would become the joining of intervals. A step in this direction is taken in \cite[Ch.~6]{Gaibisso:thesis}, where Hanany--Witten transitions are established at the star-shaped nodes of bows of type $D$. These arise from brane systems with an ON$^-$ orientifold, and their gauge nodes are still unitary. It is also found there that the correspondence between brane systems and bow varieties does not extend to type $D$ in the naive way, and building blocks taken from the category of \cite{Moore:2011ee} are suggested as a remedy. A different definition of bow varieties of type $D$ is proposed in \cite{Nakajima:2026jee}, in which the end of the bow is a new building block and not a pair of five-branes; whether it agrees with the earlier ones is an open question.

A second direction is a derivation of the frames. Conjecture~\ref{conj:frames} has the form of a sum over the vacua that survive the real masses, that is, over the loci of the bow variety that are fixed by a subtorus of $\mathbb{T}$. For a theory with isolated massive vacua, a sum of this kind is what Higgs branch localization produces \cite{Benini:2013yva,Fujitsuka:2013fga}. To apply it here one needs an ultraviolet theory whose Higgs branch is the bow variety, which is the subject of \cite{bows2}, and a treatment of the noncompact families of vacua from which the deltas arise. Such a derivation would also fix the contact terms that we have not compared. A related problem is a criterion for brokenness in terms of the bow diagram alone. The cylinder with a full puncture and one of type $[N-M,1^M]$, for which frames are given in \cite{Comi:2025bad}, is a natural next test.

Circular quivers are a third. For bows of affine type $A$ the strata carry an additional label, a partition, and we expect it to be the counterpart of fission (section~\ref{sub:magnetic}). Working this out would extend the comparison with decay and fission beyond linear quivers, and would give a geometric handle on quivers that are bad only globally. Beyond type $A$, bow varieties have been defined for underlying quivers of general type \cite{Gaibisso:2024,Gaibisso:thesis}, and it is natural to ask whether they describe bad unitary quivers of other shapes in the same way. Orthosymplectic quivers are a harder problem: there Higgs branches need not be normal (see Remark~\ref{rem:normality} in appendix~\ref{app:geom}). An analog of the bow construction is nevertheless taking shape. The Coulomb branches of orthosymplectic quivers of linear and circular shape are identified with orthosymplectic bow varieties in \cite{FHN}. In \cite{Nakajima:2026jee} the Coulomb branch of a linear unitary quiver that ends on a symplectic node is shown to be a bow variety of type $D$, with no restriction on the ranks or on the number of flavors \cite[Thm.~7.14]{Nakajima:2026jee}. The new building block is the S-dual of an O5$^-$-plane as described in \cite{Gaiotto:2008ak}, a Nahm pole followed by the gauging of the symmetry that commutes with it: a wall in the sense of section~\ref{sec:COHS} that is not a five-brane. Goodness is not assumed, and this opens the way to treating bad theories with a symplectic gauge group along the lines of this paper. Among them is $\mathrm{USp}(2k)$ with $2k$ flavors, whose Coulomb branch has two most singular points, so that no single SCFT governs the infrared \cite{Assel:2018exy,Bourget:2023cgs}. For $k=1$ the bow variety is the surface $\xi^2=\delta\,(\tfrac14-\eta^2)$ \cite[Prop.~6.9]{Nakajima:2026jee}, and at each of its two singular points the cone of Claim~\ref{cl:vacuum} is $\C^2/\mathbb{Z}_2$. On the side of the partition function the dualization algorithm has been extended to bad theories with symplectic gauge groups and antisymmetric matter in \cite{Comi:2026sp}. We do not know of an analog for non-simply-laced quivers. On the mathematical side, the relation of the frame orbits to the fixed points and stable envelopes of \cite{Rimanyi:2020tvh,Stroppel:2023,Lyu:2026gm} deserves to be understood.

The walls of this paper have codimension one. Bows are also related to line defects, in two ways. The 3D theories have half-BPS Wilson and vortex lines, which are exchanged by mirror symmetry \cite{Assel:2015oxa} and whose junctions carry algebras of local operators \cite{Dimofte:2019zzj}. And in the $\Omega$-background the brane configurations of this paper define line operators of 4D Chern--Simons theory, whose phase spaces are bow varieties \cite{Ishtiaque:2022bck}. It would be interesting to study lines in bad theories, in particular how a line and its endpoints behave across the strata and frames described here, and to compare with the general results on line defects with endpoints and cusps \cite{Cuomo:2024cusp,Cuomo:2026lightcone}.

Another direction leads away from eight supercharges. The stable degeneration is defined for every klt singularity, so that the map $\RG_p$ makes sense for the moduli space of a theory with four supercharges, where it is no longer trivial on germs (appendix~\ref{sub:kstab}). For branes at Calabi--Yau cones it would make the proposal of \cite{Collins:2016icw} constructive: where the test of K-stability says only that a chiral ring must degenerate, $\RG_p$ applied to the vertex returns a definite cone, and we expect it to be the chiral ring of the infrared fixed point, possibly after the further degeneration of \cite{LiWangXu:2021}. For M2-branes at Calabi--Yau fourfolds this could be tested against $F$-maximization, which at large $N$ is volume minimization \cite{Martelli:2011qj,Jafferis:2011zi}. It would also be interesting to understand in these terms the chiral ring stability of \cite{Benvenuti:2017lle}, which for the polynomial terms of appendix~\ref{subsub:crs} does not change the ring, and to know whether the relation \eqref{eq:FvsVol} between the sphere free energy and the volume has a counterpart at finite $N$. Identity walls also exist with four supercharges. Two improved bifundamentals, which are SCFTs with superpotentials that include monopole operators, glue to an identity wall, with an index or partition function made of Dirac deltas and a global symmetry spontaneously broken to its diagonal subgroup \cite{Benvenuti:2024mpn}; the moduli spaces of the building blocks are computed in \cite{Benvenuti:2025odh}. It would be interesting to know whether these walls have a geometric description comparable to the $T^*\GL(N,\C)$ of section~\ref{sub:identity}.

Finally, appendix~\ref{sub:4DEFT} stops short of a 3D Lagrangian whose Higgs branch is a general bow variety. Such a theory, the subject of the companion paper~\cite{bows2}, would make mirror symmetry for bad theories a statement about ultraviolet descriptions and not only about their infrared limits. There is also an intermediate regime, below the scale set by the gauge couplings and above the scale at which one zooms in on a single vacuum. Because the moduli spaces of bad theories are singular, this regime cannot be described by a 3D $\mathcal{N}=4$ sigma model on the bow variety alone: at the singular strata additional degrees of freedom become massless, and the sigma model breaks down. A natural framework that encodes the algebro-geometric structure of the infrared, singularities included, is the B-twisted sigma model of Rozansky and Witten \cite{Rozansky:1996bq,Kapustin:2008sc}, with target the derived quotient stack of bow data \cite{PTVV} in place of the bow variety.\footnote{We thank C.~Closset for discussions on this point. For sigma models on stacks see also \cite{Pantev:2005rh,Pantev:2005wj,Pantev:2005zs}.} The twist removes the dependence on the metric, and hence on the separations of the walls. The stack remembers the unbroken gauge group along each stratum and, where the moment map fails to be flat, operators of nonzero ghost number. Mirror symmetry can be formulated at this level, as an equivalence between this theory and the A-twist of the quiver gauge theory \cite{Teleman:2014jaa,Costello:2018fnz}, and it implies, stratum by stratum, the matching of the twisted sectors of the SCFTs that live there. Since the twisted theory is invariant under the renormalization group, and the stack is read off directly from 4D SYM with impurity walls, this framework does not require a 3D ultraviolet Lagrangian for the bow theory.

\section*{Acknowledgments}

We are grateful to S.~Benvenuti, C.~Closset, S.~Garavaglia, A.~Hanany, C.~Y.~Mak, H.~Nakajima, S.~Pasquetti, and S.~Razamat for useful discussions, to A.~Eghrari for collaboration on a related project, and to T.~Gaibisso for extended discussions and for collaboration at an early stage of this project. This work grew out of a discussion session on the relation between bows and 3D theories at the workshop \href{https://sites.google.com/view/symplectic-singularities-susy/home}{Symplectic Singularities and Supersymmetric QFT}, held at UPJV in Amiens in July 2023; one of us (M.F.) is grateful to its organizers and participants. One of us (K.K.) thanks the organizers of the workshop \href{https://agenda.infn.it/event/49945/}{Quivers, Symmetries and SCFTs 2026} at SISSA in Trieste, for support, and its participants for stimulating discussions. We thank the University of Milano-Bicocca and Imperial College London for hospitality at various stages of this work. Our work has been supported by the Royal Society International Exchanges grant IES\textbackslash R2\textbackslash 242034. This work forms part of the Ph.D.\ project of K.K., supported by the Engineering and Physical Sciences Research Council [Studentship 2934922].

\appendix

\section{Moduli spaces of 3D \texorpdfstring{$\mathcal{N}=4$}{N=4} theories}
\label{app:geom}

This appendix assembles the dictionary between 3D $\mathcal{N}=4$ theories and the algebraic geometry of their moduli spaces of vacua. It contains the definitions and the proofs behind section~\ref{sub:brief}: Claim~\ref{cl:vacuum} there combines Theorem~\ref{thm:rg} and Claim~\ref{prop:slice} below. Section~\ref{sub:qfts} concerns an arbitrary 3D $\mathcal{N}=4$ theory, whose branches are symplectic singularities with no preferred point and no preferred scaling. Section~\ref{sub:scfts} specializes to SCFTs, where superconformal symmetry supplies both, and the branches become \emph{conical}. Section~\ref{sub:rg} connects the two: to each vacuum $p$ of a general theory we associate the cone $\RG_p(\mathcal{M})$, obtained by degenerating $\mathcal{M}$ along the canonical good $\C^\times$-action at $p$, and we interpret it as the corresponding branch of the SCFT to which the theory flows at $p$.

Much of the dictionary is folklore, but we could not find it collected in one place, and two entries commonly stated in the physics literature require correction: the identification of the infrared limit with the ordinary tangent cone (section~\ref{subsub:tangentcone}), and the description of what replaces the SCFT for bad theories (section~\ref{subsub:frames}).

\subsection{Moduli spaces as symplectic singularities}
\label{sub:qfts}

\subsubsection{Branches of vacua}
\label{subsub:branches}

A 3D $\mathcal{N}=4$ theory has R-symmetry $\SU(2)_\text{C}\times\SU(2)_\text{H}$, and correspondingly two distinguished branches of the moduli space of vacua: the Coulomb branch $\mathcal{M}_\text{C}$, on which $\SU(2)_\text{H}$ is unbroken, and the Higgs branch $\mathcal{M}_\text{H}$, on which $\SU(2)_\text{C}$ is unbroken.\footnote{The full moduli space is in general a union of $\mathcal{M}_\text{C}$, $\mathcal{M}_\text{H}$, and mixed branches along which both R-symmetry factors are partly broken. All statements below are made branch by branch.} Supersymmetry makes each branch hyperk\"ahler where it is smooth. Choosing an $\mathcal{N}=2$ subalgebra selects one complex structure $I$, and with it a holomorphic symplectic form $\Omega=\omega_J+\mathrm{i}\,\omega_K$. From now on we regard a branch $\mathcal{M}$ as a complex variety with the Poisson structure defined by $\Omega$, and return to the metric only in section~\ref{subsub:metric}.

When $\mathcal{M}$ is affine, it is $\Spec$ of the corresponding chiral ring \cite{Luty:1995sd}. The Higgs branch is protected and given by the hyperk\"ahler quotient \cite{Hitchin:1986ea}, whereas $\mathcal{M}_\text{C}$ receives perturbative and instanton corrections \cite{Seiberg:1996nz} and is defined as the spectrum of the ring of dressed monopole operators \cite{Cremonesi:2013lqa,Bullimore:2015lsa}, given a rigorous construction in \cite{Nakajima:2015txa,Braverman:2016wma,Braverman:2016pwk}; a physical derivation of the abelianized description of \cite{Bullimore:2015lsa} was given in \cite{Dedushenko:2018icp}.

The theory may be deformed by real and complex masses and FI parameters. Complex parameters deform the ring, while real ones (partially) resolve the variety. We include both, so $\mathcal{M}$ need be neither a cone nor affine.

\subsubsection{Symplectic singularities}
\label{subsub:sympsing}

\begin{definition}[{\cite{Beauville:1999}}]\label{def:sympsing}
A normal complex variety $\mathcal{M}$ has \emph{symplectic singularities} if its smooth locus carries a holomorphic symplectic form $\Omega$ whose pullback to some (equivalently, any) resolution $\widetilde{\mathcal{M}}\to\mathcal{M}$ extends to a holomorphic two-form.
\end{definition}

The extended form may degenerate on the exceptional locus, so a symplectic \emph{resolution} is not required. Note also that the definition is local and involves no $\C^\times$-action.

\begin{theorem}\label{thm:branches}
The following have symplectic singularities:
\begin{enumerate}
\item the Coulomb branch of any gauge theory with matter of cotangent type \cite{Bellamy:2023};
\item Nakajima quiver varieties, for arbitrary parameters \cite{BellamySchedler};
\item affine type $A$ bow varieties whose diagram contains at least one arrow.
\end{enumerate}
\end{theorem}

\begin{proof}[Proof of (3)]
By \cite[Prop.~4.4]{Nakajima:2016hyt}, a neighborhood of any point of such a bow variety, in the complex analytic topology, is isomorphic as a symplectic space to a neighborhood of the origin in $\mathfrak{M}_0\times\C^{2k}$, with $\mathfrak{M}_0$ a quiver variety at zero parameters. By (2) the latter has symplectic singularities. This property is local in the analytic topology, being equivalent to having rational Gorenstein singularities and a holomorphic symplectic form on the smooth locus \cite{Namikawa:2001}.
\end{proof}

\begin{remark}[Normality]\label{rem:normality}
Normality is automatic for $\mathcal{M}_\text{C}$ \cite{Braverman:2016wma} but is a hypothesis for $\mathcal{M}_\text{H}$. Beyond unitary gauge groups the hyperk\"ahler quotient can fail to be normal, or even irreducible. Closures of nilpotent orbits of orthogonal and symplectic Lie algebras, which arise as Higgs branches of orthosymplectic quivers, need not be normal \cite{KraftProcesi:1982}, and the Higgs branch of $\mathrm{Sp}(N)$ with $2N$ flavors is a union of two cones \cite{Ferlito:2016grh}. In such cases the statements below apply to the normalization of each irreducible component. For the unitary theories of this paper the issue does not arise, by Theorem~\ref{thm:branches}.
\end{remark}

\subsubsection{Vacua, strata, and slices}
\label{subsub:slices}

A symplectic singularity is a union of finitely many smooth symplectic manifolds, its symplectic leaves \cite{Kaledin:2006}. When the space arises as a symplectic or hyperk\"ahler quotient, as bow varieties do, such pieces are the loci on which a given part of the gauge group is left unbroken, and they are known as \emph{strata} \cite{Sjamaar:1991,Mayrand:2018}. We use this name throughout.\footnote{For the Coulomb branches of linear quivers the strata were determined in \cite{Nakajima:2016hyt}, and they are the symplectic leaves \cite{Muthiah:2019jif}.} The physical dictionary is the following \cite{Bourget:2019aer}: a stratum $\mathcal{L}\subset\mathcal{M}$ is a connected family of vacua with the same massless spectrum and the same interacting infrared degrees of freedom, its dimension counts the massless multiplets parameterizing motion along it, and the transverse geometry encodes the interacting degrees of freedom left over. The strata are partially ordered by inclusion of closures, and this partial order is the Hasse diagram of the Higgs mechanism.

\begin{theorem}[Local structure {\cite{Kaledin:2006}}]\label{thm:kaledin}
Let $p\in\mathcal{L}\subset\mathcal{M}$. The formal completion of $\mathcal{M}$ at $p$ decomposes as a product of Poisson formal schemes,
\begin{equation}\label{eq:slice}
	\widehat{\mathcal{M}}_p \;\cong\; \widehat{\mathcal{L}}_p \,\widehat{\times}\, \widehat{\mathcal{S}}_p\ ,
\end{equation}
where the transverse slice $\mathcal{S}_p$ is again a symplectic singularity, with $\{p\}$ as a zero-dimensional stratum. Moreover $\widehat{\mathcal{S}}_p$ carries a $\C^\times$-action that rescales the symplectic form.
\end{theorem}

This is the singular counterpart of the Darboux--Weinstein splitting theorem. For bow varieties \eqref{eq:slice} holds in an analytic neighborhood and not only formally, by the result of \cite{Nakajima:2016hyt} quoted above.

Two remarks are in order. First, \eqref{eq:slice} is \emph{local}: in general neither $\mathcal{M}$ nor a Zariski neighborhood of $p$ is a product. Second, the theorem does not say that the $\C^\times$-action on the slice has positive weights. That the action can be chosen \emph{good}, so that the slice is a cone, was conjectured by Kaledin and proved only recently. We return to this in section~\ref{subsub:canonical}, since it is precisely what is needed to extract an SCFT from $p$.

\subsubsection{The chiral sheaf: chiral rings beyond affine moduli}
\label{subsub:chiral}

When real parameters are switched on, $\mathcal{M}$ is in general not affine, and the global chiral ring $H^0(\mathcal{M},\mathcal{O}_\mathcal{M})$ no longer determines it. For example, $T^*\mathbb{P}^1$ and $\C^2/\mathbb{Z}_2$ have the same ring of global functions. The correct datum is the \emph{chiral sheaf} $\mathcal{O}_\mathcal{M}$, whose sections over an open set $U$ are the chiral operators whose expectation values are well-defined for all vacua in $U$. Nothing in Definition~\ref{def:sympsing} or Theorem~\ref{thm:kaledin} requires $\mathcal{M}$ to be affine. A chiral ring reappears at each vacuum: the germ $\mathcal{O}_{\mathcal{M},p}$ is all that the construction of section~\ref{sub:rg} uses, and its output is a cone, hence affine.

\subsubsection{Bow varieties}
\label{subsub:bows-scfts}

There is thus no reason to expect the Higgs or Coulomb branch of a general theory to be a cone, and theories naturally engineered in string theory provide examples where it is not. The class relevant to this paper consists of the 3D theories obtained at low energies from 4D $\mathcal{N}=4$ SYM on an interval or a circle with half-BPS impurity walls \cite{Gaiotto:2008ak,Cherkis:2011ee}. Their Higgs branches are bow varieties. These include all Coulomb branches of affine type $A$ unitary quiver theories \cite{Nakajima:2016hyt}, realized as Higgs branches of the 3D mirrors, which need not themselves be conventional quiver theories.

\begin{remark}[What survives without conicality]\label{rem:survives}
By Theorem \ref{thm:cobalanced}, a bow variety with cobalanced diagram is a Nakajima quiver variety, and only when the diagram can be brought to this form is the quiver-variety toolkit directly available. Outside this case, \eqref{eq:bowvariety} still defines a holomorphic symplectic space with symplectic singularities (Theorem~\ref{thm:branches}), Hanany--Witten transitions still act by isomorphisms (Theorem \ref{thm:HW}), and nonemptiness is still decidable (Theorem \ref{thm:susy}). In this sense bow varieties, and not quiver varieties, are the natural geometric category for the theories of section~\ref{sec:examples}.
\end{remark}

\subsection{SCFTs: conicality}
\label{sub:scfts}

\subsubsection{From the R-symmetry to a \texorpdfstring{$\C^\times$}{C*}-action}
\label{subsub:rsymm}

Consider the branch $\mathcal{M}$ on which the R-symmetry factor $\SU(2)_R$ acts non-trivially, i.e.\ $\SU(2)_\text{H}$ for $\mathcal{M}_\text{H}$ and $\SU(2)_\text{C}$ for $\mathcal{M}_\text{C}$. It acts by isometries that rotate the triplet of complex structures $(I,J,K)$. The choice of $I$ breaks it to the Cartan subgroup $\U(1)_R$, which acts holomorphically with respect to $I$ and rotates $\Omega=\omega_J+\mathrm{i}\,\omega_K$ by a phase. We normalize the generator to be twice the $\SU(2)_R$ spin. Then $\Omega$ has weight $2$, the Poisson bracket has weight $-2$, and complexification gives an algebraic action
\begin{equation}\label{eq:cstar}
	\C^\times \curvearrowright \mathcal{M}\ ,\qquad t^*\Omega = t^2\,\Omega\ ,\qquad t^*\mathcal{O}=t^{2R(\mathcal{O})}\,\mathcal{O}
\end{equation}
for a chiral operator $\mathcal{O}$ of R-spin $R(\mathcal{O})$.

This step uses only the R-symmetry, not conformal invariance, so a non-conformal theory with vanishing masses and FI parameters also has such an action. Conformal invariance adds \emph{positivity}.

\begin{definition}[Good $\C^\times$-action]\label{def:good}
A $\C^\times$-action on an affine variety $\mathcal{M}$ is \emph{good} if the induced grading satisfies $\C[\mathcal{M}]=\bigoplus_{k\geq0}\C[\mathcal{M}]_k$ and $\C[\mathcal{M}]_0=\C$. Equivalently, there is a unique fixed point, the \emph{vertex}, to which every orbit flows as $t\to0$. A \emph{conical symplectic singularity} is an affine symplectic singularity with a good $\C^\times$-action for which $\Omega$ is homogeneous.
\end{definition}

\subsubsection{Branches of SCFTs are conical symplectic singularities}
\label{subsub:cones}

\begin{proposition}\label{prop:cone}
Let $\mathcal{T}$ be a 3D $\mathcal{N}=4$ SCFT at vanishing masses and FI parameters, and let $\mathcal{M}$ be either of its two branches. Assume that $\mathcal{M}$ has symplectic singularities. Then $\mathcal{M}$ is a conical symplectic singularity, with $\C[\mathcal{M}]$ graded by $2\Delta$ and $\Omega$ of weight $2$.
\end{proposition}

\begin{proof}[Sketch of proof]
At the fixed point the R-symmetry in \eqref{eq:cstar} is the superconformal one, and the chiral operators parameterizing $\mathcal{M}$ satisfy the BPS relation $\Delta=R$. The action \eqref{eq:cstar} therefore grades $\C[\mathcal{M}]$ by $2\Delta\in\mathbb{Z}$. Unitarity gives $\Delta\geq0$, with equality only for the identity operator, so the action is good.
\end{proof}

The assumption holds for the classes in Theorem~\ref{thm:branches}, and Remark~\ref{rem:normality} describes what happens when it fails. Note that the grading is by $2\Delta$ and not by $\Delta$, since a free hypermultiplet contributes generators of dimension $\tfrac12$, and that $\C[\mathcal{M}]$ is generically \emph{not} generated in a single degree. This matters in section~\ref{subsub:tangentcone}.

\subsubsection{The canonical \texorpdfstring{$\C^\times$}{C*}-action}
\label{subsub:canonical}

A conical symplectic singularity usually admits many good $\C^\times$-actions, since one may compose a given one with a one-parameter subgroup of the flavor symmetry. If geometry is to know about the SCFT, it must single out the superconformal one. It does so by a volume-minimization principle.

Let $(X,x)$ be a symplectic singularity of complex dimension $n$. Such singularities are canonical, hence klt, and for a valuation $v$ centered at $x$ one defines the normalized volume \cite{Li:2018}
\begin{subequations}\label{eq:nvol}
\begin{align}
	\widehat{\mathrm{vol}}(v) &\coloneqq A_X(v)^n\,\mathrm{vol}(v)\ ,\\
	\mathrm{vol}(v) &\coloneqq\lim_{k\to\infty}\frac{\dim_\C \mathcal{O}_{X,x}/\mathfrak{a}_k(v)}{k^n/n!}\ ,\\
	\mathfrak{a}_k(v)&\coloneqq\{f: v(f)\geq k\}\ ,
\end{align}
\end{subequations}
with $A_X$ the log discrepancy. A minimizer $v_x$ exists, is unique up to rescaling, and has finitely generated associated graded ring \cite{XuZhuang:2021,XuZhuang:2022}. We fix the scale by $A_X(v_x)=n$, which corresponds to $\Omega$ having weight $2$.

\begin{theorem}[Kaledin's conjecture \cite{Kaledin:2006,kaledin_geometry_2008}]\label{thm:canonical}
Let $(X,x)$ be a symplectic singularity and $v_x$ the minimizer of \eqref{eq:nvol}. Then
\begin{equation}\label{eq:cone}
	C_x := \Spec \Big(\bigoplus\nolimits_{k\geq0} \mathfrak{a}_k(v_x)/\mathfrak{a}_{>k}(v_x)\Big)
\end{equation}
is a conical symplectic singularity, and:
\begin{enumerate}
\item $(X,x)$ and $(C_x,0)$ are isomorphic, formally and compatibly with the symplectic forms \cite[Thm.~6.2]{XuZhuang:2026}, and as analytic germs \cite[Cor.~1.3]{Odaka:2026};
\item $C_x$ is a hyperk\"ahler cone whose dilatations induce the grading in \eqref{eq:cone} \cite[Cor.~1.3]{Odaka:2026};
\item if $X$ is affine and has a good $\C^\times$-action with fixed point $x$ and $\Omega$ homogeneous, then $X\cong C_x$ as algebraic varieties \cite[Thm.~6.2]{XuZhuang:2026}.
\end{enumerate}
\end{theorem}

Here $k$ runs over the values of $v_x$, which a priori are real numbers. We call the action defined by \eqref{eq:cone} the \emph{canonical} $\C^\times$-action.\footnote{The construction a priori yields an action of a torus $(\C^\times)^r$, the closure of the one-parameter group generated by the Reeb field. One expects $r=1$, since the triplet of Reeb fields of a hyperk\"ahler cone generates an $\SU(2)$-action. This is \cite[Conj.~4.11]{namikawa_canonical_2026} and is proved there under additional assumptions, which cover many quiver varieties. We assume $r=1$ in what follows.} Partial results preceded this theorem. Namikawa and Odaka \cite{namikawa_canonical_2026} proved it, with a canonical torus action, for singularities occurring on smoothable projective symplectic varieties and for a class of hyperk\"ahler quotients. Earlier, Namikawa \cite{namikawa_equivalence_2013} showed that for a fixed good $\C^\times$-action the symplectic form of given nonzero weight is unique up to equivariant automorphism.

\begin{remark}[Bow varieties do not need the general theorem]\label{rem:bowsexplicit}
For affine type $A$ bow varieties, conicality of the local model is elementary. By \cite[Prop.~4.4]{Nakajima:2016hyt} the germ at any point is that of a linear symplectic reduction $\hat\mu^{-1}(0)/\!\!/\hat G$ at the origin, and scaling the linear data with weight one gives a good $\C^\times$-action with $\Omega$ of weight $2$. It is also the action induced by the flat hyperk\"ahler quotient metric, and is therefore canonical whenever the assumptions of \cite[Prop.~6.10]{namikawa_canonical_2026} hold.
\end{remark}

\begin{proposition}\label{prop:canonicalsc}
Let $\mathcal{T}$ be as in Proposition~\ref{prop:cone}, and suppose that the metric on $\mathcal{M}$ is a hyperk\"ahler cone metric in the sense of Theorem~\ref{thm:canonical}, i.e.\ sufficiently regular along the singular strata. Then the superconformal $\C^\times$-action is the canonical one.
\end{proposition}

\begin{proof}[Sketch of proof]
Conformal invariance makes the metric a cone, with dilatation field $r\partial_r$ and Reeb field $I(r\partial_r)$ generating $\U(1)_R$. A cone with a Ricci-flat K\"ahler cone metric is K-semistable for the Reeb field of the metric, with the holomorphic volume form, here $\Omega^{n/2}$, of weight $n$ \cite[Thm.~1.5]{LiXu:2018}, and the valuation of a K-semistable cone minimizes the normalized volume \cite[Thm.~1.3]{LiXu:2018}. The minimizer is unique, so the superconformal action is the canonical one. Within the torus of symmetries of the cone this is the volume minimization of \cite{Martelli:2006yb}.
\end{proof}

\begin{example}[Volume minimization for SQED]\label{ex:volmin}
Take $\mathcal{T}=\U(1)$ with $n\geq2$ flavors, so that $\mathcal{M}_\text{C}=\C^2/\mathbb{Z}_n=\{xy=z^n\}$ with $x=V_+$, $y=V_-$, $z=\Phi$. The actions with $\Omega$ of weight $2$ have weights $(n+s,n-s,2)$, where $s$ parameterizes mixing with the topological symmetry, and are good for $|s|<n$. The volume is
\begin{equation}
	\mathrm{vol}(s) = \frac{2n}{2(n+s)(n-s)} = \frac{n}{n^2-s^2}\ ,
\end{equation}
which is minimized at $s=0$. This reproduces the superconformal assignment $2\Delta=(n,n,2)$.
\end{example}

The relation of this principle to $a$- and $F$-maximization, and to K-stability, is the subject of section~\ref{sub:kstab}.

\subsubsection{What the moduli space does and does not determine}
\label{subsub:modulidoes}

Much of the literature, ourselves included, proceeds under the following working hypothesis \cite{Assel:2017jgo}.

\begin{assumption}\label{ass:chiralring}
An SCFT is determined by the pair of branches $(\mathcal{M}_\text{C},\mathcal{M}_\text{H})$ as conical symplectic singularities, together with their mixed-branch structure and the actions of the flavor and topological symmetries.
\end{assumption}

By Proposition~\ref{prop:canonicalsc} the $\C^\times$-actions need not be specified separately, since they are determined by the varieties. Two caveats are worth making explicit. First, the map from UV descriptions to IR SCFTs is far from injective: distinct Lagrangians routinely flow to the same fixed point, and mirror symmetry \cite{Intriligator:1996ex,deBoer:1996mp,deBoer:1996ck} exchanges the roles of the two branches, so no single branch can characterize $\mathcal{T}$. Second, Assumption \ref{ass:chiralring} is blind to discrete data such as the global form of the gauge group, one- (or higher-) form symmetries, and decoupled topological sectors, whenever these leave the moduli spaces unchanged.

\subsection{The geometric RG flow}
\label{sub:rg}

We now return to a general theory with branch $\mathcal{M}$, choose a vacuum $p\in\mathcal{M}$, and ask for the SCFT that describes its deep infrared. Flowing to the infrared at $p$ means zooming in on $p$. The question is which operation on $\mathcal{M}$ implements this.

\subsubsection{Why not the tangent cone}
\label{subsub:tangentcone}

The obvious candidate is the tangent cone
\begin{equation}\label{eq:tangentcone}
	T_p\mathcal{M} = \Spec\Big(\bigoplus\nolimits_{i\geq0}\mathfrak{m}_p^i/\mathfrak{m}_p^{i+1}\Big)\ .
\end{equation}
This is incorrect, and we record the obstruction because the identification appears in the literature. The mathematical counterpart, that the tangent cone of a singularity is in general not its metric tangent cone, is well known \cite{Zhuang:2023survey}. The $\mathfrak{m}$-adic filtration weights all generators equally, whereas the renormalization group scales each chiral operator by its own dimension $\Delta$. The two agree when the infrared chiral ring is generated in a single degree, which is not the generic situation.

\begin{example}\label{ex:sqed}
Consider again $\mathcal{M}_\text{C}=\{xy=z^n\}$ from Example~\ref{ex:volmin}. This is a cone, the Coulomb branch of an SCFT, so the infrared limit at the origin must return $\mathcal{M}_\text{C}$ itself. However $x,y,z$ all have $\mathfrak{m}_0$-adic order one, so for $n\geq3$ the initial form of $xy-z^n$ is $xy$ and
\begin{equation}
	T_0\mathcal{M}_\text{C} = \Spec \C[x,y,z]/(xy) \;\not\cong\; \mathcal{M}_\text{C}\ .
\end{equation}
The tangent cone is reducible, while $\mathcal{M}_\text{C}$ is irreducible and normal. With the weights $(n,n,2)$ the relation is homogeneous, and no information is lost.
\end{example}

\subsubsection{The RG map}
\label{subsub:rgmap}

The remedy is to replace the $\mathfrak{m}_p$-adic filtration by the one defined by the canonical valuation $v_p$ of section~\ref{subsub:canonical}, that is, to take the \emph{weighted} tangent cone with weights supplied by the canonical good $\C^\times$-action.

\begin{definition}[Geometric RG map]\label{def:rg}
Let $\mathcal{M}$ have symplectic singularities and let $p\in\mathcal{M}$. With $v_p$ the normalized-volume minimizer of the germ $(\mathcal{M},p)$ and $\mathfrak{a}_k=\{f\in\mathcal{O}_{\mathcal{M},p}: v_p(f)\geq k\}$, set
\begin{equation}\label{eq:rg}
	\RG_p(\mathcal{M}) := \Spec\Big(\bigoplus\nolimits_{k\geq0}\mathfrak{a}_k/\mathfrak{a}_{>k}\Big)\ ,
\end{equation}
regarded as a conical symplectic singularity with its canonical $\C^\times$-action.
\end{definition}

The flow itself, and not just its endpoint, is visible in the Rees family
\begin{equation}\label{eq:rees}
	\mathcal{X}_p=\Spec\Big(\bigoplus\nolimits_{k\in\mathbb{Z}}\mathfrak{a}_k\,\tau^{-k}\Big)\;\longrightarrow\;\mathbb{A}^1_\tau\ ,
	\qquad \mathcal{X}_p\big|_{\tau\neq0}\cong \Spec\mathcal{O}_{\mathcal{M},p}\ ,\quad \mathcal{X}_p\big|_{\tau=0}=\RG_p(\mathcal{M})\ ,
\end{equation}
where $\mathfrak{a}_k=\mathcal{O}_{\mathcal{M},p}$ for $k\leq0$. The coordinate $\tau$ plays the role of the RG scale and $\tau\to0$ is the infrared. A chiral operator that vanishes at $p$ expands there as a sum of infrared operators, of which the one of lowest dimension dominates. The central fiber retains exactly this leading term, and
\begin{equation}\label{eq:irdim}
	v_p(\mathcal{O}) = 2\Delta_{\text{IR}}(\mathcal{O})
\end{equation}
is twice its dimension. In general it differs from the UV weight of $\mathcal{O}$.

\begin{theorem}[Properties of the RG map]\label{thm:rg}
Let $\mathcal{M}$ have symplectic singularities, let $p\in\mathcal{M}$, and let $\mathcal{L}\ni p$ be its stratum.
\begin{enumerate}
\item \emph{(Locality.)} $(\mathcal{M},p)\cong(\RG_p(\mathcal{M}),0)$ as analytic germs. In particular $\RG_p(\mathcal{M})$ depends only on the germ of $\mathcal{M}$ at $p$.
\item \emph{(Constancy.)} $\RG_p(\mathcal{M})$ depends, up to isomorphism, only on the stratum $\mathcal{L}$. A given $\mathcal{M}$ therefore produces only finitely many cones.
\item \emph{(Free sector.)} $\RG_p(\mathcal{M})\cong\C^{\dim\mathcal{L}}\times\RG_p(\mathcal{S}_p)$, with $\C^{\dim\mathcal{L}}$ in weight one.
\item \emph{(Fixed points.)} $\mathcal{M}\cong\RG_p(\mathcal{M})$ if and only if $\mathcal{M}$ is affine and admits a good $\C^\times$-action with vertex $p$ and $\Omega$ homogeneous. In particular $\RG_0(\RG_p(\mathcal{M}))=\RG_p(\mathcal{M})$.
\item \emph{(Composition.)} If $q$ is sufficiently close to $p$ and corresponds to $q'\in\RG_p(\mathcal{M})$ under {\normalfont(1)}, then $\RG_q(\mathcal{M})\cong\RG_{q'}(\RG_p(\mathcal{M}))$.
\end{enumerate}
\end{theorem}

\begin{proof}
(1) is Theorem~\ref{thm:canonical}(1), and (5) follows from it. For (2), flows of local Hamiltonian vector fields act transitively on a neighborhood of $p$ in $\mathcal{L}$ and extend to isomorphisms of germs of $\mathcal{M}$. Since $\mathcal{L}$ is connected, all germs along it are isomorphic, and the number of strata is finite. For (3), the product of the flat metric on $\C^{\dim\mathcal{L}}$ with the hyperk\"ahler cone metric on $\RG_p(\mathcal{S}_p)$ is a hyperk\"ahler cone metric on a cone whose completion at the vertex is $\widehat{\mathcal{M}}_p$ by \eqref{eq:slice}. The claim follows from uniqueness of the minimizer. In (4), one direction is Theorem~\ref{thm:canonical}(3) and the other is clear from the definition.
\end{proof}

The physical content of the map is the following refinement of Assumption~\ref{ass:chiralring}.

\begin{claim}[Local SCFT]\label{prop:slice}
The low-energy theory at a vacuum $p\in\mathcal{L}\subset\mathcal{M}$ is a product of $\tfrac12\dim_\C\mathcal{L}$ free (twisted) hypermultiplets with an SCFT $\mathcal{T}_p$, without further free factors on this branch, whose corresponding branch is $\RG_p(\mathcal{S}_p)$. The superconformal R-symmetry is the canonical $\C^\times$-action. In particular $\mathcal{T}_p$ is trivial on this branch when $p$ is a smooth point, and if the theory is an SCFT and $p$ is its cone point, then $\mathcal{T}_p$ is the theory itself.
\end{claim}

\begin{remark}[The other branch]
Applied to $\mathcal{M}_\text{C}$, the map $\RG_p$ yields the Coulomb branch of $\mathcal{T}_p$ only. The Higgs branch of $\mathcal{T}_p$ is seen from the mixed branch emanating from $p$: it is the fiber direction over the stratum $\mathcal{L}$, zoomed in at $p$ in the same way. Both are needed to identify $\mathcal{T}_p$ under Assumption~\ref{ass:chiralring}. In particular, $\mathcal{T}_p$ may have a trivial Coulomb branch and still have a nontrivial Higgs branch.
\end{remark}

\subsubsection{The metric picture}
\label{subsub:metric}

The algebraic construction has a direct metric counterpart. Let $g$ be the physical metric on $\mathcal{M}$. The infrared limit at $p$ is the limit of $(\mathcal{M},\lambda^2 g,p)$ as $\lambda\to\infty$, i.e.\ the metric tangent cone. For singular K\"ahler--Einstein metrics to which Donaldson--Sun theory applies, this limit is the cone \eqref{eq:rg}, and it depends only on the germ of the complex variety, not on $g$. See \cite{namikawa_canonical_2026} and references therein.

The Coulomb branch of $\U(1)$ with $n$ flavors illustrates this. At finite gauge coupling its metric is multi-Taub--NUT with $n$ coincident centers, which is not a cone: the asymptotic circle has finite size set by the coupling. Rescaling about the origin sends this size to infinity and produces the flat cone $\C^2/\mathbb{Z}_n$. As a complex symplectic variety the space is $\{xy=z^n\}$ throughout. The flow is entirely in the metric, and the algebraic data at $p$ already knows its endpoint.

This also explains why the physics literature can often treat the local and the global geometry as the same. For an SCFT they \emph{are} the same, by Theorem~\ref{thm:rg}(4). For a general theory the global $\mathcal{M}$ contains strictly more information, namely how the local cones at different vacua are glued together.

What the global geometry adds can be put as follows. The cone $\RG_p(\mathcal{M})$ is all that local operators at the vacuum $p$ can see. The space as a whole is probed by observables that are not tied to one vacuum: the low-energy sigma model with target $\mathcal{M}$ and its Rozansky--Witten twist \cite{Rozansky:1996bq}, line operators, and BPS configurations that interpolate between vacua.

\subsubsection{Neighborhoods and stratification}
\label{subsub:infinit}

How much of $\mathcal{M}$ does $\RG_p(\mathcal{M})$ remember? A small neighborhood of $p$ meets exactly those strata $\mathcal{L}'$ with $\mathcal{L}\subseteq\overline{\mathcal{L}'}$. The Hasse diagram of $\RG_p(\mathcal{M})$ is therefore built from the part of the Hasse diagram of $\mathcal{M}$ lying above $\mathcal{L}$, where a stratum of $\mathcal{M}$ can appear more than once if it has several local branches at $p$. By Theorem~\ref{thm:rg}(5), moving up the diagram corresponds to further RG flows, triggered by expectation values in $\mathcal{T}_p$.

For $\RG_p$ to recover all of $\mathcal{M}$ it is necessary that $p$ be a zero-dimensional stratum contained in the closure of every other stratum. This condition is not sufficient.

\begin{example}[SQED with masses]\label{ex:massive}
Give one of the three flavors of $\U(1)$ SQED a complex mass, so that $\mathcal{M}_\text{C}=\{xy=z^2(z-m)\}$ with $m\neq0$. There are two strata, the origin and its complement, so the origin is the unique zero-dimensional stratum and lies in the closure of every stratum. Near it $xy\approx-m z^2$, the canonical valuation is $v_0(x,y,z)=(2,2,2)$, and
\begin{equation}
	\RG_0(\mathcal{M}_\text{C})=\{xy=-m z^2\}\cong\C^2/\mathbb{Z}_2\ ,
\end{equation}
the Coulomb branch of $T[\SU(2)]$, as expected after integrating out the massive flavor. The global space is not a cone: it is a partial smoothing of $\C^2/\mathbb{Z}_3$ and has a non-contractible two-sphere. The monopole operators $V_\pm$ illustrate \eqref{eq:irdim}, since they have $\Delta_{\text{UV}}=\tfrac32$ but $\Delta_{\text{IR}}=1$. At every other vacuum $\RG_p(\mathcal{M}_\text{C})=\C^2$, a free twisted hypermultiplet.
\end{example}

The precise criterion is Theorem~\ref{thm:rg}(4): the global geometry is that of a single SCFT exactly when it admits a good $\C^\times$-action.

For unitary quivers of type $A$ the map $\RG_p$ can be computed at every vacuum. This is done in section~\ref{subsub:unitary}, and it is the form in which the dictionary is used in the main text.

\subsection{Relation to K-stability and to extremization principles}
\label{sub:kstab}

Neither the cone $C_x$ nor the map $\RG_p$ is new as a mathematical object. We collect here what they are called elsewhere, because the same objects govern branes at Calabi--Yau singularities, and because the comparison shows what is special about eight supercharges.

\subsubsection{Stable degenerations and K-stability}
\label{subsub:kstab}

For any klt singularity, the spectrum of the graded ring of the minimizer of \eqref{eq:nvol} is called its \emph{stable degeneration} \cite{Li:2018,LiXu:2018,XuZhuang:2022}; see \cite{Zhuang:2023survey} for a survey. It is the first of the two steps by which Donaldson and Sun describe a metric tangent cone \cite{Donaldson:2017}, the second being a further degeneration to a K-polystable cone \cite{LiWangXu:2021}. Thus $\RG_p(\mathcal{M})$ is the stable degeneration of $\mathcal{M}$ at $p$. A cone with a Reeb vector is called K-semistable when the generalized Futaki invariants of all its degenerations are non-negative \cite{Collins:2012dh,Collins:2015qsb}. This holds if and only if the valuation of the cone itself minimizes the normalized volume at the vertex \cite[Thms.~1.1, 1.3]{LiXu:2018}, and the Futaki invariants are the derivatives of the normalized volume in the directions of the degenerations. In the language of section~\ref{sub:rg}, the K-semistable cones are exactly the cones that $\RG$ returns unchanged at their vertex, and a test of K-stability is the infinitesimal form of the minimization that defines $\RG_p$.

This is the K-stability that appears for D3-branes at a Calabi--Yau cone. There the superconformal R-symmetry is fixed by $a$-maximization \cite{Intriligator:2003jj}, whose geometric counterpart is the minimization of the volume over the Reeb vectors of the cone \cite{Martelli:2005tp,Martelli:2006yb,Butti:2005vn,Eager:2010yu}. Volume minimization explores only the symmetries that the cone already has; it is equivalent to K-semistability with respect to trivial degenerations \cite{Collins:2012dh}. K-stability extends the test to degenerations on which new symmetries appear. For an isolated singularity it is equivalent to the existence of a Ricci-flat cone metric \cite{Collins:2015qsb}, and it contains the obstruction of \cite{Gauntlett:2006vf} that is dual to the unitarity bound. Its physical reading is the stability of chiral rings proposed in \cite{Collins:2016icw}: a cone that fails the test flows to a degeneration with an emergent symmetry and a central charge that is not smaller. In \cite{Fazzi:2019gvt} this is called generalized volume minimization; see also \cite{Xie:2019qmw,Bao:2020ugf,Collins:2022nux}. The map $\RG_p$ gives the endpoint of such a flow directly, as the minimizer of the same functional. An example is the threefold $x^2+y^2+z^2+w^k=0$. For $k>4$ the function $w$ violates the bound of \cite{Gauntlett:2006vf}, and the cone is destabilized by the degeneration to $x^2+y^2+z^2=0$ \cite{Collins:2016icw}. On the latter the normalized volume is minimized with $w$ a free field. A term of the defining relation has been dropped, and the variety has changed.

With eight supercharges this cannot happen. A degeneration of a symplectic singularity along which the symplectic form survives is trivial on germs \cite{namikawa_canonical_2026,XuZhuang:2026}. Consequently every conical symplectic singularity is K-semistable \cite[Thm.~1.2]{XuZhuang:2026}, and in fact K-polystable, with a hyperk\"ahler cone metric \cite{Odaka:2026}. Its minimizer is a Reeb vector in a maximal torus of the group of automorphisms that rescale $\Omega$ \cite[Sec.~6]{XuZhuang:2026}, so that the test of K-stability reduces to volume minimization within that torus, as in Example~\ref{ex:volmin}. The outcome is known in several classes: it is the standard scaling for the closures of nilpotent orbits and for hypertoric varieties \cite[Thms.~1.4, 1.5]{XuZhuang:2026}, and for hyperk\"ahler quotients under the assumptions of \cite[Prop.~6.10]{namikawa_canonical_2026}. A term of a relation of the chiral ring can then be dropped only by moving to a vacuum that is not the vertex of a cone, as in Example~\ref{ex:massive}, and there it is removed by a change of variables: $xy=z^2(z-m)$ becomes $x'y=z^2$ with $x=x'(z-m)$. The map $\RG_p$ is thus the same object with four and with eight supercharges, but an R-symmetry emerges in two different ways: in the first case because the chiral ring degenerates, in the second because one has moved to a vacuum, near which the moduli space is unchanged. A scaling of a branch can therefore fail to be the superconformal one in two ways only. It can differ from the canonical action by a symmetry, which changes the grading and not the variety. Or it is not good, some operator having $\Delta\leq0$, and this is the case of a 3D bad theory, whose branch is not a cone \cite{Assel:2017jgo}. The condition $\Delta\geq\tfrac12$ of \cite{Gaiotto:2008ak} is the bound of \cite{Gauntlett:2006vf} for a hyperk\"ahler cone, and it is saturated by a free hypermultiplet.

\subsubsection{Chiral ring stability}
\label{subsub:crs}

A criterion of a different kind is the chiral ring stability of \cite{Benvenuti:2017lle}: a term of the superpotential must be discarded if it is not a chiral ring operator of the theory defined without it. No central charge enters, and the criterion is applied before any extremization, in three dimensions as in four \cite{Benvenuti:2017lle,Benvenuti:2017kud}. Its authors refer to \cite{Collins:2016icw} for a geometric interpretation and leave the equivalence of the two open, see also \cite{Bao:2020ugf}. For a term that is a polynomial in the elementary fields the mechanism is simple. Such a term vanishes in the chiral ring of the theory without it when it is a combination of the F-terms of that theory, and in the examples of \cite{Benvenuti:2017lle,Benvenuti:2017kud} these are the F-terms of gauge singlets that enter the superpotential linearly. The main example is $\SU(N)$ with an adjoint $\phi$, one flavor $q,\tilde q$, and singlets $\beta_j$ coupled to the Casimirs $\tr\phi^j$. The term discarded there is $\tr(\tilde q\,\phi^{2N}q)$. By the Cayley--Hamilton theorem it is a sum of Casimirs multiplied by gauge-invariant operators, so that a shift of the $\beta_j$ by those operators removes it. The chiral ring does not change, and what becomes manifest is a symmetry that the superpotential was hiding. This is the phenomenon met above with eight supercharges, a term removed by a change of variables, and not the one of K-stability proper, in which the ring degenerates. The normalized volume does not see it, because it depends on the ring and not on its presentation. The criterion supplies the full group of symmetries over which to extremize. The same criterion is used in \cite{Benvenuti:2017lle,Benvenuti:2017kud} to exclude a monopole superpotential after reduction on a circle, on the strength of a relation that is not classical, and we have nothing to add about that use.

\subsubsection{The sphere partition function}
\label{subsub:spherepf}

With four supercharges in three dimensions the superconformal R-symmetry is selected by $F$-maximization, in the absence of accidental symmetries \cite{Jafferis:2010un,Jafferis:2011zi,Closset:2012vg}. For M2-branes at a Calabi--Yau cone this is again volume minimization, in the theories whose matrix model has been solved at large $N$ \cite{Herzog:2010hf,Martelli:2011qj,Jafferis:2011zi,Gulotta:2011si,Gulotta:2011aa,Amariti:2019pky}, see also \cite{He:2017gam}. There the agreement holds before extremizing: for every trial R-symmetry
\begin{equation}\label{eq:FvsVol}
	F_{S^3}=\frac{\sqrt2\,\pi}{3}\,N^{3/2}\,\mathrm{vol}^{-1/2}\ ,
\end{equation}
with $\mathrm{vol}$ the volume \eqref{eq:nvol} of the cone for the scaling defined by the trial R-symmetry. This was conjectured in general in \cite{Martelli:2011qj} and verified in the examples of \cite{Martelli:2011qj,Jafferis:2011zi}. For D2-branes in massive type IIA $F$-maximization reduces instead to $a$-maximization \cite{Fluder:2015eoa,Couzens:2024vbn}. The present setting is related but different. The cone is the moduli space itself, its volume is not the sphere free energy, and with $\mathcal{N}=4$ supersymmetry the superconformal R-symmetry is nonabelian, so that in a good theory nothing needs to be extremized. The nontrivial case is that of \emph{emergent} R-symmetries, in which the $\SU(2)_R$ of the UV theory is not the superconformal one, and there the canonical action identifies the correct $\U(1)_R$ from the variety alone.

Two precise statements can nevertheless be made for a gauge theory with hypermultiplets on the round sphere. Let the R-symmetry mix with the topological symmetry, which amounts to giving the FI parameters an imaginary part. The matrix integral for $Z_{S^3}$ then converges absolutely if and only if every monopole operator has positive dimension with respect to the mixed R-symmetry, that is, if and only if the corresponding $\C^\times$-action on the Coulomb branch is good. Without mixing this is the statement of \cite{Kapustin:2010mh} that the integral converges exactly when the theory is not bad, and the argument given there extends word for word. The free energy and the volume are thus defined on the same set of trial R-symmetries. Both diverge at its boundary, and $F_{S^3}$ is concave on it, since $Z_{S^3}$ is the Laplace transform of a positive measure, just as the volume is convex \cite{Martelli:2006yb}. In Example~\ref{ex:volmin}, with $\Delta_\pm=\tfrac12(n\pm s)$ the dimensions of the two monopole operators,
\begin{equation}\label{eq:ZvsVol}
	Z_{S^3}(s)=\frac{\Gamma(\Delta_+)\,\Gamma(\Delta_-)}{2\pi\,\Gamma(n)}\ ,\qquad \mathrm{vol}(s)=\frac{n}{4\,\Delta_+\Delta_-}\ .
\end{equation}
The two functions blow up at the same points, where a monopole operator reaches $\Delta=0$, and they have the same minimum, but they are not proportional. The same volume governs large rank. The $\U(N)$ theory with one adjoint and $n$ fundamental hypermultiplets describes $N$ M2-branes at $\C^2\times\C^2/\Z_n$, whose second factor is the Coulomb branch of Example~\ref{ex:volmin}, and its large-$N$ free energy with the same mixing \cite{Jafferis:2011zi} is \eqref{eq:FvsVol} with $\mathrm{vol}=\mathrm{vol}(s)$.

For a bad theory the set of good trial R-symmetries is empty, because the dimension of a monopole operator and that of its conjugate add up to twice their common dimension without mixing. This is the counterpart, in the matrix integral, of the Coulomb branch not being a cone, and the partition function exists only as a distribution. The deltas of a frame fix the imaginary parts of some of the FI parameters, at the values for which the operators that condense have vanishing R-charge, and this selects the subtorus of $\mathbb{T}$ that the vacuum preserves. The R-symmetry of the theory at the vacuum is the canonical action on the slice. The unbroken ultraviolet symmetries act on the slice through a combination of it with the topological symmetry of that theory, and this is the shift of the FI parameters in the frames of section~\ref{sub:frames-orbits}.

Whether \eqref{eq:FvsVol} has a counterpart at finite $N$ is, to our knowledge, an open question, and \eqref{eq:ZvsVol} shows that at $N=1$ it does not hold as it stands. With $\mathcal{N}=4$ supersymmetry the two extrema coincide for reasons of symmetry, so that a real test requires four supercharges.

\section{The mathematics of bow varieties}
\label{sec:math}

Bow varieties were introduced by Cherkis \cite{Cherkis:2008ip,Cherkis:2009jm,Cherkis:2010bn} in order to construct moduli spaces of instantons on ALF spaces, for which Nakajima's quiver varieties \cite{Nakajima:1994,Nakajima:1998} are insufficient. They subsume quiver varieties as a special case, and, as we use repeatedly, they also realize Coulomb branches of quiver gauge theories of (affine) type $A$ in the sense of Braverman--Finkelberg--Nakajima \cite{Braverman:2016pwk}. This appendix contains the precise definitions behind section~\ref{sec:bows}, and the technical statements that are quoted in the main text.

\subsection{Bows and bow diagrams}

\begin{definition}[\cite{Cherkis:2010bn}]
A \emph{bow} is a pair $\mathcal{B}=(\mathcal{I},E)$ consisting of a collection $\mathcal{I}$ of oriented closed intervals, called \emph{wavy lines} (the intervals of section~\ref{sub:wallsdiagrams}), together with a collection $E$ of arrows, each beginning at the end of some wavy line $t(e)$ and ending at the beginning of some, not necessarily distinct, wavy line $h(e)$.
\end{definition}

Contracting every wavy line to a point produces a quiver, the \emph{underlying quiver} of $\mathcal{B}$; equivalently, a bow degenerates to a quiver as all interval lengths tend to zero. This lets one speak of a \emph{Dynkin bow} of a given type, and we are concerned almost exclusively with (affine) type $A$, in which the underlying quiver is a linear chain or a cycle.

\begin{definition}[\cite{Cherkis:2010bn,Nakajima:2016hyt}]\label{def:bowdiagram}
A \emph{bow diagram} over $\mathcal{B}$ is a triple $(\mathcal{B},\Lambda,\mathbf{v})$ where $\Lambda$ is a finite set of distinct marked points on the wavy lines, called \emph{$\mathrm{x}$-points}, and $\mathbf{v}=(v_\zeta)\in\mathbb{N}^{\mathcal{I}^s}$ is a \emph{dimension vector} assigning a nonnegative integer to each \emph{segment} $\zeta$, i.e.\ to each connected component of a wavy line cut at the $\mathrm{x}$-points. We write $V_\zeta=\mathbb{C}^{v_\zeta}$, and denote by $\zeta^-_x,\zeta^+_x$ the segments adjacent to an $\mathrm{x}$-point $x$.
\end{definition}

\begin{remark}[Brane dictionary]\label{rem:branedict}
For type $A$ bows the translation to the Type IIB configurations of \cite{Hanany:1996ie} is: a wavy line is the worldvolume interval of a stack of D3-branes; an $\mathrm{x}$-point is a D5-brane; an arrow is an NS5-brane; and $v_\zeta$ is the number of D3-branes in the corresponding portion of the interval. The dimension is allowed to jump across an $\mathrm{x}$-point, which is the statement that D3-branes may end on a D5-brane. 3D mirror symmetry acts by exchanging $\mathrm{x}$-points with arrows \cite{Nakajima:2016hyt,Rimanyi:2020tvh}, in accordance with the S-duality of the underlying brane system.
\end{remark}

\subsection{The building blocks: arrows and \texorpdfstring{$\mathrm{x}$}{x}-points}
\label{sub:triangles}

In Cherkis' original definition \cite[Sec.~2]{Cherkis:2010bn} a bow variety is a moduli space of solutions of Nahm's equations on the wavy lines, with prescribed behavior at the $\mathrm{x}$-points and at the arrows. We use instead an equivalent finite-dimensional definition, due to Takayama \cite{Takayama:2016} and Nakajima--Takayama \cite{Nakajima:2016hyt} in affine type $A$ and extended to arbitrary bows by Gaibisso \cite{Gaibisso:2024}. It assigns a holomorphic symplectic space to each arrow and to each $\mathrm{x}$-point, and then glues these spaces along the segments. In this appendix we take these building blocks as definitions. Their origin is explained in appendix~\ref{sub:4DEFT}: each of them is the space of solutions of Nahm's equations near one five-brane, up to gauge transformations, and it is derived in section~\ref{app:gauge_fixing}.

For an $\mathrm{x}$-point there are two equivalent presentations, by \emph{normal forms} and by \emph{triangles}. The first is the one that comes directly from Nahm's equations, and we use it as the definition. The second is the standard one in the literature.

\subsubsection{Arrows: two-way parts}

To an arrow $e\in E$, that is to an NS5-brane, one assigns the \emph{two-way part}
\begin{equation}
	\mathbf{M}_e\coloneqq\Hom(V_{t(e)},V_{h(e)})\oplus\Hom(V_{h(e)},V_{t(e)})\ni (C_e,D_e)\ ,
\end{equation}
that is,
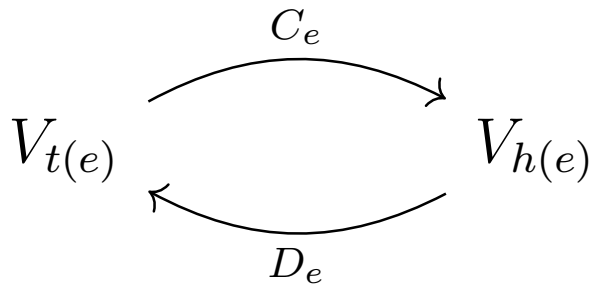
\begin{equation}\label{eq:twoway}
	\begin{tikzcd}[column sep=huge]
	V_{t(e)} \arrow[r, bend left=28, "C_e"] & V_{h(e)} \arrow[l, bend left=28, "D_e"]
	\end{tikzcd}
\end{equation}
the cotangent bundle $T^*\Hom(V_{t(e)},V_{h(e)})$ of the space of representations of an $A_2$ quiver, with its canonical symplectic form
\begin{equation}\label{eq:symplectic}
	\omega_e=\tr\left(dC_e\wedge dD_e\right)
\end{equation}
and moment map
\begin{equation}
	\mu_e:(C_e,D_e)\longmapsto(-D_eC_e,\,C_eD_e)\ .
\end{equation}
This is a bifundamental hypermultiplet of $\GL(v_{t(e)})\times\GL(v_{h(e)})$: in the brane language of Remark \ref{rem:branedict}, it comes from the fundamental strings that connect the two D3 stacks on either side of the NS5-brane represented by $e$.

\subsubsection[x-points: normal forms]{\texorpdfstring{$\boldsymbol{\mathrm{x}}$}{x}-points: normal forms}
\label{sub:hurtubise}

\begin{definition}[Normal forms \cite{Hurtubise:1989}]\label{def:hurtubise}
For $m<n$ let $\Hur(m,n)\subset \GL(n)\times\mathfrak{gl}(n)$ be the set of pairs $(u,\eta)$ with
\begin{equation}
\begin{gathered}
	u\in\GL(n)\ , \qquad \eta=\begin{pmatrix} h & 0 & g\\ f& 0 & e_0\\ 0&\id&e\end{pmatrix}\ ,\\
	(e_0,e,f,g,h)\in\mathbb{C}\times\mathbb{C}^{n-m-1}\times(\mathbb{C}^m)^\vee\times\mathbb{C}^m\times\End(\mathbb{C}^m)\ ,
	\end{gathered}
\end{equation}
in the block decomposition $n=m+(n-m-1)+1$. For $m=n$ set $\Hur(n,n)\coloneqq\GL(n)\times\mathfrak{gl}(n)\ni(u,h)$, with no condition on $h$, and $\eta\coloneqq h$. The symplectic form is
\begin{equation}\label{eq:hursymplectic}
	\omega_\text{s}=\tr\!\left(d\eta\wedge du\,u^{-1}+\eta\, du\,u^{-1}\wedge du\,u^{-1}\right)\ .
\end{equation}
\end{definition}

Let $x$ be an $\mathrm{x}$-point, that is a D5-brane, with adjacent dimensions $v^-=v^-_x$ on the left and $v^+=v^+_x$ on the right. We assign to it the space
\begin{equation}\label{eq:xpoint}
	\mathbf{M}_x\coloneqq
	\begin{cases}
	\Hur\big(\min(v^-,v^+),\max(v^-,v^+)\big)\ni(u,\eta) & \text{if } v^-\neq v^+\ ,\\[3pt]
	\Hur(v,v)\times T^*\C^{v}\ni(u,h,I,J) & \text{if } v^-=v^+=v\ ,
	\end{cases}
\end{equation}
where $(I,J)\in\C^v\times(\C^v)^\vee$ carries the symplectic form $\tr(dI\wedge dJ)$. The groups of the two adjacent segments act on it. For $v^-\neq v^+$ let $g_n$ and $g_m$ be the elements of the group of the larger and of the smaller rank, and for $v^-=v^+$ let $g_1\in\GL(v^-)$ and $g_2\in\GL(v^+)$. The action is
\begin{equation}\label{normal_action}
    \begin{aligned}
    (u, \eta) &\mapsto \big( \diag(g_m,\id)\, u\, g_n^{-1}\,,\ \diag(g_m,\id)\,\eta\,\diag(g_m,\id)^{-1} \big) && \text{if } v^- \neq v^+, \\
    (u, h, I, J) &\mapsto \big( g_2 u g_1^{-1}\,,\ g_2 h g_2^{-1}\,,\ g_2 I\,,\ J g_2^{-1} \big) && \text{if } v^- = v^+,
    \end{aligned}
\end{equation}
and its moment map, with values in $\mathfrak{gl}(v^-)\oplus\mathfrak{gl}(v^+)$, is
\begin{equation}\label{normal_moments}
    \mu_x =
    \begin{cases}
    \left( u^{-1}\eta u\,,\ -h\right) & \text{if } v^- > v^+, \\
    \left( u^{-1}hu\,,\ -h + IJ \right) & \text{if } v^- = v^+, \\
    \left( -h\,,\ u^{-1}\eta u \right) & \text{if } v^- < v^+.
    \end{cases}
\end{equation}

These spaces have a simple meaning in terms of the D3-branes. When their number is the same on the two sides, $(I,J)$ is the hypermultiplet that lives on the D5-brane. When it is not, some D3-branes end on the D5-brane, and the solutions of Nahm's equations have a pole there if there is more than one. This is the boundary condition \eqref{eq:nahmpole} of section~\ref{sub:vacuumeqs}, which is treated in detail in section~\ref{subsub:nahm}. The matrix $\eta$ is what remains of the scalar fields after the gauge has been fixed about the pole, and $u$ is the part of the gauge transformation that cannot be removed; the entries of $\eta$ are interpreted in section~\ref{subsub:branes}. The lengths of the segments do not appear in the normal forms, because they affect the hyperk\"ahler metric but not the complex symplectic structure \cite{Bielawski:1997,Bielawski:1998}.\footnote{This is the precise sense in which ``a bow degenerates to a quiver as the interval lengths go to zero'': the degeneration is invisible to the holomorphic symplectic geometry, and only the combinatorics of $\Lambda$ survives.}

\begin{remark}[The equal-rank block]\label{rem:TstarGL}
The case $m=n$ deserves emphasis, since it is the local model at a cobalanced $\mathrm{x}$-point and will be the geometry underlying our first example in section~\ref{sec:examples}. There $\Hur(n,n)=\GL(n)\times\mathfrak{gl}(n)$ is $T^*\GL(n,\C)$, with its canonical symplectic structure obtained by right-trivialization and the trace pairing, so that $\mathbf{M}_x=T^*\GL(n,\C)\times T^*\mathbb{C}^n$. We note already that $T^*\GL(n,\C)$ is smooth and homogeneous, carries no distinguished point, and is the value assigned to the cylinder by the 2D TQFT of Moore--Tachikawa \cite{Moore:2011ee}.
\end{remark}

\subsubsection[x-points: triangles]{\texorpdfstring{$\boldsymbol{\mathrm{x}}$}{x}-points: triangles}
\label{subsub:trianglepart}

In the literature the space $\mathbf{M}_x$ is usually presented as a space of \emph{triangles}, which treats the three cases of \eqref{eq:xpoint} uniformly. A triangle is a tuple $(A,B^-,B^+,a,b)$ arranged as
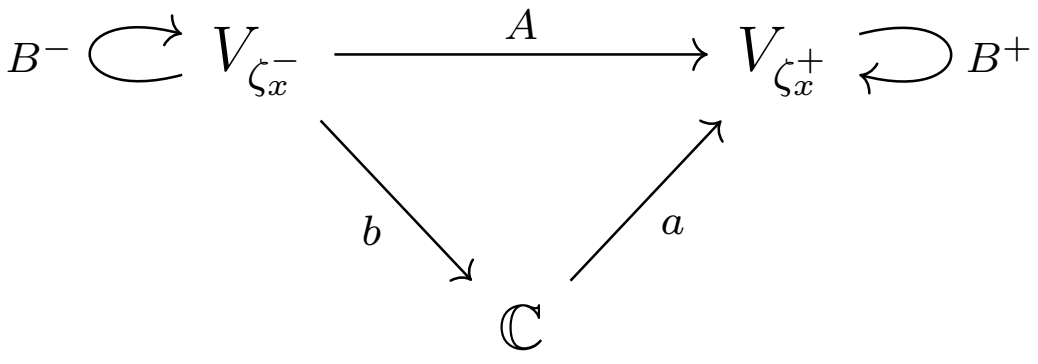
\begin{equation}\label{eq:triangle}
	\begin{tikzcd}[column sep=2.2em, row sep=2.6em]
	V_{\zeta^-_x} \arrow[rr,"A"] \arrow[loop left,"B^-"] \arrow[dr,swap,"b"] & & V_{\zeta^+_x} \arrow[loop right,"B^+"] \\
	& \mathbb{C} \arrow[ur,swap,"a"] &
	\end{tikzcd}
\end{equation}
subject to the \emph{triangle equation}
\begin{equation}\label{eq:Fterm}
	B^+A-AB^-+ab=0
\end{equation}
and to the two \emph{stability conditions}
\begin{align}
	\text{(S1)}&\quad \text{there is no } 0\neq S\subset V_{\zeta^-_x} \text{ with } B^-(S)\subset S,\ A(S)=0=b(S)\ ;\label{eq:S1}\\
	\text{(S2)}&\quad \text{there is no } T\subsetneq V_{\zeta^+_x} \text{ with } B^+(T)\subset T,\ \operatorname{Im}A+\operatorname{Im}a\subset T\ .\label{eq:S2}
\end{align}
The conditions \eqref{eq:S1}--\eqref{eq:S2} are of the type of King's semistability \cite[Prop.~2.2]{Nakajima:2016hyt}, and they imply that the map $A$ has full rank \cite[Lemma 2.18]{Takayama:2016}.

The space of triangles is isomorphic to $\mathbf{M}_x$, equivariantly under $\GL(v^-)\times\GL(v^+)$ \cite[Prop.~3.2]{Nakajima:2016hyt}. The isomorphism is
\begin{equation}\label{eq:normaltotriangle}
    (A, B^-, B^+, a, b) =
    \begin{cases}
    \left( [\id_{v^+}, 0, 0]\,u\,,\ u^{-1}\eta u\,,\ h\,,\ g\,,\ [0, 0, 1]\,u \right) & \text{if } v^- > v^+, \\[4pt]
    \left( u\,,\ u^{-1}hu\,,\ h - IJ\,,\ I\,,\ Ju \right) & \text{if } v^- = v^+, \\[4pt]
    \left( -u^{-1}
    \begin{bmatrix}
    \id_{v^-} \\
    0 \\
    0
    \end{bmatrix},\ -h\,,\ -u^{-1}\eta u\,,\ u^{-1}
    \begin{bmatrix}
    0 \\
    1 \\
    0
    \end{bmatrix},\ -f \right) & \text{if } v^- < v^+.
    \end{cases}
\end{equation}
In terms of triangles the moment map \eqref{normal_moments} is $\mu_x=(B^-,-B^+)$, while the triangle equation \eqref{eq:Fterm} is solved identically by the normal forms. We prefer the latter because of their physical interpretation and because they contain no redundant variables, and we use triangles when a uniform treatment of the three cases is convenient, as in the following remark.

\begin{remark}[Chains of $\mathrm{x}$-points, hand/chainsaws, and framings]\label{rem:handsaw}
The apex of \eqref{eq:triangle} is one-dimensional: one $\mathrm{x}$-point is one D5-brane. A stack of $w$ D5-branes is therefore \emph{not} a triangle with apex $\mathbb{C}^w$, but a run of $w$ consecutive $\mathrm{x}$-points on the same wavy line, whose positions are invisible to the holomorphic symplectic structure (section~\ref{sub:hurtubise}). Labeling the intervening segments $\zeta_0,\dots,\zeta_w$ and writing $A_i:V_{\zeta_{i-1}}\to V_{\zeta_i}$, $B_i\in\End(V_{\zeta_i})$, $a_i:\mathbb{C}\to V_{\zeta_i}$, $b_i:V_{\zeta_{i-1}}\to\mathbb{C}$, the concatenation reads
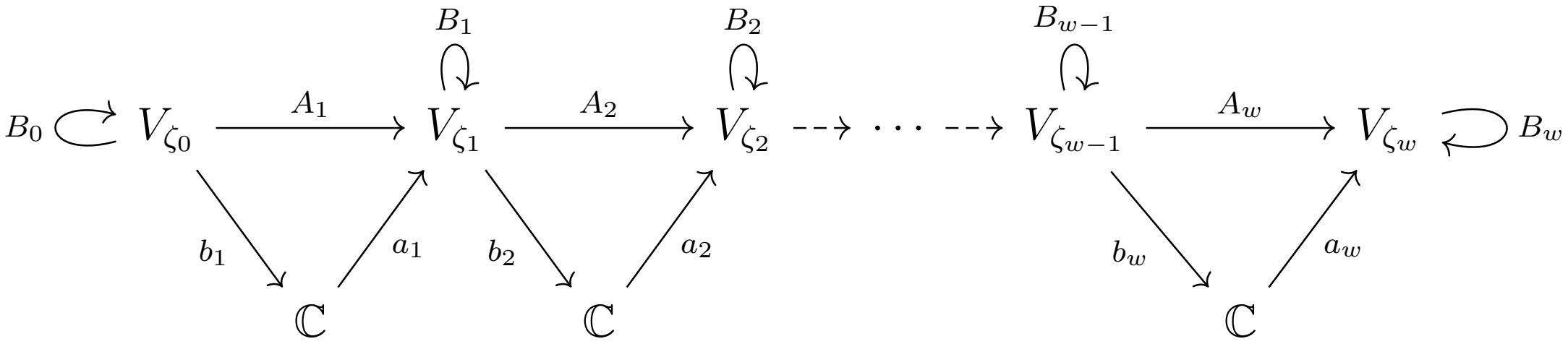
\begin{equation}\label{eq:chainsaw}
	\begin{tikzcd}[column sep=1.3em, row sep=2.6em]
	V_{\zeta_0} \arrow[rr,"A_1"] \arrow[loop left,"B_0"] \arrow[dr,swap,"b_1"] & &
	V_{\zeta_1} \arrow[rr,"A_2"] \arrow[loop above,"B_1"] \arrow[dr,swap,"b_2"] & &
	V_{\zeta_2} \arrow[r,dashed] \arrow[loop above,"B_2"] & \cdots \arrow[r,dashed] &
	V_{\zeta_{w-1}} \arrow[rr,"A_w"] \arrow[loop above,"B_{w-1}"] \arrow[dr,swap,"b_w"] & &
	V_{\zeta_w} \arrow[loop right,"B_w"] \\
	& \mathbb{C} \arrow[ur,swap,"a_1"] & & \mathbb{C} \arrow[ur,swap,"a_2"] & & & & \mathbb{C} \arrow[ur,swap,"a_w"] &
	\end{tikzcd}
\end{equation}
with one copy of \eqref{eq:Fterm} at each tooth, $B_iA_i-A_iB_{i-1}+a_ib_i=0$. This is a \emph{handsaw} quiver in the linear case, respectively a \emph{chainsaw} quiver when the wavy lines close up into a cycle \cite{Nakajima:2011handsaw,Finkelberg:2010zas,Kanno:2011fw}, and it is the local model for a stack of D5-branes.

The relation to the familiar framing node is now the local form of Theorem \ref{thm:cobalanced}. Suppose the run is cobalanced, $v_{\zeta_0}=\dots=v_{\zeta_w}\eqqcolon v$. Then every $A_i$ is an isomorphism (Lemma of \cite[2.18]{Takayama:2016}), so it can be gauged away; the $B_i$ are determined by the remaining data; and the $a_i,b_i$ assemble into
\begin{equation}
	I=\bigoplus_{i=1}^{w}a_i:\ \mathbb{C}^{w}\longrightarrow \mathbb{C}^{v}\ ,\qquad
	J=\bigoplus_{i=1}^{w}b_i:\ \mathbb{C}^{v}\longrightarrow\mathbb{C}^{w}\ ,
\end{equation}
i.e.\ exactly a Nakajima framing $\boxed{w}$ attached to the node $\circled{v}$ by a hypermultiplet, $\boxed{w}-\circled{v}$, with $\mu=IJ$ the framed part of the moment map. Conversely, once the dimension vector is allowed to jump across the $\mathrm{x}$-points, the framing node ``opens up'' into the $w$ teeth of \eqref{eq:chainsaw} and no such collapse is available. 

In short: \emph{cobalanced runs give framings and quiver varieties; non-cobalanced runs give chainsaws and genuine bow varieties.} Importantly, the theories of section~\ref{sec:examples} live in the second case.
\end{remark}

\begin{remark}
The one-dimensional space at the apex of \eqref{eq:triangle} is attached to the D5-brane. At a cobalanced $\mathrm{x}$-point the maps $a$ and $b$ are the D3--D5 string modes. When the rank jumps there is no localized matter, and they are remnants of the bulk fields at the pole (section~\ref{sub:vacuumeqs}).
\end{remark}

\subsection{Bow varieties as GIT quotients}

\begin{definition}\label{def:bowvariety}
Given a bow diagram $(\mathcal{B},\Lambda,\mathbf{v})$, let $\mathbf{M}_e$ and $\mathbf{M}_x$ be the spaces of section~\ref{sub:triangles}, and set
\begin{equation}
	\widetilde{\mathbf{M}}\coloneqq \prod_{x\in\Lambda}\mathbf{M}_x\times\bigoplus_{e\in E}\mathbf{M}_e\ ,\qquad
	G\coloneqq\prod_{\zeta\in\mathcal{I}^s}\GL(v_\zeta)\ ,
\end{equation}
with $G$ acting by change of basis, i.e.\ as in \eqref{normal_action} on the normal forms. This action is Hamiltonian with moment map $\mu=\sum_x\mu_x+\sum_e\mu_e$. For a deformation parameter $\lambda\in\mathbb{C}^{\mathcal{I}}$ and a stability parameter $\theta\in\mathbb{Z}^{\mathcal{I}}$, both attached to wavy lines, the \emph{bow variety} is the Hamiltonian reduction
\begin{equation}\label{eq:bowvariety}
	\mathcal{M}_{\lambda,\theta}(\mathcal{B},\Lambda,\mathbf{v})\coloneqq\mu^{-1}(\lambda)/\!\!/_\theta\, G\ .
\end{equation}
\end{definition}

Restricting $\lambda,\theta$ to wavy lines rather than to segments is not a loss of generality \cite[Sec. 4.1--4.2]{Gaibisso:2024}. Semistability admits a Mumford-type numerical criterion in terms of graded subspaces $S,T\subset\bigoplus_\zeta V_\zeta$ satisfying $A$-isomorphism conditions at every $\mathrm{x}$-point \cite[Prop.~2.8]{Nakajima:2016hyt}, \cite[Thm.~4.2]{Gaibisso:2024}; the stable locus, when nonempty, is smooth of dimension
\begin{equation}
	\dim\widetilde{\mathbf{M}}-2\dim G\ .
\end{equation}
Finally, this definition agrees with the original one in terms of Nahm's equations: there is a correspondence between hyperk\"ahler parameters $\nu$ and pairs $(\lambda,\theta)$ under which the Cherkis bow variety $\mathcal{M}^{hk}_\nu$ is homeomorphic to \eqref{eq:bowvariety}, restricting to an isomorphism of holomorphic symplectic manifolds on the regular locus \cite[Thm.~2.1]{Nakajima:2016hyt}, \cite[Thm.~A.39]{Gaibisso:2024}. This is a Kempf--Ness-type statement \cite{KempfNess:1979,King:1994,Mayrand:2019}, and its physical derivation is the subject of section~\ref{app:gauge_fixing}.

\begin{remark}[Bow varieties as moduli of representations]\label{rem:bowreps}
As for quiver varieties, the points of $\mathcal{M}_{\lambda,\theta}(\mathcal{B},\Lambda,\mathbf{v})$
have a meaning as representations. By a \emph{representation} of the bow diagram we mean a
choice of a two-way part for every arrow and of a normal form, or equivalently a triangle, for
every $\mathrm{x}$-point, subject to the gluing condition $\mu=\lambda$ on every segment. In terms of
triangles this is a representation of a quiver with relations satisfying the stability conditions (S1) and (S2). The
group $G$ acts by change of basis, so its orbits are the isomorphism classes of representations.
The bow variety is therefore the moduli space of ($\theta$-semistable) representation up to gauge equivalence. This is a different use of the word from that of
\cite{Cherkis:2010bn}, where a representation of a bow includes the choice of ranks and marked
points, which are here part of the bow diagram.
\end{remark}

\subsection{Cobalanced diagrams and quiver varieties}
\label{sub:cobalanced}

Theorem~\ref{thm:cobalanced} of the main text is a consequence of a more precise statement, which we record here. Cobalanced bow diagrams (Definition~\ref{def:cobalanced}) over $\mathcal{B}$ are in bijection with framed dimension vectors $(\mathbf{v},\mathbf{w})$ for the underlying quiver $Q$: one sets $v_\sigma \coloneqq v_\zeta$ for any segment $\zeta$ of the wavy line $\sigma$, and $w_\sigma \coloneqq \# \{\mathrm{x}\text{-points on }\sigma\}$.

\begin{theorem}[{\cite[Thm.~5.3, Cor.~5.7]{Gaibisso:2024}; affine type $A$ in \cite[Thm.~2.15]{Nakajima:2016hyt}; announced in \cite{Cherkis:2010bn}}]\label{thm:cobalancedfull}
Let $(\mathcal{B},\Lambda,\mathbf{v})$ be cobalanced with associated framed quiver data $(Q,\mathbf{v},\mathbf{w})$. Writing $G=G_{\mathbf{v}}\times H$, with $G_\mathbf{v}$ the factors attached to first segments, there is a $G_\mathbf{v}$-equivariant isomorphism of symplectic affine varieties respecting the moment maps,
\begin{equation}
\widetilde{\mathbf{M}}/\!\!/\!\!/\,H\;\cong\;T^*\Rep(Q,\mathbf{v},\mathbf{w})\ ,
\end{equation}
and consequently an isomorphism of Poisson varieties $\mathcal{M}_{\lambda,\theta}(\mathcal{B},\Lambda,\mathbf{v})\cong\mathfrak{M}_{\lambda,\theta}(Q,\mathbf{v},\mathbf{w})$ with the corresponding Nakajima quiver variety.
\end{theorem}

The mechanism is transparent in Hurtubise coordinates: cobalancedness forces every $A_x$ to be an isomorphism, hence conditions \eqref{eq:S1}--\eqref{eq:S2} reduce to invertibility of $A$, the group $H$ acts freely, and the reduction by $H$ gauges away the vector spaces on non-first segments, assembling the maps $a_x,b_x$ into the framing maps of the quiver variety.

\subsection{Hanany--Witten transitions}
\label{sub:HWapp}

The transitions \eqref{eq:HWrule} relate bow diagrams over the same bow. The isomorphism of Theorem~\ref{thm:HW} holds for every $\lambda\in\mathbb{C}^\mathcal{I}$ and $\theta\in\mathbb{Z}^\mathcal{I}$, and it preserves both $\nu^\mathbb{R}$-stability and $\nu^\mathbb{R}$-semistability \cite[Prop.~7.1]{Nakajima:2016hyt}, \cite[Thm.~4.22]{Gaibisso:2024}. Every diagram can be brought by such moves into a \emph{separated} or \emph{co-separated} form, in which all $\mathrm{x}$-points precede all arrows or conversely \cite{Rimanyi:2020tvh}; the 5-brane charge vectors are a complete invariant of the equivalence class.

\subsection{Nonemptiness and supersymmetry}
\label{sub:nonempty}

Not every bow diagram gives a nonempty variety, and this is the combinatorial shadow of a physical question: whether the corresponding brane configuration preserves supersymmetry. A necessary local condition follows from \eqref{eq:S1}--\eqref{eq:S2}: for a segment of dimension $v_0$ adjacent to an $\mathrm{x}$-point and to arrows of dimensions $v_1,\dots,v_k$ on the other side, one has \cite[Cor.~4.18]{Gaibisso:2024}
\begin{equation}\label{eq:localnonempty}
	v_0\;\leq\;v_{-1}+\sum_{j=1}^k v_j+1\ ,
\end{equation}
which is the condition for \eqref{eq:HWrule} to be performable. It is not sufficient: the finite type $A$ diagram $0-3-2-0$ with two $\mathrm{x}$-points satisfies \eqref{eq:localnonempty} but is Hanany--Witten equivalent to $0-0-2-0$, for which it fails \cite[Ex.~4.19, Rem.~4.24]{Gaibisso:2024}. Requiring instead that \emph{every} sequence of Hanany--Witten moves be performable does give a criterion. This is Theorem~\ref{thm:susy} of the main text \cite{Gaibisso:2025}: for affine type $A$ the bow variety is nonempty if and only if the brane system is supersymmetric, and this is decided by a finite set of inequalities obtained by exhausting Hanany--Witten transitions. An equivalent characterization is available in terms of dominant weights of the corresponding affine Lie algebra, via the stratification of \cite[Thm.~7.26]{Nakajima:2016hyt}.

\subsection{Strata and slices}
\label{sub:strataproof}

Theorem~\ref{thm:strata} is \cite[Thm.~7.13]{Nakajima:2016hyt}. It is a special case of a statement that holds for every bow diagram of finite type $A$ at vanishing parameters \cite[Sec.~4]{Nakajima:2016hyt}. A point of a bow variety is represented by bow data with a closed orbit, and such data split into a direct sum of a stable summand and of summands on which the maps $a$ and $b$ of every triangle vanish and $A$ is the identity. In the brane language of Remark~\ref{rem:branedict}, a summand of the second kind is a set of D3-branes that are suspended between NS5-branes and have detached from the D5-branes they cross. Accordingly, the bow variety $\mathcal{M}(\mathbf{v})$ is the disjoint union of the stable loci $\mathcal{M}^{\mathrm{s}}(\mathbf{v}')$, over the dimension vectors $\mathbf{v}'\leq\mathbf{v}$ for which the stable locus is nonempty and $\mathbf{v}-\mathbf{v}'$ is constant along every wavy line. Near a point of a stratum, $\mathcal{M}(\mathbf{v})$ is the product of the stratum and of a Nakajima quiver variety at vanishing parameters, which is therefore the transverse slice \cite[Prop.~4.4]{Nakajima:2016hyt}. For the balanced diagram \eqref{eq:balancedbow} the stratum labeled by $\kappa$ is $\mathcal{M}^{\mathrm{s}}_\text{C}(\mu,\kappa)$. The closure relation follows from the description of the same strata as preimages of orbits of the affine Grassmannian \cite[Rem.~3.19]{Braverman:2016pwk}. For affine type $A$ the strata and slices of balanced bow varieties are given by \cite[Thm.~7.26]{Nakajima:2016hyt}.

\subsection{Further structure}
\label{sub:equivariant}

Beyond what we use directly, type $A$ bow varieties carry a rich equivariant geometry: a torus action with isolated fixed points labeled by combinatorial data, an explicit description of tangent weights and invariant curves, characteristic classes, and stable envelopes \cite{Rimanyi:2020tvh,Stroppel:2023}. Mirror symmetry, realized combinatorially by exchanging $\mathrm{x}$-points with arrows as in Remark \ref{rem:branedict}, is visible at this level as well, and the resulting pairs $(X,X^!)$ are the geometric counterpart of the 3D mirror pairs of bow theories, to be discussed in a companion paper.

The scaling action of section~\ref{sub:symmetries} is the following. In the description of section~\ref{sub:triangles} it acts with weight one on the two maps of every two-way part and on the maps $a$ and $b$ of every triangle, with weight two on the maps $B^\pm$, and trivially on $A$. The condition \eqref{eq:Fterm} and the moment maps are then homogeneous of weight two, and so is the symplectic form, as in \eqref{eq:scaling}. At an $\mathrm{x}$-point with a jump in rank it has to be composed with the one-parameter subgroup of the gauge group that restores the normal form \eqref{eq:normalform}.

\subsection{A funnel for two D3-branes}
\label{sub:k2funnel}

This subsection complements section~\ref{subsub:branes} with a case in which the Nahm data of a pole can be written in closed form.

\begin{example}[Two D3-branes on one D5-brane]\label{ex:k2funnel}
For $k=2$ and $m=0$ everything can be made explicit. With $T_i=\tfrac12f_i(s)\rho_i$ (no sum), Nahm's equations become $f_1'=-f_2f_3$ and cyclic permutations, and are solved by
\begin{equation}
	f_2=D\coth(Ds)\ ,\quad f_1=f_3=\frac{D}{\sinh(Ds)}\ .
\end{equation}
This describes two D3-branes that end on the same D5-brane at distance $D$ from each other in the direction $2$: indeed $\beta=T_2+\mathrm{i}\,T_3$ satisfies $\beta^2=-D^2/4$ for all $s$, so that $p(z)=z^2+D^2/4$ and $e_0=-D^2/4$. Near the D5-brane
\begin{equation}
	f_2=\frac1s+\frac{D^2s}{3}+O(s^3)\ ,\qquad f_{1}=f_3=\frac1s-\frac{D^2s}{6}+O(s^3)\ .
\end{equation}
The pole does not know about $D$, which first appears at order $s^{k-1}=s$, as a quadrupole deformation of the noncommutative sphere into the ellipsoid $\sum_i(\mathrm{i}T_i)^2/R_i^2=\id$ with semi-axes $R_i=\tfrac{\sqrt3}{2}f_i$, elongated along the separation. In terms of $Y=\tfrac12(\rho_2+\mathrm{i}\rho_3)$ and $X=\tfrac12(\rho_2-\mathrm{i}\rho_3)$,
\begin{equation}
	\beta=\Big(\frac1s+\frac{D^2s}{12}\Big)\,Y+\frac{D^2s}{4}\,X+O(s^3)\ ,
\end{equation}
and the complex gauge transformation $\diag(a,a^{-1})$ with $a^2=\tfrac{Ds}{2}\coth\tfrac{Ds}{2}$, which is regular at $s=0$, brings the full solution exactly to the form \eqref{eq:singulargauge} with $e_0=-D^2/4$. On the D5-brane, the surface $s(x)=c\,\big(|x-x_1|^{-1}+|x-x_2|^{-1}\big)$ of two unit spikes at distance $D$ has the same quadrupole deformation at small $s$. Once $c$ is fixed by matching the two radii at order $1/s$, the semi-axes of the two surfaces agree at order $s$; they differ at order $s^3$, where the bion has multipoles of order $L>2$ that two D3-branes cannot carry.
\end{example}

\section{The 4D theory with impurities in 3D language}
\label{sub:4DEFT}

In section~\ref{sub:vacuumeqs} the vacuum equations of 4D SYM with walls were quoted from \cite{Cherkis:2011ee}. In this appendix we extend the derivation to explicitly cover also walls with Nahm poles, and recast it in a language in which the 3D $\mathcal{N}=4$ structure is manifest. This allows us to give a physics derivation of the finite-dimensional bow equations in terms of gauge fixing.

Gaiotto and Witten observed that the coupling of 4D SYM to 3D matter on a wall is most easily described in 3D language, at the price of a sigma model whose target space and gauge group are infinite-dimensional \cite{gaiotto_supersymmetric_2009}. The reason is that 3D $\mathcal{N}=4$ supersymmetry constrains the Lagrangian very strongly. Since the theories we are ultimately after are 3D, this is also the natural language for the companion paper \cite{bows2}, which this appendix prepares.

The rewriting is an instance of \emph{currying}, i.e.~the bijection
\begin{equation*}
\Hom(X\times Y, Z) \simeq \Hom(X,\Hom(Y,Z))
\end{equation*}
which in the case at hand reads
\begin{equation*}
\Hom(\R^{1,2}\times [0,L], Z) \simeq \Hom(\R^{1,2},\Hom([0,L],Z))
\end{equation*}
Here $[0,L]$ is the interval between two NS5-branes and $Z$ is the space in which the fields take values. A field of the 4D theory thus becomes a field of a 3D $\mathcal{N}=4$ sigma model with target $\Hom([0,L],Z)$ and gauge group $\Hom([0,L],G)$. We ignore all analytic issues (e.g.,~the choice of a Fr\'echet or Sobolev completion).

It is enough to consider a single interval between two NS5-branes. We denote the coordinate along it by $y\in[0,L]$; it is the coordinate $s$ of section~\ref{sec:COHS}, measured from the NS5-brane on the left. The regions separated by an NS5-brane are different gauge theories, with separate gauge bundles, which interact only through the bifundamental hypermultiplet on the NS5-brane, and NS5-branes with nothing attached to them can always be added at the two ends of a linear configuration. A D5-brane, on the other hand, does not create a new gauge bundle but embeds one into another.

In the rest of this appendix we describe each building block of a bow diagram in the curried 3D theory. The 4D theory with both types of walls and without Nahm poles was written in superspace in \cite{Cherkis:2011ee}. We include the poles and rewrite the result in 3D language.

\subsection{3D \texorpdfstring{$\mathcal{N}=4$}{N=4} Lagrangians}
\label{subsub:3DLag}

The structure of a 3D $\mathcal{N}=4$ Lagrangian is the same whether or not the gauge group is finite-dimensional. We recall its bosonic part in 3D $\mathcal{N}=2$ language, which is adapted to the complex geometry of bow varieties. The data are a compact gauge group $G$ with coupling $g$, and a hyperk\"ahler manifold $M$ with metric $g_M$ on which $G$ acts preserving the hyperk\"ahler structure; when the action is linear, $M$ is a quaternionic representation of $G$.

The $\mathcal{N}=4$ vector multiplet consists of an $\mathcal{N}=2$ vector multiplet, with gauge field $A_\mu$ and real adjoint scalar $\sigma$, and of an $\mathcal{N}=2$ chiral multiplet $\Phi$ with complex adjoint scalar $\phi$. A hypermultiplet with values in $M$ consists of two chiral multiplets, whose scalars we denote collectively by $\varphi$. The hyperk\"ahler moment map of the $G$-action splits into a real part $\mu_{\mathbb{R}}\in\mathfrak{g}^*$, the moment map for the K\"ahler form, and a holomorphic part $\mu_{\mathbb{C}}\in\mathfrak{g}_{\mathbb{C}}^*$. The adjoint scalars act on $M$ through the Killing vector fields $K_\sigma$, which is real, and $K_\phi$, which is holomorphic. The off-shell bosonic Lagrangian is
\begin{equation}
\mathcal{L}_{\text{bosonic}} = \mathcal{L}_{\text{kinetic}} - V(\sigma, \phi, M)
\end{equation}
with Yang--Mills kinetic terms and minimally coupled matter,
\begin{equation}
\mathcal{L}_{\text{kinetic}} = - \frac{1}{4} \left\Vert{} F_{\mu\nu} \right\Vert{}_{\mathfrak{g}}^2 - \frac{1}{2} \left\Vert{} D_\mu \sigma \right\Vert{}_{\mathfrak{g}}^2 - \left\Vert{} D_\mu \phi \right\Vert{}_{\mathfrak{g}}^2 - \left\Vert{} D_\mu \varphi \right\Vert{}_{g_{{M}}}^2
\end{equation}
and a potential that is the sum of three terms. They come from the auxiliary $D$-fields, from the auxiliary $F$-fields, and from the real scalar $\sigma$, respectively:
\begin{equation}
V_D = \frac{g^2}{2} \left\Vert{} \mu_{\mathbb{R}} + \frac{1}{g^2} [\phi, \phi^\dagger] \right\Vert^2_{\mathfrak{g}}
\end{equation}
\begin{equation}
V_F = g^2 \left\Vert{} \mu_{\mathbb{C}} \right\Vert{}_{\mathfrak{g}}^2 + \left\Vert{} K_\phi \right\Vert{}_{g_{{M}}}^2
\end{equation}
\begin{equation}
V_\sigma = \left\Vert{} K_\sigma \right\Vert{}_{g_{{M}}}^2 + \frac{1}{g^2} \left\Vert{} [\sigma, \phi] \right\Vert{}_{\mathfrak{g}}^2
\end{equation}
On the Higgs branch $\sigma=\phi=0$ and $\mu_{\mathbb{R}}=\mu_{\mathbb{C}}=0$.

\subsection{Bulk fields}
\label{subsub:bulk}

We first rewrite the bosonic sector of 4D $\mathcal{N}=4$ SYM as a 3D theory. This was done for a half-line in \cite[Sec.~2.3.1]{gaiotto_supersymmetric_2009}, and we repeat it for an interval. The gauge group of the 3D theory is $\hat{G}:=\Hom([0,L],G)$, with Lie algebra $\hat{\alg}=\Hom([0,L],\alg)$ and inner product $\langle a, b \rangle = -\int dy\, \text{Tr}(ab)$, and all fields take values in $\hat{\alg}$. The components $A_\mu$ of the 4D gauge field along the 3D directions and three of the six scalars, $\sigma=Y_3$ and $\phi=Y_1+iY_2$, make up the 3D $\mathcal{N}=4$ vector multiplet. The component $A_3$ of the gauge field along the interval and the other three scalars make up a hypermultiplet, with complex scalars
\begin{equation}\label{eq:bulkhyper}
	\mathcal{X}\coloneqq X_1+iX_2\ ,\quad \mathcal{A}\coloneqq A_3+iX_3\ .
\end{equation}
The first is in the adjoint representation of $\hat{G}$. The second transforms as a connection along the interval, $\delta\mathcal{A}=[u,\mathcal{A}]-\partial_y u$ for $u\in\hat{\alg}$. The fields and their transformations are collected in Table~\ref{tab:field_decomposition}, where $\mu\in\{0,1,2\}$ labels the 3D directions.

\begin{table}[h]
\centering
\renewcommand{\arraystretch}{1.5}
\begin{tabular}{>{\raggedright\arraybackslash}p{2.5cm} >{\raggedright\arraybackslash}p{2.5cm} >{\raggedright\arraybackslash}p{3cm} >{\raggedright\arraybackslash}p{6cm}}
\toprule
\textbf{3D $\mathcal{N}=4$ Multiplet} & \textbf{3D $\mathcal{N}=2$ Superfield} & \textbf{4D Bosonic Fields} & \textbf{Transformation under $\hat{G}$}\newline $u\in \hat{\alg}=\Hom([0,L],\alg)$ \\
\midrule
Vector & Vector ($V$) & 3D Gauge field $A_\mu$ \newline Real scalar $\sigma = Y_3$ & $A_\mu$ is a 3D connection: $\delta A_\mu = [u, A_\mu] - \partial_\mu u$ \newline $Y_3$ is Adjoint: $\delta Y_3 = [u, Y_3]$ \\
\midrule
Vector & Chiral ($\Phi$) & Complex scalar \newline $\phi = Y_1 + iY_2$ & Adjoint representation: \newline $\delta \phi = [u, \phi]$ \\
\midrule
Hypermultiplet & Chiral ($\mathcal{X}$) & Complex scalar \newline $\mathcal{X} = X_1 + iX_2$ & Adjoint representation: \newline $\delta \mathcal{X} = [u, \mathcal{X}]$ \\
\midrule
Hypermultiplet & Chiral ($\mathcal{A}$) & Complex scalar \newline $\mathcal{A} = A_3 + iX_3$ & \emph{Affine deformation} of adjoint:\newline $\delta \mathcal{A} = [u, \mathcal{A}] - \partial_y u$ \newline (the $X_3$ part is just adjoint) \\
\bottomrule
\end{tabular}
\caption{Decomposition of 4D $\mathcal{N}=4$ SYM fields into 3D supermultiplets and their gauge transformation properties under the infinite-dimensional group $\hat{G}$.}
\label{tab:field_decomposition}
\end{table}

The adjoint scalars $\sigma$ and $\phi$ of the vector multiplet act on the target space of the hypermultiplet through the Killing vector fields
\begin{align}
K_\sigma \mathcal{X} &= [\sigma, \mathcal{X}]\\
K_\sigma \mathcal{A} &= -D_3 \sigma + i[\sigma, X_3]=[\sigma,\mathcal{A}]-\partial_y\sigma \\
K_\phi \mathcal{X} &= [\phi, \mathcal{X}] \\
K_\phi \mathcal{A} &= -D_3 \phi + i[\phi, X_3]=[\phi,\mathcal{A}]-\partial_y\phi
\end{align}
They enter the potential of section~\ref{subsub:3DLag} through $V_F$ and $V_\sigma$.

The target space $M$ of the hypermultiplet is infinite-dimensional, with hyperk\"ahler metric $g_M = -\int dy \, \text{Tr}(\delta A_3^2 + \sum_i \delta X_i^2)$. By a computation similar to that of \cite{gaiotto_supersymmetric_2009}, the moment maps of the $\hat{G}$-action are:
\begin{subequations}
\begin{align}
\mu_{\mathbb{C}}(y) &= \partial_y \mathcal{X} + [\mathcal{A}, \mathcal{X}] + \delta(y)\mathcal{X}(0) - \delta(L-y)\mathcal{X}(L)\ ,\label{eq:bulkmuC}\\
\mu_{\mathbb{R}}(y) &= \partial_y X_3 + [A_3, X_3] - \frac{i}{2}[\mathcal{X}, \mathcal{X}^\dagger] + \delta(y)X_3(0) -\delta(L-y)X_3(L)\ .\label{eq:bulkmuR}
\end{align}
\end{subequations}
The $\delta$-terms arise from an integration by parts, and they impose Dirichlet boundary conditions. Because the potential contains their squares, a configuration that violates them has infinite action. The $\delta$-terms therefore enforce the Dirichlet conditions on the hypermultiplet fields \emph{off-shell}. The Lagrangian is obtained by inserting these expressions into the general form of section~\ref{subsub:3DLag}. Therefore, in the interior of the interval, $\mu_{\mathbb{C}}=0$ is the complex Nahm equation \eqref{eq:nahmmain} with $\alpha=\mathcal{A}$ and $\beta=\mathcal{X}$, up to conventions.

\subsection{Adding localized matter}
\label{subsub:loc_matter}

A 3D $\mathcal{N}=4$ hypermultiplet $Z$ supported on a wall at $y=y_0$ is coupled to the bulk as follows. The gauge group $\hat{G}$ acts on fields localized at $y_0$ through the evaluation homomorphism
\begin{align}
\mathrm{ev}_{y_0}:\hat{G} &\longrightarrow G \\
\notag f &\longmapsto f(y_0) .
\end{align}
The Lagrangian is then modified in the obvious way. One enlarges the hyperk\"ahler manifold by the target of $Z$, which adds its kinetic term and its Killing vector fields, and adds its moment maps to the total ones:
\begin{equation}
\delta(y_0 - y)\mu_\C^Z \quad \text{ and } \quad \delta(y_0 - y)\mu_\R^Z .
\end{equation}

The simplest example is a fundamental hypermultiplet, which corresponds to a D5-brane on which no D3-brane ends. Its bosonic fields are a complex scalar $Q_1$ in the fundamental representation of $G$ and a complex scalar $Q_2$ in the antifundamental. These are the pair $(I,J)$ of section~\ref{sub:localmodels}. The Killing vector fields are
\begin{subequations}
\begin{align}
K_\sigma Q_1 &= \sigma Q_1\\
K_\sigma Q_2 &= - Q_2 \sigma \\
K_\phi Q_1 &= \phi Q_1 \\
K_\phi Q_2 &= - Q_2 \phi,
\end{align}
\end{subequations}
and the moment maps are
\begin{equation}
\mu_\C^Q=Q_1Q_2 \quad \text{ and } \quad \mu_\R^Q= -\frac{i}{2}\big(Q_1Q_1^\dagger - Q_2^\dagger Q_2\big)\ .
\end{equation}

An NS5-brane at an end of the interval supports a 3D bifundamental hypermultiplet. We denote by $B_\text{L}$ the one at the left end, $y=0$, and by $B_\text{R}$ the one at the right end, $y=L$. Each consists of two chiral multiplets, labeled $1$ and $2$ as for $Q$, in the fundamental and in the antifundamental representation of the gauge group of the interval; in the notation of \eqref{eq:COSF} they are the maps $C_e$ and $D_e$ of the corresponding wall, in the order fixed by its orientation. For the gauge group of one interval this is again localized fundamental matter, so it couples to the vector multiplet in the same way and contributes
\begin{equation}
\mu_\C^{B_\text{L/R}}={B_\text{L/R}}_1{B_\text{L/R}}_2 \quad \text{ and } \quad \mu_\R^{B_\text{L/R}}= -\frac{i}{2}\big({B_\text{L/R}}_1{B_\text{L/R}}_1^\dagger - {B_\text{L/R}}_2^\dagger {B_\text{L/R}}_2\big)
\end{equation}
to the moment maps.

The Killing vector fields of the various hypermultiplets contribute to the potential independently, as a sum of squares. The terms of the moment maps instead produce cross terms, and what enters the potential is the total moment map of an interval: the sum of \eqref{eq:bulkmuC} and \eqref{eq:bulkmuR} and of the localized terms above, explicitly:
\begin{align}
    &\begin{aligned}
\mu_{\mathbb C}^{\rm tot}(y)={}&\partial_y\mathcal X+[\mathcal A,\mathcal X]+\delta(y-y_0)\,Q_1Q_2\\
&+\delta(y)\big(\mathcal X(0)+B_{\text{L}_1}B_{\text{L}_2}\big)-\delta(L-y)\big(\mathcal X(L)-B_{\text{R}_1}B_{\text{R}_2}\big)
\end{aligned}\\
&\begin{aligned}
\mu_{\mathbb R}^{\rm tot}(y)={}&\partial_yX_3+[A_3,X_3]-\tfrac i2[\mathcal X,\mathcal X^\dagger]-\tfrac i2\,\delta(y-y_0)\big(Q_1Q_1^\dagger-Q_2^\dagger Q_2\big)\\
&+\delta(y)\Big(X_3(0)-\tfrac i2\big(B_{\text{L}_1}B_{\text{L}_1}^\dagger-B_{\text{L}_2}^\dagger B_{\text{L}_2}\big)\Big)\\
&-\delta(L-y)\Big(X_3(L)+\tfrac i2\big(B_{\text{R}_1}B_{\text{R}_1}^\dagger-B_{\text{R}_2}^\dagger B_{\text{R}_2}\big)\Big)
\end{aligned}
\end{align}

We see once again here that D5s and NS5s behave a bit differently, which is now the algebraic guise of different fibre bundle nature of the two 5-branes.

\subsection{Adding Nahm poles}
\label{subsub:nahm}

When D3-branes end on a D5-brane, the number of D3-branes differs on its two sides. Let $m$
and $n$ be the numbers on the left and on the right of the wall, which we place at $y=y_0$,
and set $k:=n-m$. We take $k>0$; the case $k<0$ follows by reflection. In the 4D gauge theory
such a wall embeds the smaller theory into the larger one, and no 3D degrees of freedom live
on it. Concretely, the wall carries a gauge bundle $P_H$ that maps to the restrictions of
both the left and the right bundle,
\begin{equation*}
P_m\vert{}_{\partial} \xleftarrow{\ \cong\ } P_H \hookrightarrow P_n\vert{}_{\partial}\,,
\end{equation*}
where $H:=\U(m)$ is embedded in $\U(n)$ as the upper-left block. The overall phase of the
$k$ D3-branes that end on the D5-brane is a further $\U(1)\subset\U(n)$ that commutes with
$H$ and with the pole. It is not gauged at the wall, and it is the flavor symmetry of the
D5-brane \cite[Secs.~2.5 and 3.4.4]{gaiotto_supersymmetric_2009}. From now on we fix the
gauge about $y_0$ so that the bundle maps are block diagonal; what this entails is spelled
out below. In effect there is a single gauge bundle on the whole interval, whose rank jumps.
This is in contrast with an NS5-brane, across which the gauge transformations on the two
sides are independent, and the only coupling is through the bifundamental hypermultiplet on
the wall.

For $k>1$ the bulk hypermultiplet scalars diverge at the wall as in \eqref{eq:nahmpole}. This
is the Nahm pole \cite[Secs.~2.4.1 and 3.4.4]{gaiotto_supersymmetric_2009}. To describe the
fields near it, let $s:=y-y_0$, and let $t_i=\rho_i/2$ be the anti-Hermitian generators of
the $k$-dimensional irreducible representation of $\mathfrak{su}(2)$, with $[t_1,t_2]=t_3$
and cyclic permutations. We write matrices in the block decomposition $n=m+k$. Under the
adjoint action of the $t_i$ the $k\times k$ block decomposes into spins $j=0,\dots,k-1$, and
the off-diagonal blocks have spin $\tfrac{k-1}{2}$. We denote by $O_j(s^p)$ a term of order
$s^p$ in the spin-$j$ component of the $k\times k$ block. A fluctuation of spin $j$ then
behaves as $s^{j+1}$ in the vector multiplet and as $s^{j}$ in the hypermultiplet. These
powers are the indicial roots found in \cite[Secs.~2.3.3 and 2.4]{mazzeo_nahm_2013}, which
we apply here also to the off-diagonal blocks; for solutions of the complex Nahm equation,
the powers of $\mathcal X$ appear already in
\cite[Sec.~3.3]{gaiotto_supersymmetric_2009}. For $k=1$ there is no pole, $t_i=0$, and only
$j=0$ occurs.

The 3D $\Nfour$ fields thus take values in the following infinite-dimensional spaces. In each
display the middle row gives the leading behavior about $y_0$. Its $m\times m$ block is the
limit from the left, $f(y_0^-):=\lim_{y\to y_0^-}f(y)$, while the other blocks exist only for
$y>y_0$, and their powers refer to $s\to0^+$. Writing the fields in this form requires a
(very partial) gauge fixing about $y_0$: we use $\U(n)$ gauge transformations to align the
embedding of $\U(m)$ with the upper-left block and the residue of the pole with the fixed
matrices $t_i$, and to remove the terms of lower order in $s$ that are pure gauge. This
restricts only the value and the first few Taylor coefficients of a gauge transformation at
$y_0^+$. The transformations that remain are unconstrained away from the wall and reduce to
$H=\U(m)$ on it. They form the gauge group $\hat G$, which consists of the maps
\begin{equation}\label{eq:ghat-pole}
\hat g:\ y\longmapsto
\begin{cases}
\hat g(y)\in \U(m) & y\in[0,y_0)\\[8pt]
\begin{bmatrix}
\hat g(y_0^-) & O(s^{\frac{k+1}{2}})\\[4pt]
O(s^{\frac{k+1}{2}}) & \id_k+\sum_{j=0}^{k-1}O_j(s^{j+1})
\end{bmatrix} & \text{about } y_0\\[18pt]
\hat g(y)\in \U(n) & y\in(y_0,L]
\end{cases}
\end{equation}

\paragraph{Vector multiplet.} The gauge field $A_\mu$ and the real scalar $\sigma=Y_3$ take
values in $\hat{\mathfrak g}=\mathrm{Lie}(\hat G)$, and the adjoint chiral $\phi=Y_1+iY_2$
in its complexification $\hat{\mathfrak g}_{\mathbb C}$:
\begin{equation}\label{eq:vector-pole}
A_\mu,\,\sigma:\ y\longmapsto
\begin{cases}
A_\mu(y),\,\sigma(y)\in\mathfrak u(m) & y\in[0,y_0)\\[8pt]
\begin{bmatrix}
A_\mu(y_0^-),\,\sigma(y_0^-) & O(s^{\frac{k+1}{2}})\\[4pt]
O(s^{\frac{k+1}{2}}) & \sum_{j=0}^{k-1}O_j(s^{j+1})
\end{bmatrix} & \text{about } y_0\\[18pt]
A_\mu(y),\,\sigma(y)\in\mathfrak u(n) & y\in(y_0,L]
\end{cases}
\end{equation}
\begin{equation}\label{eq:phi-pole}
\phi:\ y\longmapsto
\begin{cases}
\phi(y)\in\mathfrak{gl}(m) & y\in[0,y_0)\\[8pt]
\begin{bmatrix}
\phi(y_0^-) & O(s^{\frac{k+1}{2}})\\[4pt]
O(s^{\frac{k+1}{2}}) & \sum_{j=0}^{k-1}O_j(s^{j+1})
\end{bmatrix} & \text{about } y_0\\[18pt]
\phi(y)\in\mathfrak{gl}(n) & y\in(y_0,L]
\end{cases}
\end{equation}
The components outside $\mathfrak h=\mathfrak u(m)$ therefore obey Dirichlet conditions at
the wall \cite[Sec.~2.5]{gaiotto_supersymmetric_2009}.

\paragraph{Hypermultiplet.} The chirals $\mathcal X=X_1+iX_2$ and $\mathcal A=A_3+iX_3$
carry the pole:
\begin{equation}\label{eq:X-pole}
\mathcal X:\ y\longmapsto
\begin{cases}
\mathcal X(y)\in\mathfrak{gl}(m) & y\in[0,y_0)\\[8pt]
\begin{bmatrix}
\mathcal X(y_0^-) & O(s^{\frac{k-1}{2}})\\[4pt]
O(s^{\frac{k-1}{2}}) & \dfrac{t_1+it_2}{s}+\sum_{j=0}^{k-1}O_j(s^{j})
\end{bmatrix} & \text{about } y_0\\[20pt]
\mathcal X(y)\in\mathfrak{gl}(n) & y\in(y_0,L]
\end{cases}
\end{equation}
\begin{equation}\label{eq:A-pole}
\mathcal A:\ y\longmapsto
\begin{cases}
\mathcal A(y)\in\mathfrak{gl}(m) & y\in[0,y_0)\\[8pt]
\begin{bmatrix}
\mathcal A(y_0^-) & O(s^{\frac{k-1}{2}})\\[4pt]
O(s^{\frac{k-1}{2}}) & \dfrac{it_3}{s}+\sum_{j=0}^{k-1}O_j(s^{j})
\end{bmatrix} & \text{about } y_0\\[20pt]
\mathcal A(y)\in\mathfrak{gl}(n) & y\in(y_0,L]
\end{cases}
\end{equation}
Here we have already imposed the moment map equations at the wall, which require the
$m\times m$ blocks of $\mathcal X$ and $X_3$ to be continuous across it
\cite[Sec.~3.4.4]{gaiotto_supersymmetric_2009}, and we have chosen a gauge in which that of
$A_3$ is continuous as well.
With continuity imposed, the wall contributes no term of its own, and the leftover moment map
has the standard bulk form on each side of it.

\subsection{Adding FI parameters}
\label{subsub:FI}

An FI term is a character of the Lie algebra of the gauge group. In the potential of section~\ref{subsub:3DLag} it replaces $\mu_{\mathbb{C}}$ by $\mu_{\mathbb{C}}-\xi_{\mathbb{C}}$ in $V_F$ and $\mu_{\mathbb{R}}$ by $\mu_{\mathbb{R}}-\xi_{\mathbb{R}}$ in $V_D$, so that the equations of the Higgs branch become $\mu_{\mathbb{C}}=\xi_{\mathbb{C}}$ and $\mu_{\mathbb{R}}=\xi_{\mathbb{R}}$. We discuss the complex equation. The real one is identical, with $\mathcal{X}$ replaced by $X_3$ and with parameters that are imaginary multiples of the identity.

For the group $\hat G$ of an interval with a D5-brane at $y_0$, the FI terms are sources proportional to the identity, which can be spread along the interval or localized at the walls:
\begin{equation}\label{eq:FI-source}
\xi_{\mathbb{C}}(y)=\xi(y)\,\id+\zeta\,\delta(y-y_0)\,\id_m+\nu_\text{L}\,\delta(y)\,\id-\nu_\text{R}\,\delta(L-y)\,\id\ .
\end{equation}
Here $\id$ is the identity matrix of size the number of D3-branes at $y$, and $m$ is the number of D3-branes that pass through the D5-brane. The function $\xi(y)$ is a source in the Nahm equation, $\zeta$ is a jump of the $m\times m$ block of $\mathcal{X}$ at the D5-brane, and $\nu_\text{L}$ and $\nu_\text{R}$ shift the boundary values of $\mathcal{X}$ at the two NS5-branes. When $k>0$ D3-branes end on the D5-brane there is no FI parameter for the $k\times k$ block, because the elements of $\hat{\mathfrak g}$ vanish there at the wall. The corresponding $\U(1)$ is a flavor symmetry, whose parameter is a mass, namely the position of the D5-brane \cite[Sec.~2.5]{gaiotto_supersymmetric_2009}.

These parameters are largely redundant. We can shift $\mathcal{X}\to\mathcal{X}+c(y)\,\id$, because the identity commutes with $\mathcal{A}$. The shift is compatible with the Nahm pole, because the identity has spin zero. If we allow $c$ to jump at $y_0$, it acts as
\begin{equation}\label{eq:FI-shift}
\xi\to\xi+\partial_yc\ ,\quad \zeta\to\zeta+c(y_0^+)-c(y_0^-)\ ,\quad \nu_\text{L}\to\nu_\text{L}+c(0)\ ,\quad \nu_\text{R}\to\nu_\text{R}+c(L)\ ,
\end{equation}
where $\partial_yc$ is taken on each side of $y_0$. For $m>0$ the only invariant combination is
\begin{equation}\label{eq:FI-invariant}
\lambda=\nu_\text{L}-\nu_\text{R}+\zeta+\int_0^L\!dy\,\xi(y)\ .
\end{equation}
We use this freedom to set $\xi=\zeta=0$. The choice $\zeta=0$ is the one made in section~\ref{subsub:nahm}, where the $m\times m$ block of $\mathcal{X}$ was taken to be continuous. In this gauge $\mathcal{X}$ measures the position of the D3-branes, and $\nu_\text{L}$ and $\nu_\text{R}$ are the positions of the two NS5-branes \cite[Sec.~3.3]{Cherkis:2011ee}, that is, the parameters $\nu_e$ of \eqref{eq:COSF}. Each of them is shared by the two intervals that meet at the NS5-brane, and an interval depends only on the difference $\lambda=\nu_\text{L}-\nu_\text{R}$ of its two.

If no D3-brane passes through the D5-brane, $m=0$, then $\zeta$ is absent and the shifts on the two sides of $y_0$ are independent. In this case $\lambda$ can be removed as well, and the interval has no FI parameter.

\subsection{Vacuum equations}
\label{subsub:vacuum}

The vacuum equations are obtained by setting every term of the potential to zero. Our goal is to show that the Higgs branch is a bow variety. To this end, note that the total moment map equations, together with the behavior \eqref{eq:X-pole} and \eqref{eq:A-pole} at each Nahm pole on the interval, are the ``complex presentation'' of the bow equations in Cherkis' original paper \cite{Cherkis:2010bn}. In superspace this relation was derived in \cite{Cherkis:2011ee}, where, however, Nahm poles are not discussed.

To write the equations for a whole bow we return to the coordinate $s$ of
section~\ref{sec:COHS}, which runs along all the intervals (in section~\ref{subsub:nahm} the
same letter denoted the distance from a wall). The NS5-branes sit at $s=s_e$ and the
D5-branes at $s=s_x$. We denote by $\Lambda_0$ the set of cobalanced x-points and by
$\Lambda_1$ the set of those at which the rank jumps. The hypermultiplet at $x\in\Lambda_0$ is
$(Q_1^x,Q_2^x)$, and the one at the NS5-brane $e$ is $(C_e,D_e)$, so that
$(B_{\text{R}_1},B_{\text{R}_2})=(D_e,C_e)$ for the interval that ends at $s_e$ and
$(B_{\text{L}_1},B_{\text{L}_2})=(C_e,-D_e)$ for the one that begins there. Summing the moment maps of all
the intervals, and using the shifts of section~\ref{subsub:FI} to keep only the FI parameters
$\nu_e$, we find
\begin{subequations}\label{eq:total-bow}
\begin{align}
0={}&\partial_s\mathcal X+[\mathcal A,\mathcal X]
+\sum_{x\in\Lambda_0}\delta(s-s_x)\,Q_1^xQ_2^x\notag\\
&+\sum_e\Big[\delta(s-s_e^-)\big(D_eC_e+\nu_e-\mathcal X(s_e^-)\big)
-\delta(s-s_e^+)\big(C_eD_e+\nu_e-\mathcal X(s_e^+)\big)\Big]\,,\label{eq:total-bowC}\\
0={}&\partial_sX_3+[A_3,X_3]-\tfrac i2[\mathcal X,\mathcal X^\dagger]
-\tfrac i2\sum_{x\in\Lambda_0}\delta(s-s_x)
\big(Q_1^xQ_1^{x\dagger}-Q_2^{x\dagger}Q_2^x\big)\notag\\
&-\sum_e\delta(s-s_e^-)\Big(X_3(s_e^-)+\tfrac i2\big(D_eD_e^\dagger-C_e^\dagger C_e\big)
-i\nu_e^{\mathbb R}\Big)\notag\\
&+\sum_e\delta(s-s_e^+)\Big(X_3(s_e^+)-\tfrac i2\big(C_eC_e^\dagger-D_e^\dagger D_e\big)
-i\nu_e^{\mathbb R}\Big)\,.\label{eq:total-bowR}
\end{align}
\end{subequations}
Here $\partial_s$ is taken inside each interval, and at $s=s_x$ with $x\in\Lambda_0$ it includes
the jump of the fields. The value of the equations at $s$ is a square matrix of size the number
of D3-branes there. At $x\in\Lambda_1$ there is no source. The fields have instead the behavior
\eqref{eq:X-pole} and \eqref{eq:A-pole}, and the block of the $m$ D3-branes that pass through
is continuous.

The derivation above has the flavor of a reduction to three dimensions, but only at the level of the vacuum equations. The reduction at the level of the full theory, for a large class of brane configurations, is carried out in the companion paper \cite{bows2}.

\subsection{Gauge-fixing to Nakajima--Takayama equations}
\label{app:gauge_fixing}

We now partially solve the vacuum equations \eqref{eq:total-bow} up to gauge
transformations, and obtain the finite-dimensional description of Nakajima and Takayama
\cite{Nakajima:2016hyt} in terms of normal forms. The argument is the physics counterpart of their
proof \cite[Sec.~3.3]{Nakajima:2016hyt}. We cut the bow into pieces that contain one five-brane
each, solve every piece separately, and glue the solutions back together. We assume for simplicity
that there are no D3-branes at the far left and at the far right.

\subsubsection{Cutting the bow} 
On every segment $\zeta$ between two consecutive five-branes, with
$v_\zeta$ D3-branes, we add an auxiliary point $s_\zeta$ in the middle. Nothing happens there: it is
a fake wall, which carries no matter and across which all the fields are smooth. The auxiliary
points cut the bow into pieces. Each piece is an interval on which the fields obey Nahm's equations,
with regular boundary values at the two ends, which are fake points, and with a single impurity in
the interior, which is a five-brane.

Correspondingly, we divide by the gauge group in two stages. Let $\hat G^0\subset\hat G$ be the
subgroup of the transformations that are equal to the identity at all the auxiliary points. It is a
product of independent groups, one for each piece, and evaluation at the auxiliary points gives
\begin{equation}\label{eq:residual}
\hat G/\hat G^0\;\cong\;\prod_\zeta \U(v_\zeta)\,.
\end{equation}
We first divide the solutions on every piece by $\hat G^0$, and use the remaining group
\eqref{eq:residual} to glue. All that the gluing needs to know about a piece is the space of its
solutions modulo $\hat G^0$ and the values of $\mathcal X$ at its left and right ends, which we
denote by $\mathcal X_{\rm in}$ and $\mathcal X_{\rm out}$.

\subsubsection{The three impurities} 
There are three types of pieces, according to whether the impurity
is an NS5-brane, a cobalanced D5-brane, or a D5-brane on which D3-branes end. The first step is the
same for all of them. By the infinite-dimensional version of the Kempf--Ness theorem
\cite{KempfNess:1979}, due to Donaldson for Nahm's equations \cite{Donaldson:1984}, every orbit of
the complexified group $\hat G^0_{\mathbb C}$ on the solutions of the complex equation contains a
solution of the real one, unique up to $\hat G^0$. We can therefore drop the real equation, and
divide the solutions of the complex equation by $\hat G^0_{\mathbb C}$, which acts by
$\mathcal X\mapsto\hat g\mathcal X\hat g^{-1}$ and
$\mathcal A\mapsto\hat g\mathcal A\hat g^{-1}-(\partial_s\hat g)\hat g^{-1}$. No stability condition
is needed at this stage. The second step is to fix this complex gauge symmetry. We denote by
$g_{\rm in}$ and $g_{\rm out}$ the values at the two ends of the complexification of
\eqref{eq:residual}, which acts on what is left.
\begin{itemize}
\item \emph{NS5-brane.} The gauge transformations on the two sides of $s_e$ are independent and
unconstrained at $s_e^\mp$. They can be used to set $\mathcal A=0$ on both sides, which fixes the
gauge completely. Then $\mathcal X$ is constant on each side, and the terms at $s_e^\mp$ in \eqref{eq:total-bowC} determine it
in terms of the bifundamental. The moduli space is the two-way part
$T^*\Hom(\C^{v_-},\C^{v_+})\ni(C_e,D_e)$ of \eqref{eq:twoway}, where $v_\mp$ are the numbers of
D3-branes on the two sides \cite[Sec.~3.3]{Nakajima:2016hyt}, with
\begin{equation}\label{eq:piece-NS5}
\mathcal X_{\rm in}=D_eC_e+\nu_e\,,\qquad \mathcal X_{\rm out}=C_eD_e+\nu_e\,,
\end{equation}
and $(C_e,D_e)\mapsto(g_\text{out}\,C_e\, g_\text{in}^{-1},\,g_\text{in}\,D_e\, g_\text{out}^{-1})$.
\item \emph{Cobalanced D5-brane.} With $v$ D3-branes on both sides, the gauge transformations are
continuous at $s_x$. We can set $\mathcal A=0$ on the whole piece, but only with a transformation
that differs from the identity at one of the ends. Its value there is a matrix $u_x\in\GL(v,\C)$,
the holonomy of $\mathcal A$ along the piece, which cannot be gauged away. In this gauge
$\mathcal X$ is constant except for the jump $-I_xJ_x$ at the wall, where $(I_x,J_x)$ is the
hypermultiplet $(Q^x_1,Q^x_2)$. The moduli space is that of a segment without five-branes, which is
$\Hur(v,v)=T^*\GL(v,\C)\ni(u_x,h_x)$ \cite{Kronheimer:1988}, times the localized matter
$T^*\C^v\ni(I_x,J_x)$ \cite[Prop.~3.2]{Nakajima:2016hyt}, \cite{Takayama:2016}, with
\begin{equation}\label{eq:piece-cobal}
\mathcal X_{\rm in}=u_x^{-1}h_x\,u_x\,,\qquad \mathcal X_{\rm out}=h_x-I_xJ_x\,.
\end{equation}
\item \emph{D5-brane on which D3-branes end.} Let the rank increase from $m$ to $n>m$. The fields
have the behavior \eqref{eq:X-pole} and \eqref{eq:A-pole} at $s_x$, with a Nahm pole if $n-m>1$, and
the gauge transformations are restricted as in \eqref{eq:ghat-pole}. The complex Nahm equation with
these boundary conditions was solved by Hurtubise \cite[Prop.~1.15]{Hurtubise:1989}, see also
\cite[Prop.~3.2]{Nakajima:2016hyt}: up to gauge transformations, a solution is the same as a matrix
$u_x\in\GL(n,\C)$ and a matrix $\eta_x$ in the normal form \eqref{eq:normalform}. The moduli space is
thus the space $\Hur(m,n)\ni(u_x,\eta_x)$ of Definition~\ref{def:hurtubise}, also as a holomorphic
symplectic manifold \cite{Bielawski:1997,Bielawski:1998}. As before, $u_x$ is the part of the gauge
transformation that cannot be removed, while $\eta_x$ is what is left of $\mathcal X$. The block
$h_x$ of $\eta_x$ is the value of $\mathcal X$ to the left of the wall, in accordance with
\eqref{eq:X-pole}, and
\begin{equation}\label{eq:piece-up}
\mathcal X_{\rm in}=h_x\,,\qquad \mathcal X_{\rm out}=u_x^{-1}\eta_x\,u_x\,.
\end{equation}
If instead the rank decreases from $n$ to $m$, the reflection of the piece about $s_x$, combined with
$(\mathcal A,\mathcal X)\to-(\mathcal A,\mathcal X)$, gives again a point of $\Hur(m,n)$, with
\begin{equation}\label{eq:piece-down}
\mathcal X_{\rm in}=-u_x^{-1}\eta_x\,u_x\,,\qquad \mathcal X_{\rm out}=-h_x\,.
\end{equation}
\end{itemize}
In the last two cases the remaining group acts as in \eqref{normal_action}, with
$(g_1,g_2)=(g_{\rm in},g_{\rm out})$ at equal ranks, $(g_m,g_n)=(g_{\rm in},g_{\rm out})$ when the
rank increases, and $(g_m,g_n)=(g_{\rm out},g_{\rm in})$ when it decreases.

\subsubsection{Gluing} 
It remains to divide by the group \eqref{eq:residual} of the auxiliary points. If
we allow $\mathcal X$ to jump at $s_\zeta$, the same integration by parts that gives the
$\delta$-terms of \eqref{eq:bulkmuC} shows that the complex moment map of $\U(v_\zeta)$ is
$\mathcal X(s_\zeta^+)-\mathcal X(s_\zeta^-)$. Its vanishing is the continuity of $\mathcal X$ at the
auxiliary point. Let $p$ and $p'$ be the five-branes to the left and to the right of $\zeta$. The
gluing equations are then
\begin{equation}\label{eq:final-bow}
\mathcal X_{\rm out}^{(p)}=\mathcal X_{\rm in}^{(p')}\qquad\text{for every segment }\zeta\,,
\end{equation}
where the two sides are read off from the following table.
\begin{center}
\renewcommand{\arraystretch}{1.4}
\begin{tabular}{llll}
\toprule
Impurity & Moduli & $\mathcal X_{\rm in}$ & $\mathcal X_{\rm out}$\\
\midrule
NS5 & $(C_e,D_e)$ & $D_eC_e+\nu_e$ & $C_eD_e+\nu_e$\\
D5, equal ranks & $(u_x,h_x,I_x,J_x)$ & $u_x^{-1}h_xu_x$ & $h_x-I_xJ_x$\\
D5, rank increases & $(u_x,\eta_x)$ & $h_x$ & $u_x^{-1}\eta_xu_x$\\
D5, rank decreases & $(u_x,\eta_x)$ & $-u_x^{-1}\eta_xu_x$ & $-h_x$\\
\bottomrule
\end{tabular}
\end{center}
These are the bow equations of Nakajima and Takayama, written in terms of normal forms instead of
triangles. The maps $B^-$ and $B^+$ of a triangle are $-\mathcal X_{\rm in}$ and
$-\mathcal X_{\rm out}$,\footnote{In terms of the map \eqref{eq:normaltotriangle}, at equal ranks
this requires the redefinition $(h_x,I_x)\to-(h_x,I_x)$.} and the triangle equation \eqref{eq:Fterm}
does not appear, because the normal forms solve it identically. For example, a segment between two
NS5-branes $e$ and $e'$ gives
\begin{equation}
C_eD_e+\nu_e=D_{e'}C_{e'}+\nu_{e'}\,,
\end{equation}
the F-term equation of a quiver node without flavors; a segment between an NS5-brane and a D5-brane at
which the rank increases gives $C_eD_e+\nu_e=h_x$; and a segment between two D5-branes at which the
rank increases gives $u_1^{-1}\eta_1u_1=h_2$, which in the gauge $u_1=\id$ is the nested normal form
\eqref{eq:nest}.

The data are now finite-dimensional, and the ordinary Kempf--Ness theorem \cite{KempfNess:1979}
trades the real moment map equations of \eqref{eq:residual} for the quotient by its complexification.
Only here does a stability condition enter, and it is fixed by the real FI parameters
$\nu_e^{\mathbb R}$. The Higgs branch is therefore
\begin{equation}\label{eq:final-quotient}
\Big\{(C_e,D_e)_e,\ (u_x,h_x,I_x,J_x)_{x\in\Lambda_0},\ (u_x,\eta_x)_{x\in\Lambda_1}
\ \Big|\ \eqref{eq:final-bow}\Big\}^{\rm ss}\Big/\!\!\Big/\prod_\zeta\GL(v_\zeta,\C)\,,
\end{equation}
where ``ss'' denotes the semistable points. This is the bow variety of
Definition~\ref{def:bowvariety}, in agreement with \cite[Thm.~2.1]{Nakajima:2016hyt}. Neither the
lengths of the segments nor the positions of the auxiliary points enter the result.

\small
\bibliography{biblio}
\bibliographystyle{at}

\end{document}